\documentclass[letterpaper, 12pt]{article}
\def\MYTITLE{Distribution-Free Inference on Willingness-to-Pay in Binary Choice Experiments}
\def\MYKEYWORDS{willingness-to-pay, binary choice experiments, discrete choice, partial identification, distribution-free inference, isotonic regression, moment inequalities, workplace amenities}
\usepackage{atpaper}
\usepackage{atmath}
\usepackage{tikz}
\renewcommand{\P}{\mathcal{P}}
\renewcommand{\S}{\mathcal{S}}
\newcommand{\J}{\mathcal{J}}
\newcommand{\F}{\mathcal{F}}
\newcommand{\Fid}{\mathcal{F}^{\star}}

\newcommand{\Flb}{F_{\textsc{l}}}
\newcommand{\Fub}{F_{\textsc{u}}}

\newcommand{\Fc}[1]{F_{\textsc{c},#1}}
\newcommand{\Fd}[1]{F_{\textsc{d},#1}}
\newcommand{\Fm}{F_{\textsc{m}}}
\newcommand{\Mid}{\mathcal{M}^{\star}}
\newcommand{\Qid}{\mathcal{Q}^{\star}}
\newcommand{\Vid}{\mathcal{V}^{\star}}
\newcommand{\cs}{\boldsymbol{s}}
\newcommand{\lnk}{L}
\newcommand{\lnkd}{\ell}
\newcommand{\idx}{h}
\newcommand{\ThetaRS}{\Theta}

\DeclareMathOperator{\Std}{\mathbb{S}}
\DeclareMathOperator{\vertices}{vert}

\newcommand{\notelogit}{Blue shows logit point estimates and 95\% confidence intervals from \cite{maspallais2017aer}.}
\newcommand{\notebounds}{Orange shows distribution-free bounds and 95\% confidence intervals when choice shares are estimated with a logit model with a linear index in price, while green shows the same with binning estimates of the choice shares.}
\newcommand{\noteovertime}{For the 50-hour arm, the bounds under Assumption \ref{as:ff} equal the nonparametric bounds and are not shown.}

\title{\MYTITLE%
}
\newcommand{\KCG}{Kenneth C. Griffin Department of Economics, University of Chicago.}
\author{
  Ian Pitman\thanks{\KCG}
  \and
  Alexander Torgovitsky\thanks{\KCG}
}
\date{December 29, 2026}

\begin{document}

\maketitle
\thispagestyle{empty}

\abstract{
  Choice experiments are widely used in a large number of fields, including a growing subfield of labor economics that measures the valuation of non-pecuniary workplace amenities.
  In contrast to many other types of randomized experiments, the evaluation of a choice experiment typically relies on parametric assumptions about the distribution of willingness-to-pay (WTP) for the choices, most commonly some flavor of logit or probit model.
  We develop distribution-free methods for inference in binary (dichotomous) choice experiments in which subjects choose from two options.
  Our methods are based on sharp characterizations of the identified set that are valid regardless of the variation in the data.
  We use our methods to re-evaluate the influential study by \cite{maspallais2017aer} on the valuation for workplace amenities.
  Most of their conclusions survive without the logistic distributional assumption.
  The main exceptions are the valuation of overtime work, for which the experiment offered only two prices, as well as some gender differences, which our distribution-free methods suggest may be artifacts of the logit functional form.
}

\vspace*{\fill}
\noindent\textbf{JEL classification:} C14; C25; C90; J32

\noindent\textbf{Keywords:} \MYKEYWORDS
\newpage

\onehalfspacing

\section{Introduction}
\label{sec:intro}

Experimental methods are prized in large part because they can be evaluated nonparametrically, without auxiliary functional form assumptions \citep{lalonde1986taer, burtless1995joep, imbensrubin2015}.
A choice experiment is a popular experimental approach in which individuals are asked to make a choice from a set of options with randomly assigned prices or other characteristics.
In contrast to most other experiments, choice experiments are usually evaluated under parametric distributional assumptions that translate choice frequencies into preference intensities (valuations).
In this paper, we develop distribution-free methods for evaluating choice experiments in which the choice decision is binary (dichotomous).

Choice experiments have long been used in environmental economics, especially in contingent valuation studies \citep{arrowsolowportneyleamerradnerschuman1993fr, carsonetal2003eare}, and in health economics \citep{debekker-grobryangerard2012he}.
They are also used in a dizzying array of other fields, from dentistry \citep{boyersvanderpolwatsonlamontgoulaoetal2021jdr}, to food science \citep{guneygiraldo2019bfj}, to addiction medicine \citep{berriganzucchelli2022daad}, to name just a few.
More recently, there has been a resurgence of interest in choice experiments in labor economics \citep{maspallais2017aer, wiswallzafar2018qje, mahmudgutierrezkumarnataraj2021twber, maestasmullenpowellvonwachterwenger2023aer, drakethakralto2025wp}.
\cite{maspallais2017aer} argue that designing natural field experiments in which individuals make (or believe they make) real labor supply choices helps address well-known critiques of stated valuation approaches \citep{mcfadden1994ajoae, hausman2012joep}.

The evaluation of binary choice experiments was originally developed by \cite{bishopheberlein1979ajoae}, \cite{hanemann1984ajoae}, and \cite{cameron1988joeeam}.
Focusing on binary decisions is common due to its simplicity and perceived incentive compatibility \citep[][Recommendation 8]{carsongroveslist2014jotaoeare, johnstonetal2017jotaoeare}.
The typical approach is to estimate a binary outcome logit model in which one of the features of a choice is its randomly varied price.
The latent logistically distributed random variable is interpreted as willingness-to-pay (WTP).
The model and estimated coefficients are then used to estimate the mean, standard deviation, and quantiles of WTP based on the assumed logistic distribution.
Practitioners routinely express concern over the role of these distributional assumptions and recommend estimating distribution-free models \citetext{see Recommendation 16 and pp.~360--361 in \citealp{johnstonetal2017jotaoeare}; see also \citealp{freedman2008}}.
A major obstacle to doing so is the fact that features of the WTP distribution are generally only partially identified without parametric distributional assumptions.

It is known that the distribution function of WTP is bounded between two step functions determined by the choice shares at the observed prices \citep{bomanbostedtkristrom1999le, manskitamer2002e, bhattacharya2021e}.
The implied bounds on the mean were derived by \cite{greenjacowitzkahnemanmcfadden1998raee} and \cite{bomanbostedtkristrom1999le}, and shown to be sharp by \cite{magnacmaurin2008roes}.
We show that every distribution function between the two step functions is consistent with the data, which implies that the bounds are \emph{uniformly} sharp in the sense of \cite{firporidder2019joe}.
We use this result to derive sharp bounds on the variance, drawing on \cite{stoye2010qe} and the literature on imprecise probabilities \citep{langewischchoobineh2004itosmac_pasah,kreinovichxiangferson2006ijoar}.
We also derive sharp bounds on the quantiles using a set-valued definition of the quantile that is invariant to relabeling the choice.

We develop approaches to estimation and inference under two different frameworks.

First, we consider estimation and inference approaches in which the choice shares are parameterized, but the distribution of WTP is left unspecified.
The motivation for this approach is a separation between the choice shares, which are nonparametrically point identified, and features of the WTP distribution, which are not.
Using a parametric model, such as a logit, then operates transparently as a means of dimension reduction, while playing no additional role in isolating the distribution of WTP.\@
The inference problem is still a non-standard one due to partial identification, but is simplified by the fact that typical parametric models make it credible to assume that the choice shares are ``regular,'' in that they are strictly monotone and bounded away from zero and one.

Then, we consider fully nonparametric approaches that also estimate choice shares nonparametrically.
These estimators can lead to estimated choice shares that are not increasing (even if the model is correctly specified), straining the regularity assumption for the choice shares, and leading to sample-analog bounds that cross or are undefined.
We develop confidence sets that accommodate in-sample violations of the shape restrictions and remain valid as long as the model is correctly specified in the population.

We use our methods to re-evaluate the influential choice experiment used by \cite{maspallais2017aer} to estimate the value for alternative work arrangements.
We are able to confirm most of their qualitative conclusions while removing their logistic distributional assumption.
One exception is with overtime work, which only had two randomized prices in the experiment.
We find that the authors' estimates of the value of overtime work are heavily driven by extrapolation manufactured by the logistic distribution; without it, we find that the data is consistent with mean WTP to avoid overtime that is anywhere from moderately negative to strongly positive.
The other exception is gender differences in the WTP to work from home or to avoid employer discretion, both of which have little evidence without the logit distribution.

Our paper is related to a methodological literature on distribution-free methods for discrete choice analysis.
Most relevant to our setting are methods that focus on the distribution of latent valuations for binary choice experiments, many of which have been developed in the contingent valuation literature.\footnote{
  This contrasts with distribution-free methods that focus on identification of index coefficients, such as \cite{manski1975joe, manski1985joe}, \cite{horowitz1992e}, or \cite{komarova2013joe}.
}
\cite{kristrom1990le} proposes linearly interpolating the distribution function of WTP between observed prices, which effectively assumes that WTP is uniformly distributed between them; see also \cite{duffieldpatterson1991le} and \cite{hanemannkanninen2001veptapotcvmitueadc}.
\cite{cosslett1983e} and \cite{watanabe2010ajoae} show that mean WTP is nonparametrically point identified when prices are drawn from a continuous distribution whose support covers that of WTP, and \cite{lewbelmcfaddenlinton2011joe} estimate moments and quantiles under a related asymptotic large-support assumption on prices.
All of these papers make sufficient assumptions to ensure point identification.
In statistics, the same data structure arises in bioassay \citep{ayeretal1955taoms} and is known as current status data in survival analysis \citep{groeneboomjongbloed2015as}, with the dose or monitoring time playing the role of price.
Analyses of current status data typically also assume a continuously distributed monitoring time \citep[see][p.~46]{tangbanerjeekosorok2012taos}, whereas a choice experiment has only a few prices.

We focus on partial identification, so our work is more closely related to the previously mentioned papers by \cite{greenjacowitzkahnemanmcfadden1998raee}, \cite{bomanbostedtkristrom1999le}, \cite{magnacmaurin2008roes}, and \cite{bhattacharya2021e}.
We develop inference methods for bounds that have analytical characterizations, in contrast to a literature that develops computational approaches, such as \cite{manski2007ier}, \cite{chesherrosensmolinski2013qe}, \cite{tebalditorgovitskyyang2023e}, and \cite{kamatnorris2026roes}.
The benefit of our narrower identification focus is that the statistical inference problem is more tractable.

Recent work by \cite{thakralto2026wpa} also derives distribution-free bounds in binary choice experiments.
Their focus is on extending the standard model to accommodate choice errors, whereas our focus is on statistical inference in the standard model without choice errors.
The authors do not consider inference or sampling uncertainty for any of their bounds.
Without choice errors, the bounds they derive for the mean coincide with those of \cite{greenjacowitzkahnemanmcfadden1998raee}.
Their bounds on quantiles coincide with ours except when a choice share equals the quantile level, a difference that arises because they use the conventional single-valued definition of quantiles, which is not invariant to relabeling.
They do not show that their bounds are sharp.
They apply their results to \cite{maspallais2019aeri}, which is a different (but related) application from \cite{maspallais2017aer}, the application that we consider.

The organization of the paper is as follows.
In Section \ref{sec:model}, we review standard evaluation approaches for binary choice experiments.
Section \ref{sec:npbounds} derives bounds on features of the WTP distribution.
Section \ref{sec:estimation} discusses different estimators of the choice shares and introduces the idea of ``regular'' choice shares.
Section \ref{sec:estinf:param} develops inference procedures for regular choice shares, while Section \ref{sec:estinf:nonparam} extends these procedures to non-regular choice shares.
Section \ref{sec:application} uses our results to reanalyze \cite{maspallais2017aer}.
Section \ref{sec:conclusion} contains some brief concluding remarks.

\section{Binary Choice Experiments}
\label{sec:model}

In this section, we define the primitive objects of a binary choice experiment and review parametric identification of the willingness-to-pay (WTP) distribution.
The approach is originally due to \cite{hanemann1984ajoae} and \cite{cameron1988joeeam}.

\subsection{Choices}

Individual $i$ is asked to make a binary decision that depends on a price, $P_{i}$, that has support $\P$.
Let $Y_{i}(p)$ on $\{0,1\}$ denote the choice they would make if presented with price $p$.
Their actual choice is $Y_{i} \equiv Y_{i}(P_{i})$.
In the application of \cite{maspallais2017aer}, the binary decision is whether to accept a job with a particular amenity ($Y_{i} = 1$) when the wage is $P_{i}$.
We reanalyze this application in Section \ref{sec:application}.

The setting is experimental and prices are assumed to be randomly assigned.
\renewcommand*{\theassumption}{RA}
\begin{assumption}
  \label{as:ra}
  \textbf{(Random assignment)}
  The price $P_{i}$ is independent of $\{Y_{i}(p) : p \in \P\}$.
\end{assumption}
\noindent Random assignment implies that the causal effect of $P_{i}$ on the binary decision $Y_{i}$ is point identified as a difference in means:
\begin{align*}
  \Prob[Y_{i}(p^{\prime}) = 1]
  -
  \Prob[Y_{i}(p) = 1]
  =
  \Prob[Y_{i} = 1 \mid P_{i} = p^{\prime}]
  -
  \Prob[Y_{i} = 1 \mid P_{i} = p].
\end{align*}
This is an extensive-margin measure of how much price affects choosing the amenity.
The object of a choice experiment is typically to measure the intensity of preference for an amenity, as reflected through the distribution of WTP.
A simple potential outcomes model is not sufficient for this purpose because it does not describe how choices are made.

\subsection{Threshold-crossing model of valuations}
\label{sec:valuations-model}

Let $V_{i}$ denote individual $i$'s willingness-to-pay (or valuation) for $Y_{i}$. Let $B_{i} \in \{0, 1\}$ denote $i$'s \emph{tie-breaker}: the choice they would make in the event of indifference. We assume that potential choices are governed by a threshold-crossing model.
\renewcommand*{\theassumption}{TC}
\begin{assumption}
  \label{as:tc}
  \textbf{(Threshold crossing)} For a pair of random variables $(V_{i}, B_{i})$ on $\reext \times \{0, 1\}$, where $\reext$ is the extended real line, potential choices are given by
  \begin{align}
    \label{eq:binary-choice-model}
    Y_{i}(p) = \IndicSmall{V_{i} > p} + \IndicSmall{V_{i} = p}B_{i}.
  \end{align}
\end{assumption}
\noindent As a model of preferences, \eqref{eq:binary-choice-model} posits that all individuals are weakly more likely to choose the amenity when faced with a lower price.
This seems like an unobjectionable assumption when $P_{i}$ truly reflects a price, but could be more controversial if the randomly assigned incentive $P_{i}$ represents some other adjustment to the choice environment.\footnote{
  \cite{bhattacharya2015e} shows that this structure follows from utility maximization whenever utility is continuous and strictly increasing in the numeraire, without any restrictions on preference heterogeneity or income effects, so that $V_{i}$ can be interpreted as an equivalent variation.
}
In Appendix \ref{sec:inattention}, we modify model \eqref{eq:binary-choice-model} to account for the possibility that an unknown proportion of individuals are inattentive to $P_{i}$, a common concern in choice experiments \citep[][Section 5.4]{johnstonetal2017jotaoeare}.

Denote the WTP distribution by $F(p) \equiv \Prob[V_{i} \leq p]$. Together with Assumption \ref{as:ra}, Assumption \ref{as:tc} implies that
\begin{align}
  \Prob[Y_{i} = 0 \mid P_{i} = p] &= \Prob[Y_{i}(p) = 0] \nonumber \\
  &= \Prob[\IndicSmall{V_{i} > p} + \IndicSmall{V_{i} = p}B_{i} = 0] \nonumber \\
  &= F(p) - \Prob[V_{i} = p, B_{i} = 1].
  \label{eq:wtp-distr-point-id}
\end{align}
If $F$ is continuous, so that the second term has probability zero, then $F(p)$ is nonparametrically point identified at all prices $p \in \P$.
In order to point identify a summary measure of $F$ (such as its mean), the researcher must decide how to extrapolate from prices $p \in \P$ to all other prices.

The extrapolation problem is a consequence of limited price support.
If prices are continuously distributed with a support that contains the support of $V_{i}$, then \eqref{eq:wtp-distr-point-id} point identifies $F$ everywhere, so that any feature of $F$ is also point identified.
\cite{cosslett1983e}, \cite{watanabeasano2009eare}, and \cite{watanabe2010ajoae} develop estimators premised on continuous variation.
Our motivation is a choice experiment in which the researcher is constrained to offer a small, finite grid of prices, so that continuous variation is unavailable.

\subsection{Parametric identification}
\label{sec:paramid}

The standard way to extrapolate with limited price variation is by imposing a parametric assumption.
In this section, we consider the case in which $V_{i}$ is assumed to be logistically distributed, as in
\cite{maspallais2017aer}, following \cite{hanemann1984ajoae}, \cite{cameronjames1987troeas}, and \cite{cameron1988joeeam}.
Similar arguments apply to other parameterizations.

Let $U_{i}$ be a standard logistic random variable with location parameter zero and scale parameter one.
Suppose valuations can be expressed as
\begin{align}
  V_{i} = \frac{U_{i} - \alpha}{\beta},
  \label{eq:logistic-valuations}
\end{align}
for some $\alpha \in \re$ and $\beta > 0$. Then $V_{i}$ is a logistic random variable with location parameter $-\alpha / \beta$ and scale parameter $1 / \beta$. In particular, by \eqref{eq:wtp-distr-point-id} we have that for $p \in \P$,
\begin{align*}
  \Prob[Y_{i} = 0 \mid P_{i} = p]
  =
  F(p)
  =
  \Lambda(\alpha + \beta p),
\end{align*}
where $\Lambda(u) \equiv 1/(1+\exp(-u))$ is the standard logistic function. In this example, $\alpha$ and $\beta$ are point identified so long as $\P$ contains two distinct prices.

The parametric assumption in \eqref{eq:logistic-valuations} ensures that point identification of $\alpha$ and $\beta$ suffices to point identify the entire WTP distribution.
Many features of $F$ can be expressed as smooth functions of $\alpha$ and $\beta$, including mean WTP,
\[
  \Exp[V_{i}] = -\frac{\alpha}{\beta},
\]
the standard deviation of WTP,
\[
  \Std[V_{i}] = \frac{\pi}{\beta\sqrt{3}} \approx \frac{1}{.55 \beta},
\]
and the $r$th quantile of WTP for $r \in (0, 1)$,
\begin{align*}
  F^{-1}(r)
  =
  \frac{\Lambda^{-1}(r) - \alpha}{\beta} = \frac{1}{\beta}\left(\log\left(\frac{r}{1-r}\right) - \alpha \right).
\end{align*}
Estimation and inference through maximum likelihood and the delta method are straightforward.
However, the validity of this approach depends on the assumed logistic distribution.

\section{Nonparametric Bounds on Willingness-to-Pay}
\label{sec:npbounds}

In this section, we derive uniformly sharp bounds on the distribution of WTP without restricting that distribution to be in any specific parametric family.
We use these bounds to derive sharp bounds on the mean, variance, and quantiles of the distribution of WTP.
Reporting all three measures of WTP has been argued to be important for contingent valuation studies \citep[Recommendation 18]{johnstonetal2017jotaoeare}.

\subsection{Notation}
\label{sec:npbounds:setup}

We assume that the support of $P_{i}$ is discrete and finite with $J \geq 1$ distinct prices
\[
  \P = \{p_{1},p_{2},\dots,p_{J}\}
\]
labeled in increasing order, so that $-\infty < p_{1} < \dots < p_{J} < +\infty$. For $j \in \{1,\dots,J\}$, denote the share of individuals who would not choose the amenity at price $p_{j}$ by
\begin{align}
  s_{j} \equiv \Prob[Y_{i}(p_{j}) = 0] = \Prob[Y_{i} = 0 \mid P_{i} = p_{j}],
  \label{eq:choice-share-defn}
\end{align}
where the last equality follows from Assumption \ref{as:ra}. Our analysis employs two extremal ``choke prices'' $p_{0}$ and $p_{J+1}$ under which all individuals would either choose the amenity or not choose the amenity, respectively.
We state this as the following assumption for reference, although the condition is sufficiently flexible that it is not necessarily an assumption.

\renewcommand*{\theassumption}{CP}
\begin{assumption}
  \label{as:cp}
  \textbf{(Choke prices)}
  There are known choke prices $p_{0} < p_{1}$ and $p_{J+1} > p_{J}$ such that
  \begin{align*}
    s_{0} &\equiv \Prob[Y_{i}(p_{0}) = 0] = 0, \\
    \text{and} \quad s_{J+1} &\equiv \Prob[Y_{i}(p_{J+1}) = 0] = 1.
  \end{align*}
  These choke prices could be $p_{0} = -\infty$ and $p_{J+1} = +\infty$.
\end{assumption}

\noindent Both choke prices are assumed to be known to the researcher.
All of our analysis allows the researcher to set one or both of the choke prices to be infinite, in which case Assumption \ref{as:cp} is not a substantive assumption.
The restrictiveness of Assumption \ref{as:cp} is therefore entirely at the discretion of the researcher.

Let $\F$ denote the set of all univariate distribution functions on the extended real line, $\reext \equiv \re \cup \{-\infty, +\infty\}$.
A function $G : \reext \to [0, 1]$ belongs to $\F$ if and only if it is weakly increasing, continuous from the right, and satisfies $G(+\infty) = 1$.\footnote{
  Because $G \in \F$ is a distribution function on the \emph{extended} real line, we allow it to have point masses at $\pm \infty$ to represent the case in which there are individuals who would not choose (or would always choose) the amenity at any finite price.
  This means that it is possible that $\lim_{v \rightarrow -\infty} G(v) > 0$ and $\lim_{v \rightarrow +\infty} G(v) < 1$, unlike a distribution defined only on the real line.
}
The identified set for $F$, denoted by $\Fid$, is the subset of $\F$ consistent with Assumptions \ref{as:ra}, \ref{as:tc}, \ref{as:cp}, and the observed conditional distribution of $Y_{i}$ given $P_{i}$.

\subsection{The distribution function}
\label{sec:npbounds:df}

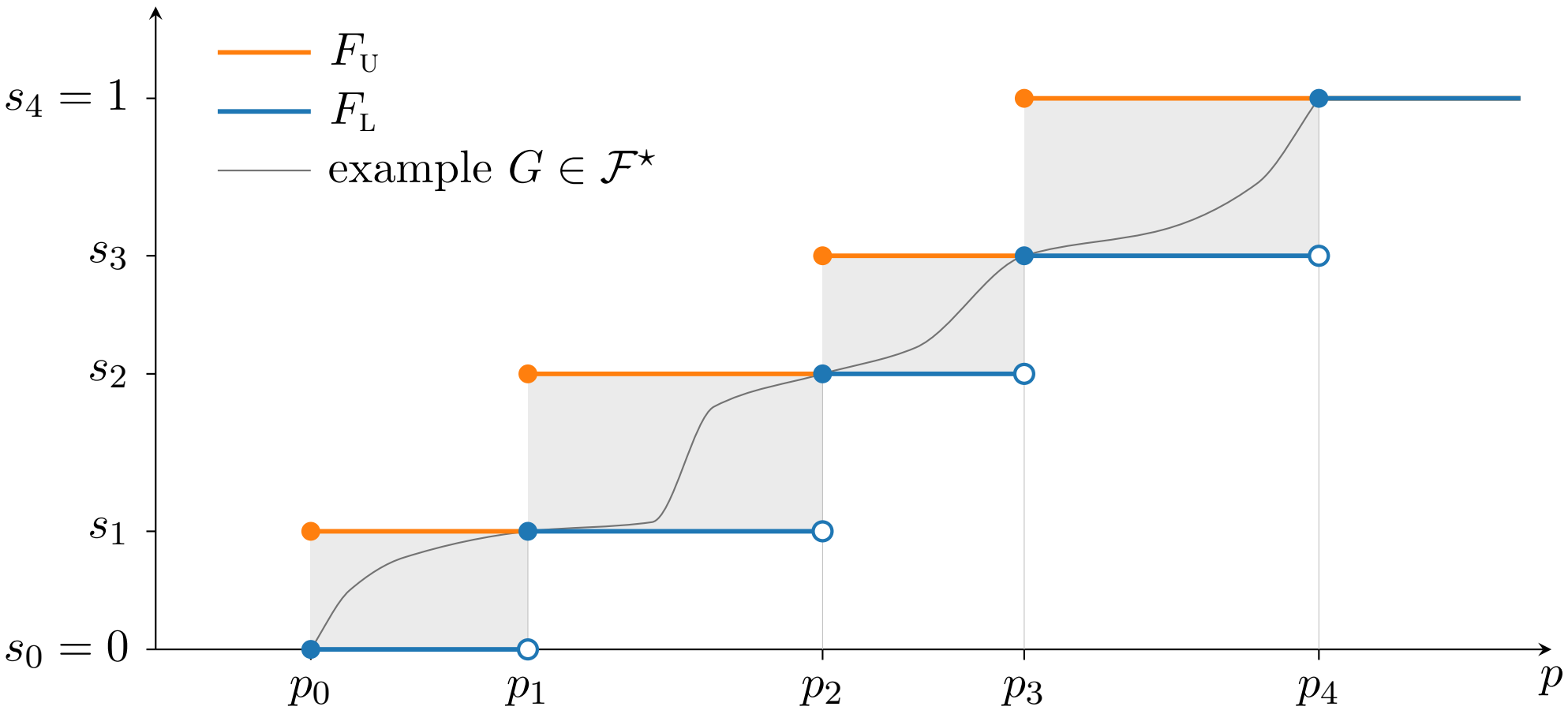
\begin{figure}[t!]
  \centering
  \caption{The bounding distributions in Proposition \ref{prop:bounds-on-df}}
  \label{fig:bounding-dists}
  \begin{tikzpicture}[
    x = 1.3cm, y = 1.1cm,
    >= stealth,
    every node/.style = {font = \small},
    lb/.style = {draw = tabblue, line width = 1.1pt},
    ub/.style = {draw = taborange, line width = 1.1pt},
    cl/.style = {circle, inner sep = 0pt, minimum size = 4.5pt},
  ]
  \definecolor{tabblue}{RGB}{31,119,180}
  \definecolor{taborange}{RGB}{255,127,14}

  \def\px{{1, 2.4, 4.3, 5.6, 7.5}}
  \def\sy{{0, 0.9, 2.1, 3.0, 4.2}}

  \foreach \j in {0, ..., 3} {
    \pgfmathsetmacro{\xa}{\px[\j]}
    \pgfmathsetmacro{\xb}{\px[\j + 1]}
    \pgfmathsetmacro{\ya}{\sy[\j]}
    \pgfmathsetmacro{\yb}{\sy[\j + 1]}
    \fill[black!8] (\xa, \ya) rectangle (\xb, \yb);
  }

  \draw[->] (0, 0) -- (9, 0) node[below] {$p$};
  \draw[->] (0, 0) -- (0, 4.9);
  \foreach \j in {0, ..., 4} {
    \pgfmathsetmacro{\xa}{\px[\j]}
    \pgfmathsetmacro{\ya}{\sy[\j]}
    \draw (\xa, 0) -- (\xa, -0.08) node[below] {$p_{\j}$};
    \draw (0, \ya) -- (-0.06, \ya);
    \draw[black!25, very thin] (\xa, 0) -- (\xa, \ya);
  }
  \node[left] at (-0.06, 0) {$s_{0} = 0$};
  \node[left] at (-0.06, 0.9) {$s_{1}$};
  \node[left] at (-0.06, 2.1) {$s_{2}$};
  \node[left] at (-0.06, 3.0) {$s_{3}$};
  \node[left] at (-0.06, 4.2) {$s_{4} = 1$};

  \draw[black!55, thin] (1, 0)
  .. controls (1.083, 0.150) and (1.167, 0.365) .. (1.25, 0.45)
  .. controls (1.367, 0.569) and (1.483, 0.657) .. (1.6, 0.7)
  .. controls (1.867, 0.799) and (2.133, 0.865) .. (2.4, 0.9)
  .. controls (2.667, 0.935) and (2.933, 0.925) .. (3.2, 0.97)
  .. controls (3.333, 0.992) and (3.467, 1.768) .. (3.6, 1.85)
  .. controls (3.833, 1.993) and (4.067, 2.020) .. (4.3, 2.1)
  .. controls (4.500, 2.169) and (4.700, 2.200) .. (4.9, 2.3)
  .. controls (5.133, 2.417) and (5.367, 2.915) .. (5.6, 3.0)
  .. controls (5.900, 3.109) and (6.200, 3.103) .. (6.5, 3.2)
  .. controls (6.700, 3.264) and (6.900, 3.378) .. (7.1, 3.55)
  .. controls (7.233, 3.664) and (7.367, 3.983) .. (7.5, 4.2)
  -- (8.8, 4.2);

  \foreach \j in {0, ..., 3} {
    \pgfmathsetmacro{\xa}{\px[\j]}
    \pgfmathsetmacro{\xb}{\px[\j + 1]}
    \pgfmathsetmacro{\yb}{\sy[\j + 1]}
    \draw[ub] (\xa, \yb) -- (\xb, \yb);
    \node[cl, fill = taborange] at (\xa, \yb) {};
  }
  \draw[ub] (7.5, 4.2) -- (8.8, 4.2);

  \foreach \j in {0, ..., 3} {
    \pgfmathsetmacro{\xa}{\px[\j]}
    \pgfmathsetmacro{\xb}{\px[\j + 1]}
    \pgfmathsetmacro{\ya}{\sy[\j]}
    \pgfmathsetmacro{\yb}{\sy[\j + 1]}
    \draw[lb] (\xa, \ya) -- (\xb, \ya);
    \node[cl, draw = tabblue, fill = white, thick] at (\xb, \ya) {};
  }
  \draw[lb] (7.5, 4.2) -- (8.8, 4.2);

  \foreach \j in {0, ..., 4} {
    \pgfmathsetmacro{\xa}{\px[\j]}
    \pgfmathsetmacro{\ya}{\sy[\j]}
    \node[cl, fill = tabblue] at (\xa, \ya) {};
  }

  \begin{scope}[shift = {(0.4, 4.55)}]
    \draw[ub] (0, 0) -- (0.6, 0) node[right, black] {$\Fub$};
    \draw[lb] (0, -0.45) -- (0.6, -0.45) node[right, black] {$\Flb$};
    \draw[black!55, thin] (0, -0.9) -- (0.6, -0.9)
    node[right, black] {example $G \in \Fid$};
  \end{scope}
\end{tikzpicture}

  \begin{minipage}[t]{1\columnwidth}
    \footnotesize
    \itshape
    Notes: Illustration with $J = 3$ observed prices and finite choke prices.
    The shaded boxes show the region \textup{$\Flb(p) \leq G(p) \leq \Fub(p)$} that contains every $G \in \Fid$.
  \end{minipage}
\end{figure}

The following proposition provides a sharp characterization of $\Fid$, which is illustrated in
Figure \ref{fig:bounding-dists}.

\begin{proposition}
  \label{prop:bounds-on-df}
  Suppose that Assumptions \ref{as:ra}, \ref{as:tc}, and \ref{as:cp} are satisfied. Let
  \begin{align*}
    \Flb(p) &\equiv \IndicSmall{p_{J+1} \leq p} + \sum_{j=0}^{J}\IndicSmall{p_{j} \leq p < p_{j+1}}s_{j} \\
    \text{and}
    \quad
    \Fub(p) &\equiv \IndicSmall{p_{J+1} \leq p} + \sum_{j=0}^{J}\IndicSmall{p_{j} \leq p < p_{j+1}}s_{j+1}.
  \end{align*}
  Then the identified set for $F$ is given by
  \[
    \Fid = \{G \in \F : \Flb(p) \leq G(p) \leq \Fub(p) \text{ for all } p \in \reext\}.
  \]
  The bounds $\Flb, \Fub \in \Fid$ are themselves distribution functions in the identified set, so they are uniformly sharp in the sense of \citet[][Definition 2]{firporidder2019joe}.\footnote{
    With finite choke prices, $\Flb$ and $\Fub$ place no mass at $\pm\infty$, so they are uniformly sharp even among distributions on $\re$.
    With an infinite choke price, they can place mass at $\pm\infty$; for example, if $p_{0} = -\infty$, then $\lim_{p \downarrow -\infty} \Fub(p) = s_{1}$.
    Among distributions on $\re$, they are then pointwise but not uniformly sharp, which shows that the limit conditions in \citet[][Theorem 2]{firporidder2019joe} need not hold.
  }
\end{proposition}

Proposition \ref{prop:bounds-on-df} forms the basis of the subsequent analysis.
The tie-breaker $B_{i}$ ensures that both $\Flb$ and $\Fub$ are members of $\Fid$.
If we were to assume that $B_{i} = 0$ for all $i$, then \eqref{eq:wtp-distr-point-id} would imply $F(p_{j}) = s_{j}$, whereas $\Fub(p_{j}) = s_{j+1}$.
The identified set would contain distributions arbitrarily close to $\Fub$, but not $\Fub$ itself.
Assuming $B_{i} = 1$ for all $i$ would exclude $\Flb$ in the same way.
The bounds on the features of $F$ that we consider below would be unchanged, but some would no longer be attained; for example, the identified set for the mean would be half-open.

\subsection{The mean}
\label{sec:npbounds:mean}

For any $G \in \F$, let $m(G)$ denote the (possibly infinite) mean of $G$, if it exists.
The identified set for $m(F)$ is defined as
\[
  \Mid
  \equiv
  \left\{
    m(G) : \text{$G \in \Fid$ such that $m(G)$ exists}
  \right\}.
\]
Since $m$ is increasing in the first-order stochastic dominance order, Proposition \ref{prop:bounds-on-df} immediately provides sharp bounds on mean WTP as the means of $\Fub$ and $\Flb$, respectively \citep{manski2003}.

\begin{proposition}
  \label{prop:mean}
  Suppose that Assumptions \ref{as:ra}, \ref{as:tc}, and \ref{as:cp} are satisfied.
  Then
  \begin{align*}
    \Mid
    =
    [m(\Fub), m(\Flb)]
    =
    \left[
      \sum_{j=0}^{J} (s_{j+1} - s_{j})p_{j},
      \sum_{j=0}^{J} (s_{j+1} - s_{j})p_{j+1}
    \right],
  \end{align*}
  where the above expressions use the convention that $0 \times \pm\infty \equiv 0$.
  The length of the identified set is
  \begin{align}
    \label{eq:length-of-mean-id-set}
    m(\Flb) - m(\Fub) = \sum_{j=0}^{J} (s_{j+1} - s_{j})(p_{j+1} - p_{j}).
  \end{align}
\end{proposition}

All components of the lower bound are determined by the observed data, except potentially for $p_{0}$.
If $s_{1} = 0$, so that the lowest observed price $p_{1}$ is itself a choke price, then $p_{0}$ drops out of the expression.
Otherwise, the lower bound of $\Mid$ will be an affine function of $p_{0}$, with slope given by the share $s_{1}$ of individuals who do not choose the amenity at the lowest observed price.
Setting $p_{0} = 0$, which is reasonable if the amenity is an uncontroversial ``good,'' produces the \cite{turnbull1976jotrsssb} lower bound, which is commonly reported in the contingent valuation literature \citep{haabmcconnell1997joeeam, haabmcconnell2002veanrteonv}.
If the researcher is unwilling to specify a lower choke price, so that $p_{0} = -\infty$, then the lower bound is completely uninformative whenever $s_{1} > 0$.
Symmetric statements apply to the upper bound with respect to the choke price $p_{J+1}$.\footnote{
  If both choke prices are finite, then the midpoint of $\Mid$ is the mean of the distribution function that interpolates linearly between the choice shares at adjacent prices.
  This is the basis of the estimator proposed by \cite{kristrom1990le}; see also \cite{duffieldpatterson1991le} and \cite{hanemannkanninen2001veptapotcvmitueadc}.
  Proposition \ref{prop:mean} shows that this estimator selects one point from the identified set based on the implicit distributional assumption that WTP is uniformly distributed between adjacent prices.
}

An important implication of Proposition \ref{prop:mean} is that in the absence of an assumed or observed choke price, a binary choice experiment contains no information about the mean WTP \citep[][p.~259]{haabmcconnell1997joeeam}.
Estimates of the mean are determined entirely by the tail behavior of an assumed parametric functional form, in the sense that any hypothetical value of mean WTP can always be justified by a distribution with appropriate tail behavior \citep{manski1988jotasa}.\footnote{
  In the contingent valuation literature this is called the ``fat tail problem'' \citep{readyhu1995le}.
}
Such a distribution might appear bizarre, placing small amounts of mass far out in the tails.
If the researcher thinks that this possibility is unreasonable, then they should be willing to impose a priori choke prices that preclude it.

\subsection{The variance}
\label{sec:npbounds:variance}

\begin{figure}[t!]
  \centering
  \caption{Compressed and dispersed distributions}
  \label{fig:compressed-dispersed}
  \definecolor{tabblue}{RGB}{31,119,180}
\definecolor{taborange}{RGB}{255,127,14}
\tikzset{
  cdpanel/.style = {
    x = 0.66cm, y = 0.8cm,
    >= stealth,
    every node/.style = {font = \small},
    lb/.style = {draw = tabblue, line width = 1.6pt},
    ub/.style = {draw = taborange, line width = 1.6pt},
    lbfaint/.style = {draw = tabblue!35, line width = 0.6pt},
    ubfaint/.style = {draw = taborange!35, line width = 0.6pt},
    cl/.style = {circle, inner sep = 0pt, minimum size = 4.5pt},
    cls/.style = {circle, inner sep = 0pt, minimum size = 3.2pt},
  },
  cdbase/.pic = {
    \fill[black!8] (1, 0) rectangle (2.4, 0.9);
    \fill[black!8] (2.4, 0.9) rectangle (4.3, 2.1);
    \fill[black!8] (4.3, 2.1) rectangle (5.6, 3.0);
    \fill[black!8] (5.6, 3.0) rectangle (7.5, 4.2);
    \draw[->] (0, 0) -- (9, 0) node[below] {$p$};
    \draw[->] (0, 0) -- (0, 4.7);
    \foreach \x/\j in {1/0, 2.4/1, 4.3/2, 5.6/3, 7.5/4} {
      \draw (\x, 0) -- (\x, -0.08) node[below] {$p_{\j}$};
    }
    \foreach \y/\l in {0/0, 0.9/s_{1}, 2.1/s_{2}, 3.0/s_{3}, 4.2/1} {
      \draw (0, \y) -- (-0.08, \y) node[left] {$\l$};
    }
    \foreach \xa/\xb/\yy in {1/2.4/0, 2.4/4.3/0.9, 4.3/5.6/2.1, 5.6/7.5/3.0, 7.5/8.8/4.2} {
      \draw[lbfaint] (\xa, \yy) -- (\xb, \yy);
    }
    \foreach \xa/\xb/\yy in {1/2.4/0.9, 2.4/4.3/2.1, 4.3/5.6/3.0, 5.6/8.8/4.2} {
      \draw[ubfaint] (\xa, \yy) -- (\xb, \yy);
    }
  },
}

\begin{subfigure}[t]{0.49\textwidth}
  \centering
  \begin{tikzpicture}[cdpanel]
    \pic {cdbase};
    \draw[densely dashed, black!50] (3.4, 0) -- (3.4, 2.1);
    \draw (3.4, 0) -- (3.4, -0.08) node[below] {$q$};

    \draw[lb] (1, 0) -- (2.4, 0);
    \draw[lb] (2.4, 0.9) -- (3.4, 0.9);
    \foreach \xa/\xb/\yy in {3.4/4.3/2.1, 4.3/5.6/3.0, 5.6/8.8/4.2} {
      \draw[ub] (\xa, \yy) -- (\xb, \yy);
    }
    \foreach \x/\ya/\yb in {2.4/0/0.9, 3.4/0.9/2.1, 4.3/2.1/3.0, 5.6/3.0/4.2} {
      \node[cl, draw = black, fill = white, thick] at (\x, \ya) {};
      \node[cl, fill = black] at (\x, \yb) {};
    }

    \begin{scope}[yshift = -1.7cm, y = 0.55cm]
      \draw[black!40] (0, 0) -- (9, 0);
      \foreach \x/\m in {2.4/0.9, 3.4/1.2, 4.3/0.9, 5.6/1.2} {
        \draw[black, thick] (\x, 0) -- (\x, \m);
        \node[cls, fill = black] at (\x, \m) {};
      }
      \node[left, font = \footnotesize] at (0, 0.6) {mass};
    \end{scope}
  \end{tikzpicture}
  \caption{Compressed around $q$: $\Fc{q}$}
\end{subfigure}\hfill
\begin{subfigure}[t]{0.49\textwidth}
  \centering
  \begin{tikzpicture}[cdpanel]
    \pic {cdbase};
    \draw[densely dashed, black!50] (0, 1.5) -- (2.4, 1.5);
    \draw (0, 1.5) -- (-0.08, 1.5) node[left] {$r$};

    \draw[ub] (1, 0.9) -- (2.4, 0.9);
    \draw[black, line width = 1.6pt] (2.4, 1.5) -- (4.3, 1.5);
    \foreach \xa/\xb/\yy in {4.3/5.6/2.1, 5.6/7.5/3.0, 7.5/8.8/4.2} {
      \draw[lb] (\xa, \yy) -- (\xb, \yy);
    }
    \foreach \x/\ya/\yb in {1/0/0.9, 2.4/0.9/1.5, 4.3/1.5/2.1, 5.6/2.1/3.0, 7.5/3.0/4.2} {
      \node[cl, draw = black, fill = white, thick] at (\x, \ya) {};
      \node[cl, fill = black] at (\x, \yb) {};
    }

    \begin{scope}[yshift = -1.7cm, y = 0.55cm]
      \draw[black!40] (0, 0) -- (9, 0);
      \foreach \x/\m in {1/0.9, 2.4/0.6, 4.3/0.6, 5.6/0.9, 7.5/1.2} {
        \draw[black, thick] (\x, 0) -- (\x, \m);
        \node[cls, fill = black] at (\x, \m) {};
      }
      \node[left, font = \footnotesize] at (0, 0.6) {mass};
    \end{scope}
  \end{tikzpicture}
  \caption{Dispersed around $r$: $\Fd{r}$}
\end{subfigure}

\medskip
\begin{tikzpicture}[every node/.style = {font = \small}]
  \draw[draw = taborange, line width = 1.6pt] (0, 0) -- (0.6, 0)
  node[right, black] {follows $\Fub$};
  \draw[draw = tabblue, line width = 1.6pt] (3.0, 0) -- (3.6, 0)
  node[right, black] {follows $\Flb$};
  \draw[black, line width = 1.6pt] (6.0, 0) -- (6.6, 0)
  node[right, black] {equals $r$};
\end{tikzpicture}

  \begin{minipage}[t]{1\columnwidth}
    \footnotesize
    \itshape
    Notes: Compressed and dispersed distributions for the same observed prices and choice shares as in Figure \ref{fig:bounding-dists}.
    Each distribution function is drawn in the color of the bound it coincides with.
    The faint lines are $\Flb$ and $\Fub$.
    The lower plots show the probability mass that each distribution places at each point.
  \end{minipage}
\end{figure}
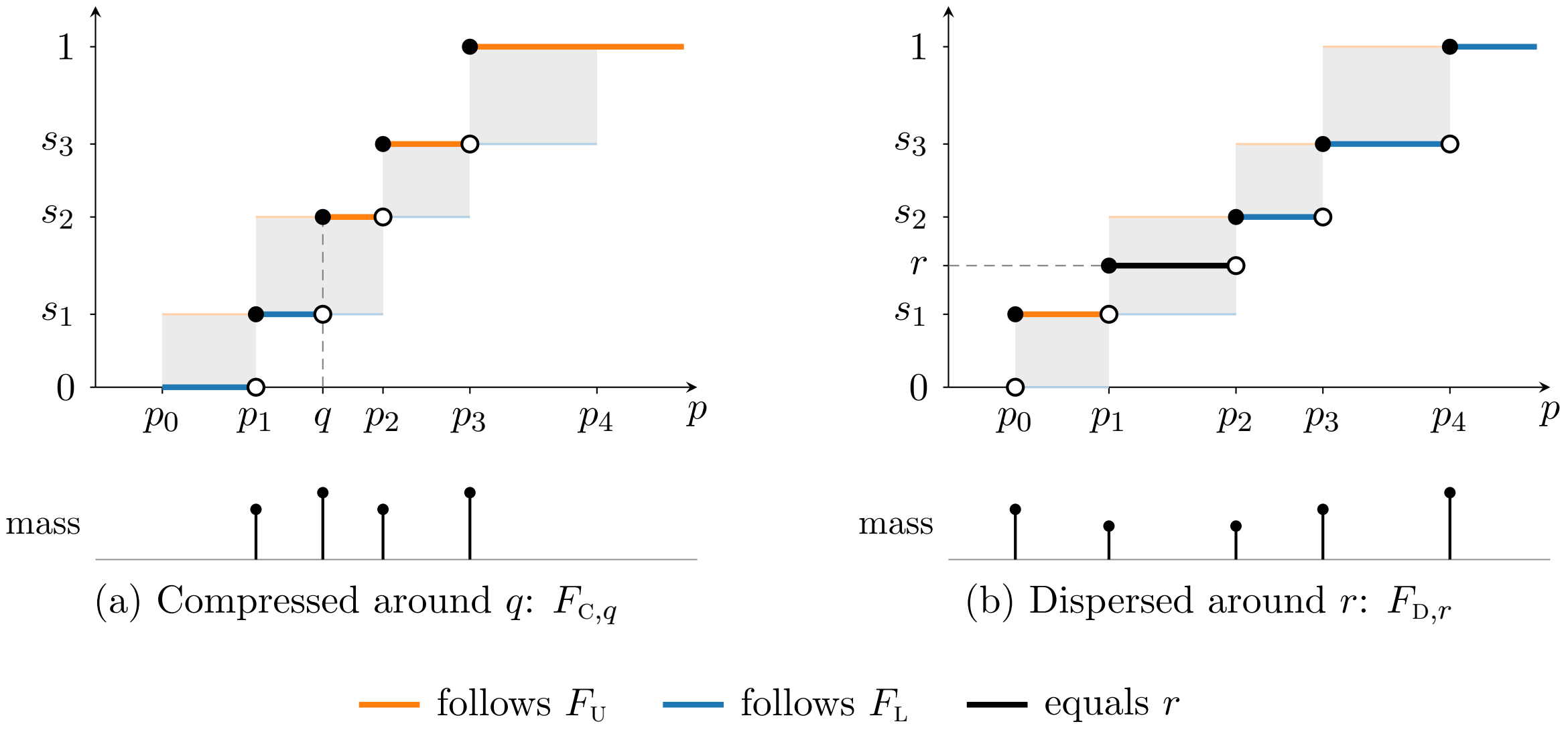

For any $G \in \F$, let $v(G)$ denote the (possibly infinite) variance of $G$, if it exists. The identified set for $v(F)$ is defined as
\[
  \Vid
  \equiv
  \left\{
    v(G) : \text{$G \in \Fid$ such that $v(G)$ exists}
  \right\}.
\]
\cite{stoye2010qe} showed that $\Vid$ can be characterized in terms of ``compressed'' and ``dispersed'' distributions derived from $\Fub$ and $\Flb$.\footnote{
  Note that \cite{stoye2010qe} uses the opposite labeling scheme from us, so that his $F_{U}$ is our $\Flb$ and his $F_{L}$ is our $\Fub$.
  Our scheme is motivated by pointwise comparisons, while Stoye's is motivated by first-order stochastic dominance comparisons.
}
For $q \in [p_{0}, p_{J+1}]$, define the compressed distribution around $q$ as
\[
  \Fc{q}(p)
  \equiv
  \begin{cases}
    \Flb(p), & p < q, \\
    \Fub(p), & q \leq p.
  \end{cases}
\]
For $r \in [0, 1]$ and $G \in \F$, let
\begin{equation}
  \begin{aligned}
    \label{eq:quantile-endpoints}
    \underline{Q}(r, G) &\equiv \inf\{p \in \reext : G(p) \geq r\} \\
    \text{and} \quad \overline{Q}(r, G) &\equiv \sup\{p \in \reext : G(p) \leq r \text{ or } p = -\infty\},
  \end{aligned}
\end{equation}
denote the left and right $r$th quantiles of $G$.
Define the dispersed distribution around $r$ as
\[
  \Fd{r}(p)
  \equiv
  \begin{cases}
    \Fub(p), & p < \underline{Q}(r, \Fub), \\
    r, & \underline{Q}(r, \Fub) \leq p < \overline{Q}(r, \Flb), \\
    \Flb(p), & \overline{Q}(r, \Flb) \leq p.
  \end{cases}
\]
These constructions are motivated by the observation that each $G \in \Fid$ places mass $s_{j+1} - s_{j}$ in each price bin $[p_{j}, p_{j+1}]$; different $G \in \Fid$ only differ in how they allocate mass within these bins.
The compressed distribution around $q$ allocates it as close to $q$ as possible, pushing mass towards the upper endpoints $p_{j+1}$ for bins with $p_{j+1} \leq q$ and towards the lower endpoints $p_{j}$ for bins with $p_{j} \geq q$.
The dispersed distribution around $r$ does the opposite, pushing mass towards the lower endpoint of bins with $s_{j+1} \leq r$, towards the upper endpoint of bins with $s_{j} \geq r$, and splitting the mass of the bin with $s_{j} < r < s_{j+1}$ between its two endpoints.
Figure \ref{fig:compressed-dispersed} illustrates.

If the choke prices $p_{0}$ and $p_{J+1}$ are finite, so that all the means and variances of the compressed and dispersed distributions exist and are finite, then it follows from \citet[][Theorem~2(i)]{stoye2010qe} that
\[
  \Vid
  =
  \left[\inf_{q \in [p_{0}, p_{J+1}]}v(\Fc{q}), \sup_{r \in [0, 1]}v(\Fd{r})\right].
\]
That is, the variance lower bound is the smallest variance among compressed distributions, while the variance upper bound is the largest variance among dispersed distributions.
In general, these optimization problems are not convex in $q$ or $r$; \citet[][p.~335]{stoye2010qe} suggests solving them through a one-dimensional grid search.

In the current case, however, the distributions in $\Fid$ have a known structure that has been studied in the literature on imprecise probabilities.
\citet[][Section~4, pp.~220--224]{kreinovichxiangferson2006ijoar} show that this allows the variance bounds to be characterized more explicitly: the lower bound places the mass in each bin at the point of the bin closest to the mean, the upper bound places it at the endpoint farther from the mean, and the mass is split when the mean is equal to the bin's midpoint.
The following proposition restates that characterization in terms of compressed and dispersed distributions, then extends it to infinite choke prices.

\begin{proposition}
  \label{prop:variance-solutions}
  Suppose that Assumptions \ref{as:ra}, \ref{as:tc}, and \ref{as:cp} are satisfied.
  Without loss of generality, if $s_{1} = 0$, let $p_{0}$ be finite, while if $s_{J} = 1$, let $p_{J+1}$ be finite. Let the ``midpoint'' distribution function be given by
  \[
    \Fm(p)
    \equiv
    \Indic{\frac{p_{J} + p_{J+1}}{2} \leq p} + \sum_{j=1}^{J}\Indic{\frac{p_{j-1} + p_{j}}{2} \leq p < \frac{p_{j} + p_{j+1}}{2}}s_{j}.
  \]
  Then
  \[
    \Vid
    =
    \begin{cases}
      \left[v(\Fc{q^{\star}}), +\infty\right], & \text{if $p_{0} = -\infty$ or $p_{J+1} = +\infty$,} \\
      \left[v(\Fc{q^{\star}}), v(\Fd{r^{\star}})\right], & \text{otherwise,}
    \end{cases}
  \]
  where
  \begin{itemize}
    \item $q^{\star} \in [p_{1}, p_{J}]$ is a solution to $m(\Fc{q}) = q$; a solution exists, and it is unique unless $s_{k} = 0$ and $s_{k+1} = 1$ for some $k \in \{1, \dots, J-1\}$; and
    \item $r^{\star} \in (0, 1)$ is a solution to either $m(\Fd{r}) = \overline{Q}(r, \Fm)$ or $\Fm(m(\Fd{r})) = r$; a solution exists and is unique.
  \end{itemize}
\end{proposition}

Proposition \ref{prop:variance-solutions} shows that the lower bound of the variance of WTP is attained by the compressed distribution $\Fc{q^{\star}}$ whose mean is equal to $q^{\star}$.
A consequence is that this lower bound does not depend on choke prices, because $q^{\star} \in [p_{1}, p_{J}]$.
On the other hand, the variance upper bound does depend on choke prices.
It is infinite if $p_{0} = -\infty$ and $s_{1} > 0$, or if $p_{J+1} = +\infty$ and $s_{J} < 1$.
When both choke prices are finite, the optimal dispersion parameter is either an interior solution $m(\Fd{r^{\star}}) = \overline{Q}(r^{\star}, \Fm)$, or a corner solution $\Fm(m(\Fd{r^{\star}})) = r^{\star}$.
In the case of an interior solution, the mean of the optimal dispersed distribution lies at the midpoint of some price bin $[p_{j}, p_{j+1}]$; this pushes as much of the probability mass away from the mean as possible. In the case of a corner solution, the variance upper bound is attained by simply setting $r^{\star} = s_{j}$ for some $j \in \{1, \dots, J\}$.

\subsection{The quantiles}
\label{sec:npbounds:quantiles}

The standard definition of a quantile is the left quantile function, $\underline{Q}(r, G)$, from \eqref{eq:quantile-endpoints}.
This definition is problematic for the current purposes because its identified set is not invariant (equivariant) to whether the amenity is labeled as $Y_{i} = 1$ or $Y_{i} = 0$.
We explain this point in more detail in Appendix \ref{sec:quantile-defn}.
In place of the standard definition, we use a set-valued definition of quantiles on the extended real line \citep{ehmgneitingjordankruger2016jotrsssbsm}.
This makes our arguments differ from prior distribution-free bounding arguments for quantiles in binary choice experiments \citep{haabmcconnell2002veanrteonv, crookerherriges2004eare, thakralto2026wpa}.\footnote{
  A consequence of this is that the bounds derived by \citet[][Theorem 2]{thakralto2026wpa} are narrower than those ahead in Proposition \ref{prop:quantile}, because they are bounds for $\underline{Q}(r,F)$, rather than for the quantile set $Q(r,F) = [\underline{Q}(r,F), \overline{Q}(r,F)]$ defined below.
  A smaller difference is that their quantile bounds do not allow for finite choke prices.
}

The set-valued definition takes $Q(r,G) \equiv [\underline{Q}(r,G), \overline{Q}(r,G)]$.
The identified set for $Q(r, F)$ is given by
\begin{align*}
  \Qid(r)
  \equiv
  \bigcup_{G \in \Fid} Q(r, G).
\end{align*}
First-order stochastic dominance arguments imply that $\Qid(r)$ only depends on the $r$th quantiles of the bounding distributions $\Fub$ and $\Flb$ from Proposition \ref{prop:bounds-on-df}.
\begin{proposition}
  \label{prop:quantile}
  Suppose that Assumptions \ref{as:ra}, \ref{as:tc}, and \ref{as:cp} are satisfied.
  Then for $r \in [0, 1]$,
  \begin{align*}
    \Qid(r)
    =
    \Big[&\underline{Q}(r, \Fub), \overline{Q}(r, \Flb)\Big] \\
    =
    \bigg[&\IndicSmall{r = 0}(-\infty) + \sum_{j=0}^J\IndicSmall{s_{j} < r \leq s_{j+1}}p_{j}, \\
    &\IndicSmall{r = 1}(+\infty) + \sum_{j=0}^J\IndicSmall{s_{j} \leq r < s_{j+1}}p_{j+1}\bigg],
  \end{align*}
  where the above expressions use the convention that $0 \times \pm\infty \equiv 0$.
\end{proposition}

Like the mean bounds, the lower quantile bound depends on the lower choke price $p_{0}$, but not on the upper choke price $p_{J+1}$, with the opposite being true for the upper quantile bound.
However, unlike the mean bounds, quantile bounds will still be informative for some quantiles $r$ even if choke prices are infinite.
In particular, the lower bound will be informative for $r > s_{1}$, while the upper bound will be informative for $r < s_{J}$. For ease of exposition, suppose that $s_{j} \neq r$ for all $j \in \{0, \dots, J+1\}$. Then the length of $\Qid(r)$ is given by $p_{k+1} - p_{k}$, where $k \in \{0, \dots, J\}$ is the unique index satisfying $s_{k} < r < s_{k+1}$. Whenever $k \notin \{0, J\}$, the length of the identified set for the $r$th quantile will not depend on choke prices at all.

\section{Choice Share Estimation}
\label{sec:estimation}

In the next two sections, we develop distribution-free methods for conducting inference on the mean, variance, and quantiles of WTP.
The methods are centered around estimation of the choice shares, $s_{j}$ for $j \in \{1, \dots, J\}$, which are point identified by the distribution of $Y_{i}$ given $P_{i} = p_{j}$.
We assume throughout that we observe an i.i.d.~sample $\{Y_{i}, P_{i}\}_{i=1}^n$.
Estimation of the choice shares is premised on the following assumption.

\renewcommand*{\theassumption}{FF}
\begin{assumption}
  \label{as:ff}
  \textbf{(Functional form)}
  For all $j \in \{1, \dots, J\}$,
  \begin{align}
    s_{j} = \lnk(\idx(p_{j}; \theta_{0})),
    \label{eq:ff-choice-shares}
  \end{align}
  where $\lnk : \re \to (0, 1)$ is a known, continuously differentiable distribution function with strictly positive derivative $\lnkd$, $\theta_{0} \in \re^{K}$ is an unknown parameter, and $\idx : \re \times \re^{K} \to \re$ is a known index function that is continuously differentiable in its second argument.
  The map $\theta \mapsto (\idx(p_{1}; \theta), \dots, \idx(p_{J}; \theta))$ is injective and its Jacobian has full column rank at $\theta_{0}$.
\end{assumption}

The leading example of Assumption \ref{as:ff} is the linear logit model used by \cite{maspallais2017aer}, in which $\lnk = \Lambda$ is the standard logistic function from Section \ref{sec:paramid}, $\theta = (\alpha, \beta)$, and $\idx(p; \theta) = \alpha + \beta p$.
A probit model instead takes $\lnk$ to be the standard normal distribution function.
At the other extreme, taking $\idx(p_{j}; \theta) = \theta_{j}$ with $K = J$ produces a fully nonparametric specification that makes Assumption \ref{as:ff} without loss of generality, as long as the choice shares are strictly between zero and one.
For parameterized cases, the other conditions in Assumption \ref{as:ff} require the parameterization to be smooth and non-redundant, so that $\theta$ is identified.

Even in parameterized cases, Assumption \ref{as:ff} is not at odds with our agenda of distribution-free inference.
Whereas the standard approach in equation \eqref{eq:logistic-valuations} of Section \ref{sec:paramid} assumes that $F(p)$ follows a parameterized logistic distribution for \emph{all} $p \in \re$, Assumption \ref{as:ff} only imposes a parametric form at the \emph{observed} prices $p_{1},\ldots,p_{J}$.
The crucial distinction is that choice shares at the observed prices are point identified, while those at unobserved prices are not.
Assumption \ref{as:ff} explicitly avoids extrapolating from the grid of observed prices to hypothetical prices that were not part of the experiment.
The role of the distributional assumption in extrapolation can be isolated by comparing point estimates from the standard approach with bounds that use the same estimated choice shares, but which avoid using the distributional assumption to extrapolate to other prices.
Imposing a functional form on the observed shares also comes with the practical benefit of increasing power through dimension reduction, something that will be evident in the application in Section \ref{sec:application}.

We consider estimation and inference with and without the assumption that the true choice shares at the observed prices---which are unknown but point identified---are strictly monotonic and interior to the unit interval.
\renewcommand*{\theassumption}{RS}
\begin{assumption}
  \label{as:rs}
  \textbf{(Regular shares)}
  $0 < s_{1} < s_{2} < \cdots < s_{J} < 1$.
\end{assumption}
\noindent
We say that choice shares are \emph{regular} when Assumption \ref{as:rs} holds.\footnote{
  The terminology is similar to that of \cite{yuschickliwong1998cjos}, who use the phrase ``regular points'' in their study of current status data with discrete monitoring times; see also \cite{maathuishudgens2011b}.
}
As a notational convention, we let $\S \equiv \{s \in \re^{J} : 0 \leq s_{1} \leq \dots \leq s_{J} \leq 1\}$ denote the order polytope, so that choice shares are regular if and only if $(s_{1},\ldots,s_{J})$ lies in $\interior(\S)$, the interior of $\S$.
Under Assumption \ref{as:ff}, Assumption \ref{as:rs} is equivalent to $\theta_{0} \in \ThetaRS$, where
\[
  \ThetaRS \equiv \{\theta \in \re^{K} : \idx(p_{j}; \theta) < \idx(p_{j+1}; \theta) \text{ for all } j \in \{1, \dots, J-1\}\}
\]
is an open set.
If $\idx(p; \theta) = \alpha + \beta p$, then $\ThetaRS = \re \times \re_{++}$, and Assumption \ref{as:rs} is satisfied if $\beta_{0} > 0$.
As this case suggests, Assumption \ref{as:rs} will tend to be more suitable in guiding finite-sample behavior when $\theta$ is more tightly parameterized; more flexible specifications will more frequently produce estimates on the boundary of $\S$, where the constraint binds and the normal approximation is unreliable, especially when there are many observed prices.

Under Assumptions \ref{as:ff} and \ref{as:rs}, we can estimate $\theta_{0}$ by maximum likelihood.
Let $\hat{\theta}_{n}$ denote the maximum likelihood estimator constrained to the closure of $\ThetaRS$.
Under standard conditions---which include Assumptions \ref{as:ff} and \ref{as:rs}---we have
\[
  \sqrt{n}(\hat{\theta}_{n} - \theta_{0}) \dlim \mathcal{N}(0, \Sigma_{0}).
\]
The asymptotic variance, $\Sigma_{0}$, can be estimated by the usual sandwich estimator $\hat{\Sigma}_{n} \equiv \hat{H}_{n}^{-1}\hat{S}_{n}\hat{H}_{n}^{-1}$, where $\hat{H}_{n}$ and $\hat{S}_{n}$ are the sample averages of the Hessian and of the outer product of the score of the log-likelihood, evaluated at $\hat{\theta}_{n}$.

Estimation and inference for choice shares then follow from the delta method.
Collect the observed prices and population choice shares into vectors $\boldsymbol{p} \equiv [p_{1},\ldots,p_{J}]'$ and $\cs \equiv [s_{1},\ldots,s_{J}]'$.
Let $\hat{\cs}_{n} \equiv [\lnk(\idx(p_{1}; \hat{\theta}_{n})),\ldots,\lnk(\idx(p_{J}; \hat{\theta}_{n}))]'$ denote the vector of estimated choice shares.
Applying the delta method gives
\[
  \sqrt{n}(\hat{\cs}_{n} - \cs)
  \dlim
  \diag\{
    \lnkd(\idx(\boldsymbol{p}; \theta_{0}))
  \}\nabla\idx(\theta_{0})\mathcal{N}(0, \Sigma_{0})
  \equiv
  \mathcal{N}(0, \Gamma_{0}),
\]
where $\diag\{\cdot\}$ constructs a square diagonal matrix from a vector, $\nabla\idx(\theta)$ denotes the $J \times K$ Jacobian of $\theta \mapsto \idx(\boldsymbol{p}; \theta)$, and $\Gamma_{0}$ denotes the resulting asymptotic variance matrix.
The natural estimator of $\Gamma_{0}$ is
\[
  \hat{\Gamma}_{n} \equiv \diag\{\lnkd(\idx(\boldsymbol{p}; \hat{\theta}_{n}))\}\nabla\idx(\hat{\theta}_{n})\hat{\Sigma}_{n}\nabla\idx(\hat{\theta}_{n})^{\prime}\diag\{\lnkd(\idx(\boldsymbol{p}; \hat{\theta}_{n}))\},
\]
which is consistent under standard assumptions.

In the saturated specification with $\idx(p_{j}; \theta) = \theta_{j}$, unconstrained maximum likelihood estimation of $\theta$ reduces to the (nonparametric) binning estimator of the choice shares
\[
  \hat{s}_{j,n}
  \equiv
  \frac{
    \sum_{i=1}^{n}\IndicSmall{P_{i} = p_{j}}(1 - Y_{i})
  }{
    \sum_{i=1}^{n}\IndicSmall{P_{i} = p_{j}}
  }.
\]
The estimated choice shares are asymptotically normal by the central limit theorem, whether or not Assumption \ref{as:rs} is satisfied, and $\Gamma_{0}$ is the diagonal matrix
\[
  \Gamma_{0} = \diag\Big\{
    \begin{bmatrix}
      \frac{s_{1}(1 - s_{1})}{\Prob[P_{i} = p_{1}]} & \hdots & \frac{s_{J}(1 - s_{J})}{\Prob[P_{i} = p_{J}]}
    \end{bmatrix}^{\prime}
  \Big\}.
\]
The estimated choice shares from the binning estimator may be non-monotonic, so that $\hat{s}_{j,n} > \hat{s}_{k,n}$ even though $p_{j} < p_{k}$, and they could be equal to zero or one.

The \emph{constrained} maximum likelihood estimator for the saturated specification is the isotonic regression of $1 - Y_{i}$ on $P_{i}$ \citep{ayeretal1955taoms}.
The isotonic regression shares can also be expressed as the projection of the binning estimator $\hat{\cs}_{n}$ onto the order polytope $\S$ under the $L^{2}$ norm that weights each price by its share of the sample:
\begin{align}
  \Pi_{\S}(\hat{\cs}_{n})
  \equiv
  \argmin_{s \in \S} \sum_{j=1}^{J} \hat{w}_{j,n}(\hat{s}_{j,n} - s_{j})^{2},
  \quad \text{where} \quad
  \hat{w}_{j,n} \equiv \frac{1}{n}\sum_{i=1}^{n}\IndicSmall{P_{i} = p_{j}}.
  \label{eq:isotonic-as-projection}
\end{align}
The isotonic regression and binning estimators differ when the monotonicity constraint binds, which is evidence that Assumption \ref{as:rs} may be questionable.
The distribution of the isotonic regression in this case is non-standard \citetext{see \citealp[Example 4.1]{yuschickliwong1998cjos}; \citealp[Theorem 2]{anevskipastukhov2018ejos}}, so using it would create considerable additional complications for inference on top of those already present due to partial identification.
Instead of using isotonic regression to estimate shares, we analyze the saturated (nonparametric) case using the unconstrained binning estimator, together with the methods in Section \ref{sec:estinf:nonparam}, which do not require Assumption \ref{as:rs}.\footnote{
  We do use isotonic regression in two places for auxiliary purposes: as the point around which we linearize the variance bounds in Section \ref{sec:estinf:nonparamvar}, and in our estimate of $\Gamma_{0}$ for the nonparametric confidence intervals, where we replace each $s_{j}$ with its isotonic regression estimate.
}

\section{Inference with Regular Shares}
\label{sec:estinf:param}

This section develops inference on features of WTP under Assumption \ref{as:rs}, using the constrained maximum likelihood estimator from Section \ref{sec:estimation}.

\subsection{The mean}
\label{sec:estinf:parammean}

Suppose that both choke prices in Assumption \ref{as:cp} are finite, so that both the lower and upper bounds on mean WTP are not infinite.
Proposition \ref{prop:mean} showed that the bounds are a known affine function of choice shares,
\[
  \begin{bmatrix}
    m(\Fub) \\
    m(\Flb)
  \end{bmatrix} = A\cs + b, \quad \text{for} \quad
  A \equiv
  \begin{bmatrix}
    p_{0} - p_{1} & \hdots & p_{J-1} - p_{J} \\
    p_{1} - p_{2} & \hdots & p_{J} - p_{J+1}
  \end{bmatrix},
  \quad
  b \equiv
  \begin{bmatrix}
    p_{J} \\
    p_{J+1}
  \end{bmatrix}.
\]
An analog estimator of the bounds is $[\hat{m}_{l,n}, \hat{m}_{u,n}]' \equiv A \hat{\cs}_{n} + b$.
Applying the continuous mapping theorem, we conclude that
\begin{equation}
  \label{eq:mean-distr}
  \sqrt{n}
  \left(
    \begin{bmatrix}
      \hat{m}_{l,n} \\
      \hat{m}_{u,n}
    \end{bmatrix} -
    \begin{bmatrix}
      m(\Fub) \\
      m(\Flb)
    \end{bmatrix}
  \right)
  \dlim \mathcal{N}(0, A\Gamma_{0}A^{\prime}).
\end{equation}
The asymptotic variance can be consistently estimated with $A\hat{\Gamma}_{n}A^{\prime}$.

With asymptotically normal endpoints, a confidence interval for mean WTP can be constructed using arguments from \cite{imbensmanski2004e} and \cite{stoye2009e,stoye2021}.
As observed by \cite{stoye2009e}, different inference procedures may be appropriate depending on whether or not the estimated bounds may cross with positive probability.
In the current setting, $\hat{\theta}_{n}$ is constrained to the closure of $\ThetaRS$, so $\hat{\cs}_{n}$ is weakly increasing in price, which ensures that $\Prob[\hat{m}_{u,n} \geq \hat{m}_{l,n}] = 1$.
By Lemma 3 of \cite{stoye2009e}, the corresponding estimator $\hat{m}_{u,n} - \hat{m}_{l,n}$ of the length of the identified set is superefficient at zero.
A $1-\alpha$ confidence interval for mean WTP is given by
\[
  C_{n} \equiv \left[\hat{m}_{l,n} - \frac{\hat{c}_{l,n}\hat{\sigma}_{l,n}}{\sqrt{n}}, \hat{m}_{u,n} + \frac{\hat{c}_{u,n}\hat{\sigma}_{u,n}}{\sqrt{n}}\right],
\]
where $\hat{\sigma}_{l,n}$ and $\hat{\sigma}_{u,n}$ are the estimated asymptotic standard deviations of $\hat{m}_{l,n}$ and $\hat{m}_{u,n}$, respectively, and the critical values $\hat{c}_{l,n}$ and $\hat{c}_{u,n}$ are computed following \citet[][Equations (4) and (5)]{stoye2009e}.
As \cite{stoye2009e} emphasizes, the uniform validity of $C_{n}$ is predicated on \eqref{eq:mean-distr} holding uniformly, which in this context requires the delta method to be reliable.

\subsection{The variance}
\label{sec:estinf:paramvar}

The form of the bounds on the variance of WTP reported in Proposition \ref{prop:variance-solutions} depends on the implicitly defined points $q^{\star}$ and $r^{\star}$.
In Lemma \ref{lem:variance-differentiable}, we show that the bounds can also be represented as the optimal values of two quadratic programs, each parameterized by the vector of choice shares, $\cs$.
We use this representation to show that the bounds are differentiable in $\cs$.

\begin{lemma}
  \label{lem:variance-differentiable}
  Suppose that both choke prices $p_{0}$ and $p_{J+1}$ are finite, and let $\nu = (\nu_{l}, \nu_{u}) : \S \to \re^{2}_{+}$ map choice shares to the lower and upper bounds on the variance of WTP, as in Proposition \ref{prop:variance-solutions}. Then
  \begin{enumerate}[label=(\roman*)]
    \item $\nu$ is continuously differentiable on $\interior(\S)$;
    \item for every $\cs \in \S \setminus \vertices(\S)$, where $\vertices(\S)$ denotes the set of vertices of $\S$, $\nu$ is Hadamard directionally differentiable at $\cs$ tangentially to the tangent cone of $\S$ at $\cs$, and its directional derivative is a linear map $\nabla\nu(\cs)$;
    \item $\nabla\nu$ is continuous on $\S \setminus \vertices(\S)$.
  \end{enumerate}
  Explicit expressions for $\nabla\nu_{l}$ and $\nabla\nu_{u}$ are given in the proof.
\end{lemma}
\noindent The proof of Lemma \ref{lem:variance-differentiable} is in Supplemental Appendix \ref{sec:proof-variance-differentiable}.

Lemma \ref{lem:variance-differentiable} allows us to apply the delta method, followed by the same Imbens--Manski--Stoye approach as for the mean of WTP.
Given Assumption \ref{as:rs}, we have that
\[
  \sqrt{n}(\nu(\hat{\cs}_{n}) - \nu(\cs)) \dlim \mathcal{N}(0, \nabla\nu(\cs)\Gamma_{0}\nabla\nu(\cs)^{\prime}),
\]
where an expression for the Jacobian $\nabla\nu(\cs)$ is given in the proof of Lemma \ref{lem:variance-differentiable}.
The corresponding plug-in estimator $\nabla\nu(\hat{\cs}_{n})$ is well-defined whenever the maximum likelihood estimator exists and lies in $\ThetaRS$ with probability approaching one under Assumption \ref{as:rs}.
By the continuous mapping theorem, the asymptotic covariance matrix is consistently estimable by $\nabla\nu(\hat{\cs}_{n})\hat{\Gamma}_{n}\nabla\nu(\hat{\cs}_{n})^{\prime}$, since $\nabla\nu(\cs)$ is continuous on $\interior(\S)$.
As in Section \ref{sec:estinf:parammean}, inference for the true parameter $v(F)$ follows from \cite{stoye2009e}, because the estimated bounds $\nu(\hat{\cs}_{n})$ cannot cross by construction.

\subsection{The quantiles}
\label{sec:estinf:paramquant}

While bounds on the mean and variance of WTP are given by differentiable functions of choice shares, bounds on the quantiles of WTP are not, necessitating a different approach to inference.

Consider the problem of testing the null hypothesis
\[
  H_{0j}(r) : [p_{j}, p_{j+1}] \subseteq \Qid(r),
\]
for any $j \in \{0, \dots, J\}$.
The following corollary uses the expression for $\Qid(r)$ given in Proposition \ref{prop:quantile} to reformulate this null hypothesis as two inequalities involving choice shares.

\begin{corollary}
  \label{cor:quantile-null}
  Suppose that Assumptions \ref{as:ra}, \ref{as:tc}, and \ref{as:cp} are satisfied.
  Then for $r \in [0, 1]$ and $j \in \{0, \dots, J\}$, $[p_{j}, p_{j+1}] \subseteq \Qid(r)$ if and only if $s_{j} \leq r \leq s_{j+1}$.
\end{corollary}
\noindent Corollary \ref{cor:quantile-null} justifies writing
\[
  H_{0j}(r) : s_{j} - r \leq 0 \quad \text{and} \quad r - s_{j+1} \leq 0.
\]
We can therefore construct confidence sets for WTP quantiles by inverting moment inequality tests.
These confidence intervals have the form
\[
  C_{n}(r) \equiv \bigcup_{j=0}^{J} \{[p_{j}, p_{j+1}] : \text{do not reject } H_{0j}(r) \text{ at level } \alpha\}.
\]

The coverage that we want to guarantee is for an arbitrary element of the set of quantiles $Q(r,F)$, where $F$ is the true distribution of WTP.\footnote{
  An alternative is to cover the entire set $Q(r,F)$.
  This would be equivalent to covering the entire identified set $\Qid(r)$ itself, because there exists $G \in \Fid$ with $Q(r, G) = \Qid(r)$; see the proof of Proposition \ref{prop:quantile} for additional details.
  Focusing on an arbitrary element of $Q(r,F)$ is therefore more consistent with our approaches for the mean and variance, which are more standard in partial identification inference.
}
In particular, this guarantees coverage of the canonical point-valued definition of the $r$th quantile $\underline{Q}(r, F) \in Q(r, F)$.
To see how this works with a confidence set like $C_{n}(r)$ constructed from test inversion, let $r \in (0, 1)$ and $\tilde{q} \in \Qid(r)$.
Then there exists a $k \in \{0, \dots, J\}$ such that $\tilde{q} \in [p_{k}, p_{k+1}] \subseteq \Qid(r)$, so that the null hypothesis $H_{0k}(r)$ holds.
If $H_{0k}(r)$ is not rejected, then $[p_{k}, p_{k+1}] \subseteq C_{n}(r)$, and so $\tilde{q} \in C_{n}(r)$.
This means that
\[
  \Prob\left[\tilde{q} \notin C_{n}(r)\right]
  \leq
  \Prob\left[
    \text{reject } H_{0k}(r) \text{ at level } \alpha
  \right],
\]
which is asymptotically at most $\alpha$ if the test of $H_{0k}(r)$ controls size.

Constructing such a test under Assumption \ref{as:ff} requires first constructing an asymptotically normal estimator of the moments.
Write the null hypothesis $H_{0j}(r)$ in terms of the parameter $\theta_{0}$ for $j \in \{1, \dots, J-1\}$ as
\[
  H_{0j}(r) : \phi_{j}(\theta_{0}) \leq 0, \quad \text{for} \quad
  \phi_{j}(\theta) \equiv
  \begin{bmatrix}
    \idx(p_{j}; \theta) - \lnk^{-1}(r) \\
    \lnk^{-1}(r) - \idx(p_{j+1}; \theta)
  \end{bmatrix},
\]
where we suppress the dependence of $H_{0j}$ and $\phi_{j}$ on $r$ in the following.\footnote{
  For $j = 0$ and $j = J$, one of the two inequalities is vacuous, since $s_{0} = 0$ and $s_{J+1} = 1$, so $\phi_{j}$ consists only of the remaining component, and the maxima and minima below are taken over that single component.
}
Let $A_{j} \equiv \nabla\phi_{j}(\theta_{0})$ denote the $2 \times K$ Jacobian of $\phi_{j}$ at $\theta_{0}$, and let $\hat{A}_{j} \equiv \nabla\phi_{j}(\hat{\theta}_{n})$.
By the delta method, we have that
\[
  \sqrt{n}(\phi_{j}(\hat{\theta}_{n}) - \phi_{j}(\theta_{0})) \dlim \mathcal{N}(0, A_{j}\Sigma_{0}A_{j}^{\prime}),
\]
recalling that $\Sigma_{0}$ is the asymptotic covariance matrix of $\hat{\theta}_{n}$.\footnote{
  Note that $\phi_{j}(\theta) = A_{j}\theta + b_{j}$ is affine in the common case that the index $\idx(p; \theta)$ is linear in $\theta$.
  In this case, the delta method is not necessary.
}

We implement the method proposed by \cite{romanoshaikhwolf2014e}, which we briefly outline for the test of $H_{0j}(r)$ and a fixed $j \in \{0, \dots, J\}$.
Define the test statistic
\[
  T_{nj} \equiv \max
  \left\{
    \diag\{\hat{\sigma}_{nj}\}^{-1}\sqrt{n}\phi_{j}(\hat{\theta}_{n})
  \right\},
\]
where $\hat{\sigma}_{nj} \in \re^{2}$ denotes the vector of estimated asymptotic standard deviations derived from $\hat{A}_{j}\hat{\Sigma}_{n}\hat{A}_{j}^{\prime}$, and the maximum is taken over the two components of the vector.
We reject $H_{0j}(r)$ when $T_{nj} > \hat{c}_{nj}$ for some suitable critical value $\hat{c}_{nj}$.
The critical value is constructed by first constructing a level $1 - \delta$ upper confidence rectangle for $\phi_{j}(\theta_{0})$,
\[
  M_{nj} \equiv
  \left\{
    \mu \in \re^{2} : \mu \leq \phi_{j}(\hat{\theta}_{n}) + \hat{e}_{nj}\hat{\sigma}_{nj} / \sqrt{n}
  \right\},
\]
where $\delta \ll \alpha$ and $\hat{e}_{nj}$ is the $1 - \delta$ quantile of $\max\{\mathcal{N}(0, \hat{\Omega}_{nj})\}$, with
\[
  \hat{\Omega}_{nj} \equiv \diag\{\hat{\sigma}_{nj}\}^{-1}\hat{A}_{j}\hat{\Sigma}_{n}\hat{A}_{j}^{\prime}\diag\{\hat{\sigma}_{nj}\}^{-1}.
\]
Then the least favorable value of $\mu \in M_{nj}$ consistent with $H_{0j}(r)$ is given by
\[
  \mu^{\star}_{nj}
  \equiv
  \min\left\{
    0, \phi_{j}(\hat{\theta}_{n}) + \hat{e}_{nj}\hat{\sigma}_{nj} / \sqrt{n}
  \right\},
\]
where $0 \in \re^{2}$ and the minimum is taken componentwise.
The critical value $\hat{c}_{nj}$ is the $1 - \alpha + \delta$ quantile of $\max\{\mathcal{N}(\diag\{\hat{\sigma}_{nj}\}^{-1}\sqrt{n}\mu^{\star}_{nj}, \hat{\Omega}_{nj})\}$.
The test rejects $H_{0j}(r)$ if some component of $\mu^{\star}_{nj}$ is equal to zero and $T_{nj} > \hat{c}_{nj}$.
Checking if some component of $\mu^{\star}_{nj}$ is equal to zero ensures that we do not reject when every point in $M_{nj}$ is consistent with the null hypothesis.\footnote{
  The first-step confidence set is intended to increase power against alternatives in which one inequality is violated while the other is clearly slack.
  Typically, this costs power against alternatives in which both inequalities are violated.
  However, notice that in our setting, these alternatives can only happen if $s_{j} > s_{j+1}$, contrary to the model.
  This suggests that the two-step procedure of \cite{romanoshaikhwolf2014e} should perform quite well in our setting, a finding that is supported by the Monte Carlo simulations in Supplemental Appendix \ref{sec:montecarlo}.
}

\section{Inference Without Regular Shares}
\label{sec:estinf:nonparam}

This section develops inference methods that are robust to failures of Assumption \ref{as:rs}, based on the binning estimator of the choice shares.
A challenge that this creates for inference is that the estimated choice shares can imply bounds for WTP features that cross or are not even well-defined.

\subsection{The mean}
\label{sec:estinf:nonparammean}

With non-monotonic choice shares, the confidence interval $C_{n}$ from Section \ref{sec:estinf:parammean} implicitly embeds a specification test, meaning it will sometimes be empty or spuriously precise \citep{stoye2021}.
To avoid this undesirable behavior, we use the method developed by \cite{stoye2021} and report a $1 - \alpha$ confidence interval for mean WTP of the form
\[
  \tilde{C}_{n} \equiv \left[\hat{m}_{l,n} - \frac{\hat{c}_{n}\hat{\sigma}_{l,n}}{\sqrt{n}}, \hat{m}_{u,n} + \frac{\hat{c}_{n}\hat{\sigma}_{u,n}}{\sqrt{n}}\right] \cup C_{n}^{\star},
\]
where $C_{n}^{\star}$ is a standard $1 - \alpha$ confidence interval for the pseudo-true parameter
\[
  m^{\star} \equiv
  \begin{bmatrix}\frac{\sigma_{u}}{\sigma_{l} + \sigma_{u}} & \frac{\sigma_{l}}{\sigma_{l} + \sigma_{u}}
  \end{bmatrix}(A\cs + b),
\]
with all of the quantities defined analogously to Section \ref{sec:estinf:parammean}.
The adjusted confidence interval covers the pseudo-true parameter under misspecification, but it also prevents the confidence interval from being empty or misleadingly short under correct specification.
The critical value $\hat{c}_{n}$ is calibrated to ensure correct coverage while reducing the conservative bias that arises from taking the union of two intervals, as in \citet[][Equation (2.2)]{stoye2021}.
As long as the estimated correlation between $\hat{m}_{l,n}$ and $\hat{m}_{u,n}$ is not too high ($\hat{\rho}_{n} \leq 0.8$), we can simply use $\hat{c}_{n} = \Phi^{-1}(1 - \alpha)$.

\subsection{The variance}
\label{sec:estinf:nonparamvar}

The analog estimator of the variance bounds is not even well-defined when the estimated choice shares are non-monotonic.
To address this, we construct an adjusted estimator of the variance bounds that is linearized around the isotonic regression estimator $\Pi_{\S}(\hat{\cs}_{n})$ defined in \eqref{eq:isotonic-as-projection}.
The adjusted estimator is
\begin{align}
  \label{eq:adjusted-var-estimator}
  \hat{\nu}_{n}(\hat{\cs}_{n})
  \equiv
  \nu(\Pi_{\S}(\hat{\cs}_{n}))
  + \nabla\nu(\Pi_{\S}(\hat{\cs}_{n}))
  \left(\hat{\cs}_{n} - \Pi_{\S}(\hat{\cs}_{n})\right),
\end{align}
where $\nabla\nu(\cs)$ is the Hadamard derivative found in Lemma \ref{lem:variance-differentiable}.
As we showed in that lemma, this function is continuous on $\S \setminus \vertices(\S)$, including for $\cs \in \boundary(\S)$, just not at the vertices.
The following proposition uses these results to derive the limiting distribution of the adjusted estimator.

\begin{proposition}
  \label{prop:np-variance-asymptotics}
  Suppose that both choke prices $p_{0}$ and $p_{J+1}$ are finite.
  Let $\hat{\cs}_{n}$ be the binning estimator of Section \ref{sec:estimation} and let $\hat{\nu}_{n}(\hat{\cs}_{n})$ be the adjusted estimator \eqref{eq:adjusted-var-estimator} of the variance bounds.
  If $\cs \in \S \setminus \vertices(\S)$, then
  \[
    \sqrt{n}(\hat{\nu}_{n}(\hat{\cs}_{n}) - \nu(\cs)) \dlim \mathcal{N}(0, \nabla\nu(\cs)\Gamma_{0}\nabla\nu(\cs)^{\prime}),
  \]
  and $\nabla\nu(\Pi_{\S}(\hat{\cs}_{n}))\hat{\Gamma}_{n}\nabla\nu(\Pi_{\S}(\hat{\cs}_{n}))^{\prime}$ is a consistent estimator of the asymptotic covariance matrix.
\end{proposition}
\noindent As in Section \ref{sec:estinf:nonparammean}, we combine Proposition \ref{prop:np-variance-asymptotics} with the confidence interval of \cite{stoye2021}, because the estimated bounds can still cross with positive probability.

Proposition \ref{prop:np-variance-asymptotics} excludes the possibility that the true choice shares $\cs$ are a vertex of $\S$.
This case seems empirically unlikely; the researcher would have to have designed their experiment so badly that the true choice shares form a step vector $\cs = (0,\ldots,0,1,\ldots,1)$, in which case the estimated choice shares $\hat{\cs}_{n}$ will also be this step vector.
In this case, the data is only informative about the support of the WTP distribution, which must lie entirely in the step region.

\subsection{The quantiles}
\label{sec:estinf:nonparamquant}

The method developed in Section \ref{sec:estinf:paramquant} is designed for cases in which the population choice shares are regular, but it does not require it, and it could be implemented even if the estimated choice shares are not regular, as commonly happens with the binning estimator.
While doing so would not threaten size control, it has notable drawbacks, because the approach tests $H_{0j}(r)$ by only using estimated shares at the nearby prices $p_{j}$ and $p_{j+1}$.
If a tight parameterization is maintained via Assumption \ref{as:ff}, then this is sensible, because the estimated $\hat{\theta}_{n}$ already uses information from multiple prices.
Without such a parameterization, the test is not utilizing information at other prices, even though their population shares are related through monotonicity.
As a more practical matter, using the method in Section \ref{sec:estinf:paramquant} with shares that are not monotone often leads to confidence sets that are the union of several disjoint intervals, which is intuitively unappealing.\footnote{
  Applying the method in Section \ref{sec:estinf:paramquant} with the binning estimator produces disjoint confidence intervals in roughly 75\% of the cases we consider.
  The convex hull of these intervals tends to be considerably longer than the intervals that use the method developed in this section.
}

A method that uses information from all of the shares together can be developed by rewriting the null hypothesis as
\[
  H_{0j}(r) : s_{k} - r \leq 0\ \forall\ k \in \{0, \dots, j\} \quad \text{and} \quad r - s_{k} \leq 0 \ \forall\ k \in \{j+1, \dots, J+1\}.
\]
This formulation is equivalent to the one in Section \ref{sec:estinf:paramquant} because population choice shares are assumed to be monotonically increasing.
A test statistic based on this formulation incorporates information from all of the shares through the full set of inequalities, rather than restricting attention to just two components.
The test statistic we use is
\[
  T_{nj} \equiv \max\{\diag\{d_{j}\}\diag\{\hat{\varsigma}_{n}\}^{-1}\sqrt{n}(\hat{\cs}_{n} - r)\},
\]
where $\hat{\varsigma}_{n}$ denotes the vector of estimated asymptotic standard deviations derived from $\hat{\Gamma}_{n}$, and $d_{j} \in \re^{J}$ is the vector whose $k$th component is $1$ for $k \leq j$ and $-1$ for $k > j$.

Lemma \ref{lem:unimodal} in Appendix \ref{sec:profs} shows that $T_{nj}$ is unimodal as a function of the index $j$, meaning that it is weakly decreasing up to a certain point, then weakly increasing afterwards.
This implies that the sublevel sets $\{j \in \{0, \dots, J\} : T_{nj} \leq c\}$ consist of consecutive indices, so that confidence sets formed through test inversion will be intervals.\footnote{
  This reasoning can in principle be jeopardized by using the two-step approach of \cite{romanoshaikhwolf2014e}, which leads to critical values $\hat{c}_{nj}$ that depend on $j$.
  In practice, we find that the critical value does not vary enough with $j$ to produce disconnected confidence sets.
}
This property also suggests a natural estimator of the quantile bounds because the set $\bigcup_{j \in \hat{\J}_{n}} [p_{j}, p_{j+1}]$, where $\hat{\J}_{n} \equiv \argmin_{0 \leq j \leq J} T_{nj}$, is a sample analog of $\Qid(r)$ that is guaranteed to be a non-empty interval.

The two-step approach of \cite{romanoshaikhwolf2014e} proceeds in much the same way as in Section \ref{sec:estinf:paramquant}.
First, we construct a level $1 - \delta$ upper confidence rectangle for $\diag\{d_{j}\}(\cs - r)$,
\[
  M_{nj} \equiv \{\mu \in \re^{J} : \mu \leq \diag\{d_{j}\}(\hat{\cs}_{n} - r) + e\hat{\varsigma}_{n} / \sqrt{n}\},
\]
where $\delta \ll \alpha$ and $e$ is the $1 - \delta$ quantile of $\max\{\mathcal{N}(0, \boldsymbol{I})\}$, with $\boldsymbol{I}$ denoting the $J \times J$-dimensional identity matrix (since $\Gamma_{0}$ is a diagonal matrix for binning estimators of the choice shares).
The challenge now is to find the least favorable value of $\mu \in M_{nj}$ consistent with both the null hypothesis $H_{0j}(r)$ and the model restriction that $\cs \in \S$.\footnote{
  This restriction was not needed for the test in Section \ref{sec:estinf:paramquant}, because that test involved only $s_{j}$ and $s_{j+1}$, and $H_{0j}(r)$ already implies $s_{j} \leq s_{j+1}$.
  Here it matters, because $H_{0j}(r)$ does not restrict the order of $s_{1}, \dots, s_{j}$ or of $s_{j+1}, \dots, s_{J}$.
}
The following proposition shows that, as in \cite{romanoshaikhwolf2014e}, there is a single value of $\mu$ that is least favorable.

\begin{proposition}
  \label{prop:np-quantile-lf}
  Let $r \in [0, 1]$ and $j \in \{0, \dots, J\}$, and define $\mu^{\star}_{nj} \in \re^{J}$ by its components
  \begin{align*}
    [\mu^{\star}_{nj}]_{k} &= \min_{l \in \{k, \dots, j\}}\{\min\{r, \hat{s}_{l,n} + e\hat{\varsigma}_{l,n} / \sqrt{n}\}\} - r \text{ for all } k \in \{1, \dots, j\}, \quad \text{and} \\
    [\mu^{\star}_{nj}]_{k} &= r - \max_{l \in \{j+1,\dots,k\}}\{\max\{r, \hat{s}_{l,n} - e\hat{\varsigma}_{l,n} / \sqrt{n}\}\}\text{ for all } k \in \{j+1, \dots, J\}.
  \end{align*}
  Then $\mu^{\star}_{nj} \in M_{nj}$ is consistent with both $H_{0j}(r)$ and $\cs \in \S$, and $\mu \leq \mu^{\star}_{nj}$ for every $\mu \in M_{nj}$ that is consistent with both.
\end{proposition}

Since the critical value is weakly increasing in each component of $\mu$, $\mu^{\star}_{nj}$ yields the largest critical value among all such $\mu$.
We compute $\hat{c}_{nj}$ as the $1 - \alpha + \delta$ quantile of $\max\{\mathcal{N}(\diag\{\hat{\varsigma}_{n}\}^{-1}\sqrt{n}\mu^{\star}_{nj}, \boldsymbol{I})\}$, and reject $H_{0j}(r)$ if some component of $\mu^{\star}_{nj}$ is equal to zero and $T_{nj} > \hat{c}_{nj}$.

\section{Re-evaluating the Value of Alternative Work Arrangements}
\label{sec:application}

In this section, we apply our methods to the binary choice experiment of \cite{maspallais2017aer}, who measure how much workers value alternative work arrangements.
Supplemental Appendix \ref{sec:montecarlo} reports the results of a Monte Carlo simulation calibrated to this experiment.
We find that our confidence intervals are close to size-correct for the mean and variance (standard deviation), while being conservative for quantiles.

\subsection{Choice shares}
\label{sec:background}

Applicants to a national call center chose between a baseline position (40 hours, 9\,\textsc{a.m.}--5\,\textsc{p.m.}, Monday--Friday, on site) and a randomly selected alternative, with a randomly assigned wage difference.
We let $Y_{i} = 1$ denote choosing the position with the amenity, and $P_{i}$ the hourly wage given up by doing so.
In the four flexibility arms (a flexible schedule, a flexible number of hours, working from home, and the three combined), the amenity is the alternative position ($Y_{i} = 1$).
For employer discretion over scheduling, part-time work (a 20-hour job), and overtime (a 50-hour job), which \cite{maspallais2017aer} treat as disamenities, it is the baseline position ($Y_{i} = 0$), so WTP is the willingness to pay to avoid the alternative.
In every arm except overtime, the observed prices run from $-\$5$ to \$5, in steps of \$0.25 between $-\$3$ and \$3 and steps of \$1 outside that range.
The sample has 4,724 applicants, between 608 and 751 in each arm.

Following \cite{maspallais2017aer}, we allow for applicants who did not read the descriptions (were inattentive).
We use their estimated inattention rates, which are between 25\% and 49\%, depending on the arm, together with the adjustment in Appendix \ref{sec:inattention}.\footnote{
  See Section II of \cite{maspallais2017aer} for further details.
  We do not account for uncertainty in the estimated inattention rates when performing inference.
}
For most arms, their inattention estimates use the assumption that $-\$5$ is a choke price, so that no attentive applicant takes the dominated position when it pays \$5 less.
Following their assumption, we set $p_{0} = -\$5.01$, so that $-\$5$ can be included in the grid of observed prices.
For the 20- and 50-hour arms, \cite{maspallais2017aer} use the average inattention rate estimated from the other arms; for these two arms we also report results when $p_{0}$ is varied.
For all arms, we take the upper choke price to be $p_{J+1} = \$10$ in our main specification, and we also report results when $p_{J+1}$ is set to \$6 and \$12.
Figure \ref{fig:cdf} plots binning estimates of the inattention-corrected shares together with the logit fit to these shares.

\fig[\textwidth]{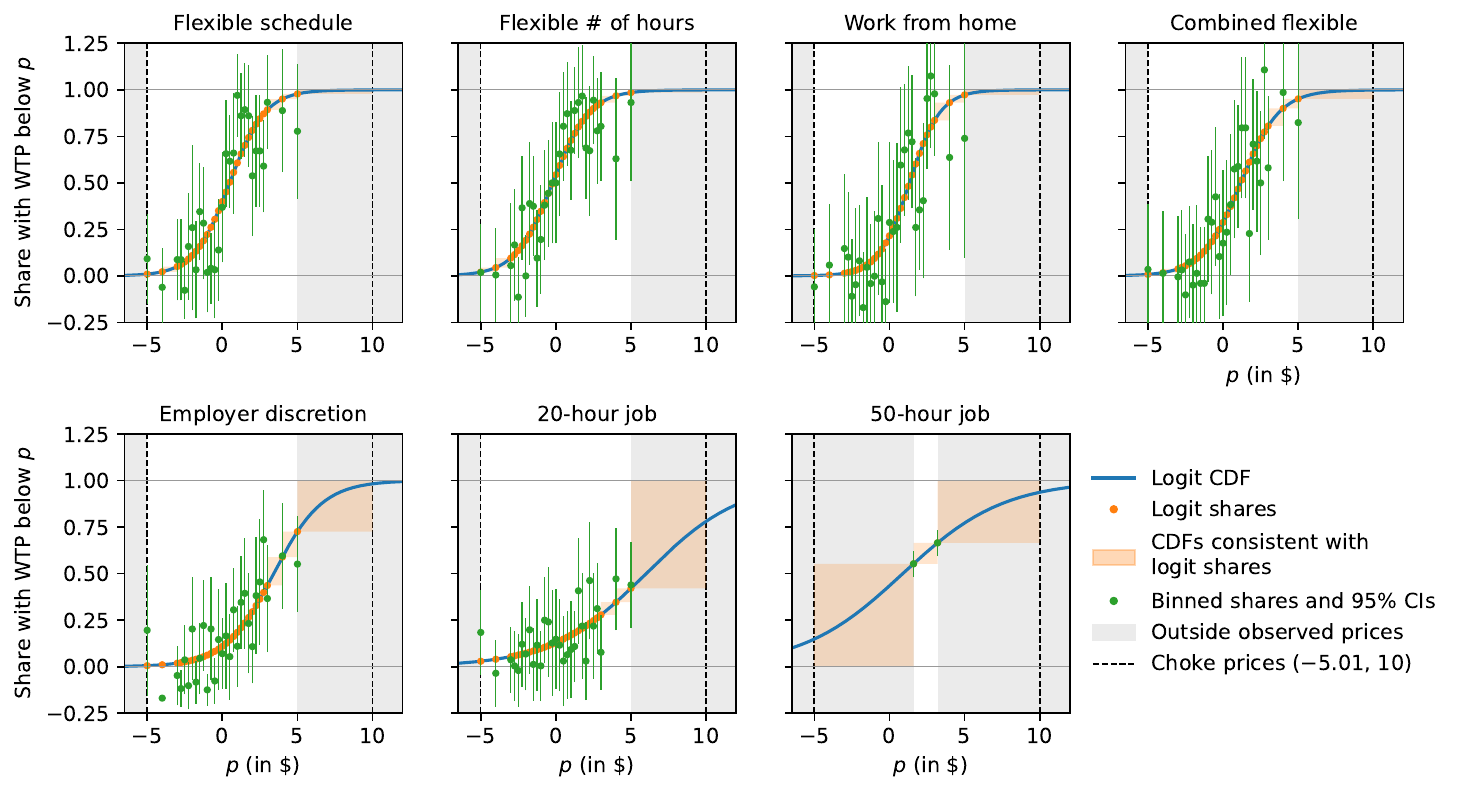}{fig:cdf}
{Estimated choice shares}
{
  Binning estimates of inattention-corrected choice shares are shown in green together with 95\% confidence intervals.
  The blue line is the estimated logit distribution function, while the orange dots show shares at the observed prices implied by the logit fit and the shaded orange region shows the distribution functions consistent with those shares.
  The region in gray lies outside of the support of observed prices.
  Dashed lines mark the choke prices $p_{0} = -\$5.01$ and $p_{J+1} = \$10$.
  The 50-hour arm has only two prices, so the logit and binning estimates of choice shares are the same.
}

In the following, we compare three estimates of each feature of the WTP distribution: the logit point estimate of \cite{maspallais2017aer}; bounds under Assumption \ref{as:ff} with a logistic link and a linear index, which use the logit's fitted shares but not its extrapolation between and beyond the observed prices; and nonparametric bounds, which use the binned shares.
The first comparison shows how much the logit relies on extrapolation, and the second how much it relies on the logistic fit at the observed prices.
We construct confidence intervals for the bounds that use the logit shares with the methods in Section \ref{sec:estinf:param}, and for the nonparametric bounds with the methods in Section \ref{sec:estinf:nonparam}.
Figure \ref{fig:mean-sd-by-choke} shows bounds on the mean and standard deviation for each amenity, while Figure \ref{fig:quantile-profiles} shows bounds on quantiles.
Tables \ref{tab:results-6-flex}--\ref{tab:results-12-other} in Supplemental Appendix \ref{sec:additional} report all of our estimates numerically.

\subsection{Flexibility}
\label{sec:application:flex}

For three of the four flexibility arms, the lower nonparametric bound on mean WTP lies above the logit estimate (Figure \ref{fig:mean-sd-by-choke}): [\$0.65, \$1.82] against \$0.48 for a flexible schedule, [\$0.13, \$0.82] against $-\$0.22$ for flexible hours, and [\$1.53, \$3.00] against \$1.33 for working from home.
These lower bounds do not depend on the assumed upper choke price.
Extrapolation does not explain the gap, because the estimated bounds when using the logit shares contain the logit point estimate in every arm.
Instead, the gap comes from the logistic fit at the observed prices, which has difficulty matching both the jump near zero and the mass above \$5 (see Figure \ref{fig:cdf}) that is present in each arm.

\fig[\textwidth]{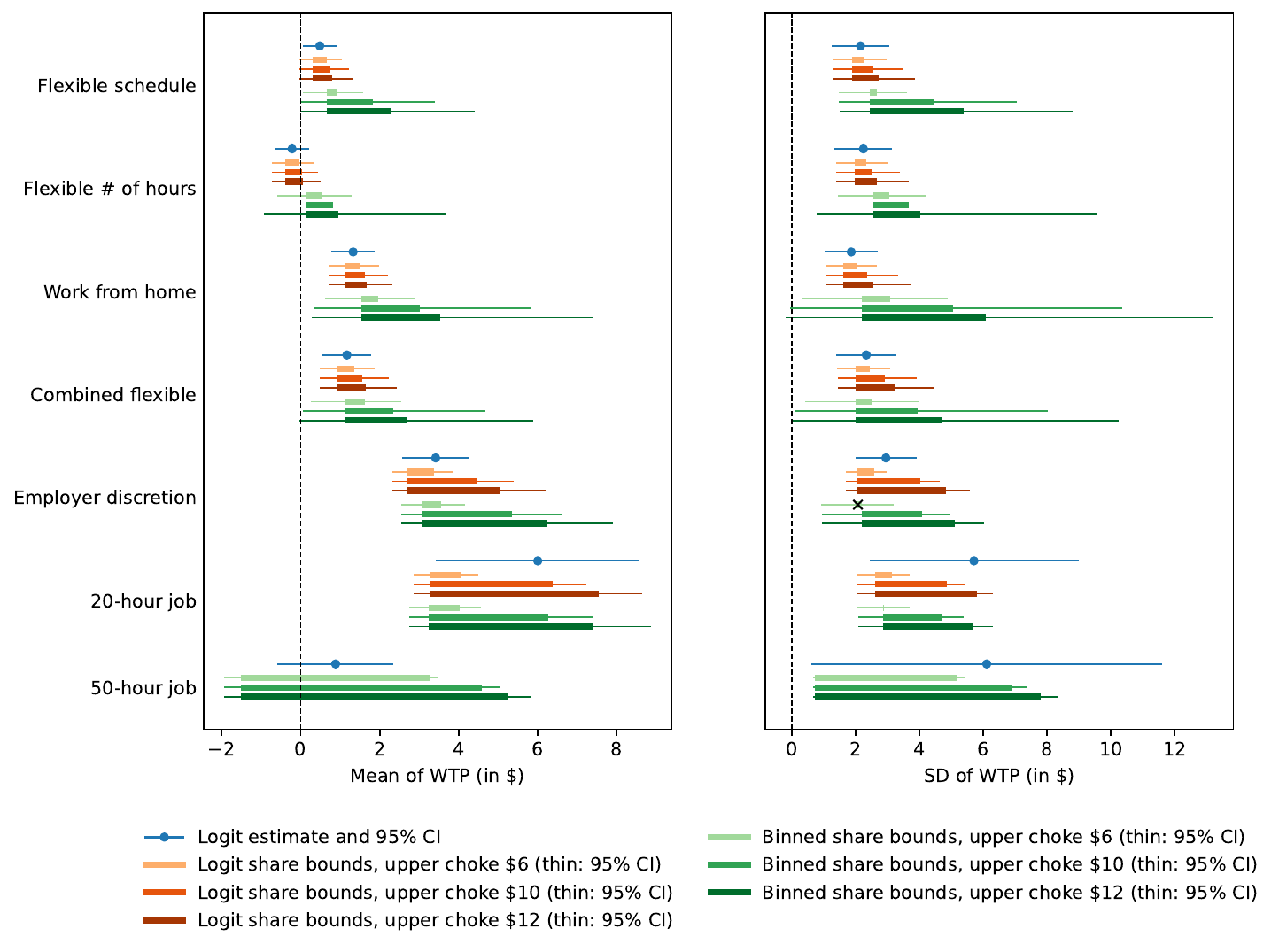}{fig:mean-sd-by-choke}
{The mean and standard deviation of WTP}
{
  \notelogit{}
  \notebounds{}
  An $\times$ marks bound estimates that cross (lower above upper), which can happen when using binning estimates of the choice shares due to sampling error.
}

\citet[][p.~3734]{maspallais2017aer} anticipate this problem, noting that ``the logistic CDF does not capture the extreme nonlinearity.''
As a solution, they also estimate a breakpoint model with a mass point at zero, which results in estimates of mean WTP (their Online Appendix Table 4) that lie inside our bounds for a flexible schedule (\$1.75), working from home (\$1.72), and the combined arm (\$1.42), and just below them for flexible hours ($-\$0.01$).
Our bounds reach the same conclusion without needing to assume a specific distribution of valuations.

The quantile bounds in Figure \ref{fig:quantile-profiles} tell a similar story.
The median valuation for a flexible schedule is estimated to be between \$0 and \$0.25 with a tight confidence interval, supporting the conclusion of \cite{maspallais2017aer} that most workers do not value scheduling flexibility.
However, larger quantiles lead to significantly wider bounds, reflecting a long tail of individuals who do value flexibility.
The logit distribution is unable to capture these individuals.
Bounds on the standard deviation in Figure \ref{fig:mean-sd-by-choke} show that the logit point estimates tend to understate dispersion for the flexibility arms.

\fig[\textwidth]{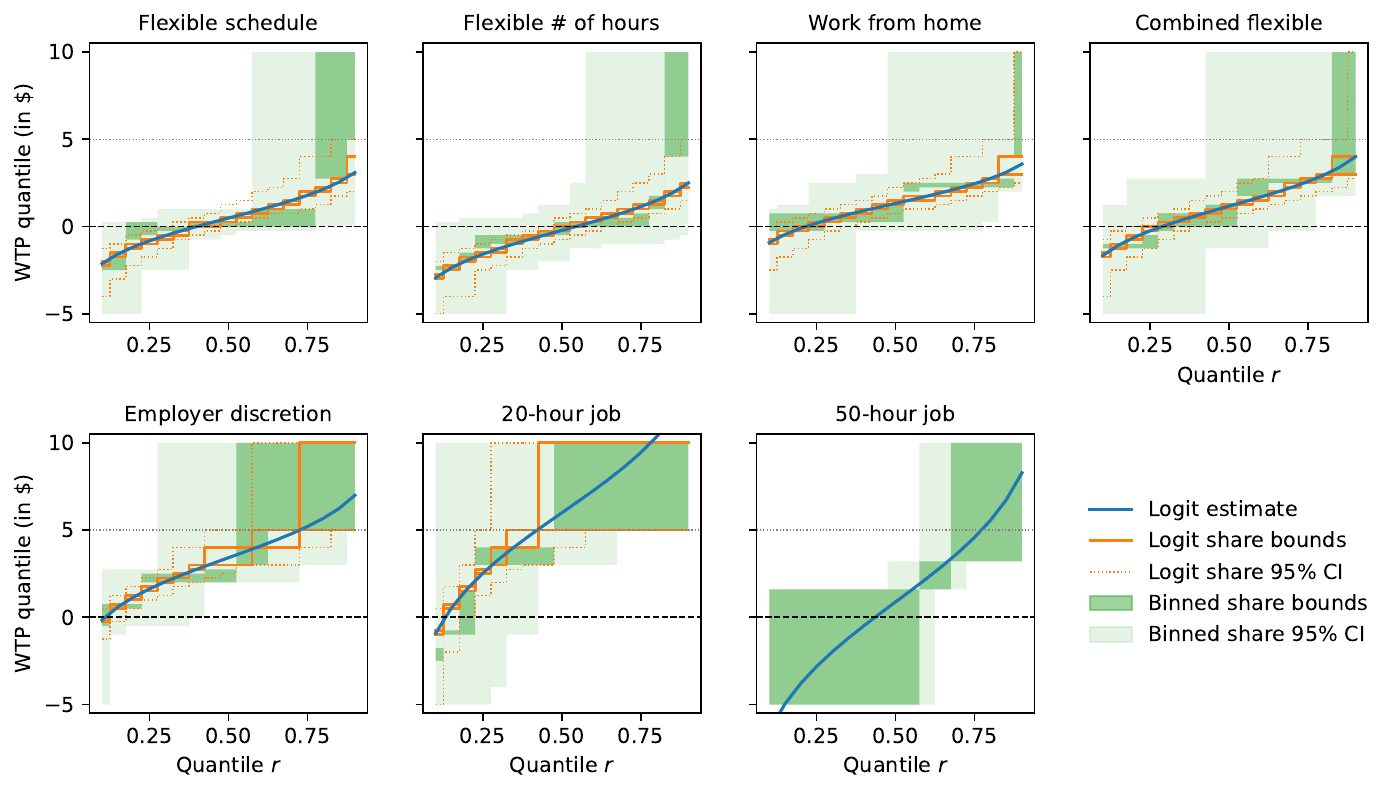}{fig:quantile-profiles}
{Quantiles of WTP}
{
  Blue shows the logit point estimate.
  \notebounds{}
  The upper choke price for these bounds is set to $p_{J+1} = \$10$.
  The dotted gray line marks \$5, the highest observed price in every arm except the 50-hour arm.
  \noteovertime
}

\subsection{Employer discretion}
\label{sec:application:discretion}

\cite{maspallais2017aer} find that the average applicant would give up 20\% of wages to avoid employer discretion, and that almost 40\% would turn the job down even if it paid 25\% more \citep[p.~3726]{maspallais2017aer}.
Figure \ref{fig:mean-sd-by-choke} shows that their first conclusion holds without the logit distributional assumption.
The nonparametric lower bound on mean WTP is \$3.06, or 19\% of wages, for any upper choke price, and its confidence interval starts at \$2.56.
Figure \ref{fig:mean-sd-by-choke} also shows that the logit distributional assumption may lead them to understate how much the average applicant values avoiding employer discretion.
Because both the logit and the binning estimates allow for significant mass above the highest observed price of \$5, the upper bound on mean WTP depends heavily on the upper choke price, rising from \$3.56 to \$6.25 as the upper choke price rises from \$6 to \$12.

\subsection{Hours and overtime}
\label{sec:application:hours}

\cite{maspallais2017aer} estimate that the median applicant would give up \$6.00 an hour to avoid a 20-hour job, which implies a median value of time between 20 and 40 hours of \$4, far below the \$16 market wage \citep[p.~3741]{maspallais2017aer}.\footnote{
  Following \citet[p.~3741, footnote 35]{maspallais2017aer}, the value of time between 20 and 40 hours is $16 - 2\,\text{WTP}$.
  Analogously, the value of time between 40 and 50 hours is $16 + 5\,\text{WTP}$.
}
Figure \ref{fig:cdf} shows that both logit and binning estimates have over 50\% of applicants with WTP above the highest observed price of \$5.
The implication is that the estimate of WTP to avoid a 20-hour job depends heavily on how one extrapolates beyond \$5.
In particular, the median WTP must be at least \$5, but is otherwise restricted only by the upper choke price.
The distribution-free bounds strongly support the conclusion of \cite{maspallais2017aer} that the median value of time is well below the market wage.

Because they use a logit model, \cite{maspallais2017aer} also estimate that the \emph{mean} WTP to avoid a 20-hour job is \$6.00.
Figure \ref{fig:mean-sd-by-choke} shows that the distribution-free evidence on the mean provides a somewhat different picture.
It shows that the data is consistent with a mean WTP that is as low as \$3.23 for any upper choke price, which implies a value of time of at most \$9.54, closer to the \$16 market wage.
The lower bound falls to \$1.94 when the lower choke price is decreased to $-\$12$ (Figure \ref{fig:mean-sd-by-lower-choke} in Supplemental Appendix \ref{sec:additional}).

The overtime arm offered only two prices, \$1.60 and \$3.20.
Both jobs paid the same \$16 base wage, with the two prices reflecting overtime premiums from 1.5 or 2 times the base wage, expressed per hour of a 50-hour week.
This leaves estimates of the mean, standard deviation, and most quantiles highly dependent on functional form.
The logit point estimate of mean WTP reported by \citet[][Table 6]{maspallais2017aer} is \$0.88, which Figure \ref{fig:mean-sd-by-choke} shows is only one of a range of possible mean WTPs consistent with the data, between $-\$1.52$ and \$4.59.
The implied value of time between 40 and 50 hours is \$8.40 to \$38.95, compared to the point estimate of \$20.41 reported by \citet[][Table 6]{maspallais2017aer}.
The lower bound on mean WTP depends heavily on the lower choke price, falling to $-\$5.39$ when $p_{0} = -\$12$ (Figure \ref{fig:mean-sd-by-lower-choke}).

\subsection{Gender differences}
\label{sec:application:gender}

\tab{Tables/Gender}{tab:gender}
{Gender differences in mean WTP}
{
  Bounds on the difference in mean WTP (women minus men).
  For each arm and upper choke price, the first row reports the logit point estimate or bound estimates, and the second row 95\% confidence intervals (CIs).
  The logit estimates do not depend on the upper choke price.
}

\cite{maspallais2017aer} find that women are willing to pay twice as much as men to avoid employer discretion, and more than twice as much to work from home, although the latter difference is not statistically significant.
Table \ref{tab:gender} shows that both conclusions are potentially driven by the functional form of the logit.
The distribution-free lower bounds on the difference in mean WTP to avoid employer discretion are near zero when the upper choke price is \$10 or higher.
Conversely, distribution-free bounds on the difference in WTP to work from home contain a wide range of possibilities that are driven by the choke price.
Table \ref{tab:gender-all} in Supplemental Appendix \ref{sec:additional} shows that there is also more evidence of differences by gender in WTP for other amenities when using distribution-free bounds.

\section{Conclusion}
\label{sec:conclusion}

In this paper, we have provided distribution-free methods for inference on features of the distribution of WTP in binary choice experiments, such as contingent valuation studies.
The methods are relatively straightforward to implement and provide confidence intervals that seem to be not overly conservative.
They allow researchers to assess the extent to which distributional assumptions drive their conclusions about WTP.
One clear message is that distributional assumptions will tend to have a bigger impact when there are fewer prices in the experiment, or when these prices do not adequately cover the support of WTP.
In a reanalysis of \cite{maspallais2017aer}, we found that some of their headline results on the value for flexibility are supported by distribution-free estimates, while other results on the value of overtime work and gender differences seem to be driven by the functional form of the logit.

\clearpage
\startappendix

\section{Identification with Inattention}
\label{sec:inattention}

Identifying the distribution of valuations from a discrete choice experiment is complicated by the possibility that participants' decisions are an imperfect proxy for their actual market behavior.
Recent experimental designs in labor economics, such as those in \cite{maspallais2017aer} and \cite{heneumarkweng2021jle}, try to mitigate this concern by embedding the field experiment in a real market setting, such as a job application or advertisement.
Nevertheless, there is still often a concern that some proportion of participants are inattentive \citep{maspallais2017aer}.
The observed choices of these participants in the experiment might not coincide with what their actual market choices would be.
In this appendix, we show how to adjust the framework to accommodate inattention.

We write potential choice outcomes for individual $i$ as $Y_{i}(a, p)$ where $a \in \{0, 1\}$ represents attention and $p \in \P$ is a price, as before.
Then $Y_{i}(1, p)$ represents their (attentive) market choice, while $Y_{i}(0, p)$ represents their inattentive choice.
Observed choices are given by $Y_{i} \equiv Y_{i}(A_{i}, P_{i})$, where $A_{i}$ is an unobserved indicator for whether individual $i$ is attentive or not.

We assume that market choices follow a threshold-crossing model, as in Section \ref{sec:valuations-model}.
\renewcommand*{\theassumption}{TCI}
\begin{assumption}
  \label{as:tci}
  \textbf{(Threshold crossing with inattention)}
  For a pair of random variables $(V_{i}, B_{i})$ on $\reext \times \{0, 1\}$,
  potential market choices are given by
  \begin{align*}
    Y_{i}(1, p) = \IndicSmall{V_{i} > p} + \IndicSmall{V_{i} = p}B_{i}.
  \end{align*}
\end{assumption}
\noindent
By contrast, we leave inattentive choices unmodeled, requiring only that they satisfy the following exclusion restriction.
\renewcommand*{\theassumption}{EXI}
\begin{assumption}
  \label{as:exi}
  \textbf{(Exclusion restriction with inattention)}
  For all $p \in \P$, $\Prob[Y_{i}(0, p) = Y_{i}(0, \cdot)] = 1$ for some random variable $Y_{i}(0, \cdot)$ that does not depend on $p$.
\end{assumption}
\noindent We also modify Assumption \ref{as:ra} accordingly for the new potential outcomes.
\renewcommand*{\theassumption}{RAI}
\begin{assumption}
  \label{as:rai}
  \textbf{(Random assignment with inattention)}
  The price $P_{i}$ is independent of $\{A_{i}, Y_{i}(0, \cdot), Y_{i}(1, p) : p \in \P\}$.
\end{assumption}

Under Assumptions \ref{as:exi} and \ref{as:rai}, prices are randomly assigned and have no causal effect on attentiveness, inattentive choices, or valuations.
Combined with Assumption \ref{as:tci}, it follows that
\begin{align*}
  &\Prob[Y_{i} = 0 \mid P_{i} = p] \\
  &\quad = \Prob[(1 - A_{i})Y_{i}(0, \cdot) + A_{i}Y_{i}(1, p) = 0 \mid P_{i} = p] \\
  &\quad = \Prob[(1 - A_{i})Y_{i}(0, \cdot) + A_{i}(\IndicSmall{V_{i} > p} + \IndicSmall{V_{i} = p}B_{i}) = 0] \\
  &\quad = \Prob[A_{i} = 0]\Prob[Y_{i}(0, \cdot) = 0 \mid A_{i} = 0] \\
  &\quad + (1 - \Prob[A_{i} = 0])(\Prob[V_{i} \leq p \mid A_{i} = 1] - \Prob[V_{i} = p, B_{i} = 1 \mid A_{i} = 1]).
\end{align*}
Without further assumptions, the population distribution of valuations $\Prob[V_{i} \leq p]$ is not point identified at $p \in \P$, even if we put aside tie-breaking issues (for instance, by assuming $\Prob[B_{i} = 0] = 1$).
This is simply because we never observe market choices for inattentive individuals, who constitute a non-random subset of the population.

A natural response is to shift the focus to identifying the distribution of valuations among the attentive subpopulation.
Let $F(p) \equiv \Prob[V_{i} \leq p \mid A_{i} = 1]$ denote the distribution of valuations among attentive individuals.
For $j \in \{1, \dots, J\}$, define the following inattention-adjusted choice shares
\begin{align}
  s_{j} &\equiv \Prob[Y_{i}(1, p_{j}) = 0 \mid A_{i} = 1] \nonumber \\
  &= \frac{\Prob[Y_{i} = 0 \mid P_{i} = p_{j}] - \Prob[A_{i} = 0]\Prob[Y_{i}(0, \cdot) = 0 \mid A_{i} = 0]}{1 - \Prob[A_{i} = 0]}.
  \label{eq:inattention-adjusted-shares}
\end{align}
All of our identification results from the main text immediately apply to this attentive subpopulation by simply using the inattention-adjusted choice shares.
The only change is in interpretation: WTP is now conditional on the attentive subpopulation.

The inattention-adjusted choice shares need further assumptions to be point identified.
The following two parameters need to be pinned down:
\begin{itemize}
  \item $\Prob[A_{i} = 0]$, the proportion of individuals who are inattentive, and
  \item $\Prob[Y_{i}(0, \cdot) = 0 \mid A_{i} = 0]$, the proportion of inattentive individuals who do not choose the amenity.
\end{itemize}
These two parameters do not depend on price, so they can be identified from two restrictions on the inattention-adjusted choice shares \eqref{eq:inattention-adjusted-shares}.
There are three ways to obtain these restrictions.
The experiment can include choke prices at both ends of the price grid, which is a finite-grid version of the approach in \cite{hausmanabrevayascott-morton1998joe}.
It can include a choke price at one end, and the researcher can assume a value for the inattentive choice proportion $\Prob[Y_{i}(0, \cdot) = 0 \mid A_{i} = 0]$.
Or, the parameters can be taken from an auxiliary experiment.
\cite{maspallais2017aer} use the second route in most of their treatments and the third in the rest.

The first route involves strengthening Assumption \ref{as:cp} so that the binary choice experiment includes both lower and upper choke prices.
\renewcommand*{\theassumption}{CPI}
\begin{assumption}
  \label{as:cpi}
  \textbf{(Choke prices with inattention)}
  The extremal observed prices $p_{1}, p_{J} \in \P$ are also choke prices, meaning
  \begin{align*}
    s_{1}
    &\equiv
    \Prob[Y_{i}(1, p_{1}) = 0 \mid A_{i} = 1] = 0,
    \\
    \text{and} \quad
    s_{J}
    &\equiv
    \Prob[Y_{i}(1, p_{J}) = 0 \mid A_{i} = 1] = 1.
  \end{align*}
\end{assumption}
\noindent Under Assumptions \ref{as:rai}, \ref{as:exi}, \ref{as:tci}, and \ref{as:cpi}, we have that
\begin{align*}
  \Prob[A_{i} = 0]
  &=
  1 - (\Prob[Y_{i} = 0 \mid P_{i} = p_{J}] - \Prob[Y_{i} = 0 \mid P_{i} = p_{1}]),
  \\
  \Prob[Y_{i}(0, \cdot) = 0 \mid A_{i} = 0]
  &=
  \frac{
    \Prob[Y_{i} = 0 \mid P_{i} = p_{1}]
  }{
    1 - (\Prob[Y_{i} = 0 \mid P_{i} = p_{J}] - \Prob[Y_{i} = 0 \mid P_{i} = p_{1}])
  }.
\end{align*}
The inattention-adjusted choice shares $s_{j}$ are then point identified as
\[
  s_{j}
  =
  \frac{
    \Prob[Y_{i} = 0 \mid P_{i} = p_{j}] - \Prob[Y_{i} = 0 \mid P_{i} = p_{1}]
  }{
    \Prob[Y_{i} = 0 \mid P_{i} = p_{J}] - \Prob[Y_{i} = 0 \mid P_{i} = p_{1}]
  }.
\]
Note that this route requires more than simply assuming that some hypothetical and potentially infinite choke prices $p_{0}, p_{J+1}$ exist, as in Assumption \ref{as:cp}.
The choke prices actually need to have been included in the experiment.

\cite{maspallais2017aer} take the second route.
They assume that inattentive individuals make choices as if by flipping a fair coin, so $\Prob[Y_{i}(0, \cdot) = 0 \mid A_{i} = 0] = 1 / 2$.
In this case, only a single choke price is required to achieve point identification of the inattention-adjusted choice shares.
They assume that $p_{1} = -\$5$ is a choke price: no attentive applicant chooses the position without the amenity when it pays \$5 less.
Then $\Prob[Y_{i} = 0 \mid P_{i} = p_{1}] = \Prob[A_{i} = 0] / 2$, so the inattention rate is twice the share of applicants who choose the dominated position.
In effect, the coin-flip assumption takes the place of an upper choke price.
\cite{maspallais2017aer} explicitly decline to treat the upper end of their price grid as a choke price, ``because there might be applicants who have a strong preference for flexibility'' \citep[][p.~3738]{maspallais2017aer}.

The 20- and 50-hour treatments in \cite{maspallais2017aer} have no dominated position, so neither the first nor the second route is available there.
The authors instead take the third route by imposing the average inattention rate from their other treatments.
This amounts to deducing $\Prob[A_{i} = 0]$ from an auxiliary experiment, under an appropriate form of structural invariance across experiments.
They continue to maintain the coin-flip assumption on the choices of the inattentive.

\section{Quantile Definitions and Binary Labels}
\label{sec:quantile-defn}

Researchers make a seemingly innocuous practical decision of whether to code the indicator of interest as $Y_{i} = 1$ or $Y_{i} = 0$ or, equivalently, whether to use $Y_{i}$ or $1-Y_{i}$.
The convention used by \cite{maspallais2017aer} is that the amenity $Y_{i} = 1$ reflects the researcher's prior understanding of what constitutes a ``good.''
This assessment may be based on economic theory if, for example, the amenity expands individuals' choice sets.
However, if neither of the presented alternatives clearly dominates the other, the definition of the choice indicator is less clear-cut.

This arbitrary decision does not affect identification of means or variances.
Let $W_{i} = -V_{i}$ denote WTP under the alternative definition of the amenity, $1 - Y_{i} = 1$, and let $F_{W}$ and $F_{V}$ be the respective distributions of $W_{i}$ and $V_{i}$.
Then $m(F_{W}) = -m(F_{V})$ and $v(F_{W}) = v(F_{V})$ when these quantities exist, as one would expect.

However, for quantiles, the labeling choice does make a difference.
For example, consider the conventional single-valued definition $\underline{Q}(r, G) \equiv \inf\{p \in \reext : G(p) \geq r\}$, as in \cite{parzen1979jotasa}.
Let $a, b > 0$, and suppose $V_{i}$ equals $-a$ or $b$ with equal probability.
Then we have
\[
  \underline{Q}(0.5, F_{V}) = -a, \quad \text{and} \quad \underline{Q}(0.5, F_{W}) = -b,
\]
meaning both median WTP for the amenity and median WTP to avoid the amenity are negative.
The reason that $\underline{Q}$ leads to this conclusion is that relabeling swaps left and right quantiles.
Since $F_{W}(p) = 1 - \lim_{p' \uparrow -p} F_{V}(p')$, the definitions of $\underline{Q}$ and $\overline{Q}$ in \eqref{eq:quantile-endpoints} imply that
\[
  \underline{Q}(r, F_{W}) = -\overline{Q}(1 - r, F_{V}) \quad \text{and} \quad \overline{Q}(r, F_{W}) = -\underline{Q}(1 - r, F_{V})
\]
for all $r \in [0, 1]$.

Using the set-valued definition avoids this type of nonsensical conclusion, resulting instead in
\[
  Q(0.5, F_{V}) = [-a, b], \quad \text{and} \quad Q(0.5, F_{W}) = [-b, a],
\]
as one would intuitively expect.
More generally,
\[
  Q(r, F_{W}) = -Q(1 - r, F_{V}) \equiv \{-p : p \in Q(1 - r, F_{V})\}
\]
for all $r \in [0, 1]$, so that identified sets for quantiles under one labeling translate directly into identified sets under the other.

\section{Proofs}
\label{sec:profs}

\begin{proof}[Proposition \ref{prop:bounds-on-df}]
  Let $j \in \{0, \dots, J+1\}$. By Assumptions \ref{as:ra} and \ref{as:cp}, we have $s_{j} = \Prob[Y_{i}(p_{j}) = 0]$, where choice shares $s_{j}$ are defined as in Section \ref{sec:npbounds:setup}. By Assumption \ref{as:tc}, we have
  \begin{align*}
    \Prob[Y_{i}(p_{j}) = 0] &= \Prob[\IndicSmall{V_{i} > p_{j}} + \IndicSmall{V_{i} = p_{j}}B_{i} = 0] \\
    &= \Prob[V_{i} \leq p_{j}] - \Prob[V_{i} = p_{j}, B_{i} = 1]
    = \Prob[V_{i} < p_{j}] + \Prob[V_{i} = p_{j}, B_{i} = 0].
  \end{align*}
  Examining the last two equalities, we see that
  \[
    \Prob[V_{i} < p_{j}] \leq s_{j} \leq \Prob[V_{i} \leq p_{j}].
  \]
  We will use the above inequalities to develop bounds on $F(p) = \Prob[V_{i} \leq p]$.
  We will then check that the proposed bounds are valid distribution functions on $\reext$.
  Finally, we will verify that the proposed bounds are sharp.

  First, consider the lower bound. For $p \geq p_{j}$, we have that
  \[
    s_{j} \leq \Prob[V_{i} \leq p_{j}] \leq \Prob[V_{i} \leq p],
  \]
  since $F(p)$ is weakly increasing. Recalling that $s_{J+1} = 1$, it follows that the function
  \[
    \Flb(p) \equiv \IndicSmall{p_{J+1} \leq p} + \sum_{j=0}^{J}\IndicSmall{p_{j} \leq p < p_{j+1}}s_{j}
  \]
  provides a lower bound for $F(p)$, since $F(p) \geq 0$.

  Second, consider the upper bound. For $p < p_{j}$, we have that
  \[
    \Prob[V_{i} \leq p] \leq \Prob[V_{i} < p_{j}] \leq s_{j},
  \]
  since $\Prob[V_{i} < p_{j}]$ may be expressed as the left limit
  \[
    \lim_{p \uparrow p_{j}} \Prob[V_{i} \leq p] = \Prob[V_{i} < p_{j}].
  \]
  Recalling that $s_{0} = 0$, it follows that the function
  \[
    \Fub(p) \equiv \IndicSmall{p_{J+1} \leq p} + \sum_{j=0}^{J}\IndicSmall{p_{j} \leq p < p_{j+1}}s_{j+1}
  \]
  provides an upper bound for $F(p)$, since $F(p) \leq 1$.

  We will now check that $\Flb, \Fub \in \F$.
  First, notice that both bounds are right-continuous by construction.
  In addition, $\Flb(+\infty) = \Fub(+\infty) = 1$, with $\Flb(-\infty) \geq 0$ and $\Fub(-\infty) \geq 0$ as required.
  Finally, both bounds are weakly increasing if $s_{j} \leq s_{j+1}$ for all $j \in \{0,\dots,J\}$.
  But this follows immediately from our previous results, since $p_{j} < p_{j+1}$ by assumption, so we have
  \[
    s_{j} \leq \Prob[V_{i} \leq p_{j}] \leq \Prob[V_{i} < p_{j+1}] \leq s_{j+1},
  \]
  as required.

  All that remains is to verify that the proposed bounds are sharp.
  Consider $G \in \F$ such that $\Flb(p) \leq G(p) \leq \Fub(p)$ for all $p \in \reext$.
  We would like to show that there exists a joint distribution of $(V_{i}, B_{i})$ on $\reext \times \{0, 1\}$ consistent with Assumptions \ref{as:ra}, \ref{as:tc}, \ref{as:cp}, and the observed distribution of $Y_{i}$ given $P_{i}$ such that $V_{i}$ has marginal distribution $G$.

  Suppose that $V_{i}$ has marginal distribution $G$.
  To ensure consistency with our assumptions and observed choice shares, we must construct a conditional distribution of $B_{i}$ given $V_{i}$ such that for $j \in \{0, \dots, J+1\}$, we have
  \[
    s_{j} = \Prob[V_{i} \leq p_{j}] - \Prob[V_{i} = p_{j}, B_{i} = 1].
  \]
  Substituting in the assumed distribution of $V_{i}$ and rearranging, we see that we need
  \[
    \Prob[V_{i} = p_{j}, B_{i} = 1] = G(p_{j}) - s_{j}.
  \]
  So, to arrive at a valid distribution of $B_{i}$ given $V_{i} = p_{j}$, we must check that $G(p_{j}) - s_{j}$ is bounded between $0$ and $\Prob[V_{i} = p_{j}]$. By assumption, $G(p_{j}) \geq \Flb(p_{j}) = s_{j}$, which implies that $G(p_{j}) - s_{j} \geq 0$ as desired. In addition,
  \begin{align*}
    \Prob[V_{i} = p_{j}] = \Prob[V_{i} \leq p_{j}] - \Prob[V_{i} < p_{j}]
    = G(p_{j}) - s_{j} + s_{j} - \Prob[V_{i} < p_{j}].
  \end{align*}
  By assumption,
  \[
    \Prob[V_{i} < p_{j}] = \lim_{p \uparrow p_{j}}G(p) \leq \lim_{p \uparrow p_{j}}\Fub(p) = s_{j},
  \]
  which implies that $s_{j} - \Prob[V_{i} < p_{j}] \geq 0$, and therefore that $G(p_{j}) - s_{j} \leq \Prob[V_{i} = p_{j}]$ as desired. So, for $j \in \{0, \dots, J+1\}$ such that $\Prob[V_{i} = p_{j}] > 0$, let
  \[
    \Prob[B_{i} = 1 \mid V_{i} = p_{j}]
    =
    \frac{G(p_{j}) - s_{j}}{\Prob[V_{i} = p_{j}]},
  \]
  and let the conditional distribution of $B_{i}$ given $V_{i}$ be otherwise unrestricted. Then the joint distribution of $(V_{i}, B_{i})$ is consistent with our assumptions and observed choice shares, and $V_{i}$ has marginal distribution $G$. It follows that the proposed bounds are sharp, that is,
  \[
    \Fid = \{G \in \F : \Flb(p) \leq G(p) \leq \Fub(p) \text{ for all } p \in \reext\},
  \]
  as desired.
\end{proof}

\begin{lemma}
  \label{lem:compressed-dispersed}
  Suppose that Assumptions \ref{as:ra}, \ref{as:tc}, and \ref{as:cp} are satisfied.
  For $q \in [p_{0}, p_{J+1}]$ and $r \in [0, 1]$, let $\Fc{q}$ and $\Fd{r}$ be the compressed and dispersed distributions introduced in Section \ref{sec:npbounds:variance},
  \[
    \Fc{q}(p)
    \equiv
    \begin{cases}
      \Flb(p), & p < q, \\
      \Fub(p), & q \leq p,
    \end{cases}
    \quad \text{and} \quad
    \Fd{r}(p)
    \equiv
    \begin{cases}
      \Fub(p), & p < \underline{Q}(r, \Fub), \\
      r, & \underline{Q}(r, \Fub) \leq p < \overline{Q}(r, \Flb), \\
      \Flb(p), & \overline{Q}(r, \Flb) \leq p.
    \end{cases}
  \]
  Then $\Fc{q} \in \Fid$ for every $q \in [p_{0}, p_{J+1}]$, and $\Fd{r} \in \Fid$ for every $r \in [0, 1]$.
  Moreover, $q \mapsto m(\Fc{q})$ is continuous, weakly increasing, and piecewise linear on $[p_{0}, p_{J+1}]$, with $m(\Fc{p_{0}}) = m(\Fub)$ and $m(\Fc{p_{J+1}}) = m(\Flb)$.
\end{lemma}

\begin{proof}[Lemma \ref{lem:compressed-dispersed}]
  By Proposition \ref{prop:bounds-on-df}, it suffices to show that $\Fc{q}$ and $\Fd{r}$ are elements of $\F$ that lie between $\Flb$ and $\Fub$.

  Both $\Fc{q}$ and $\Fd{r}$ are right-continuous, because each piece in their definition is right-continuous and each piece is defined on an interval that is closed on the left.
  Both distributions are also equal to one at $+\infty$, because $\Flb(+\infty) = \Fub(+\infty) = 1$.
  The monotonicity of the compressed distribution, $\Fc{q}$, follows from the monotonicity of $\Flb$ and $\Fub$, because $\Flb(p) \leq \Fub(p) \leq \Fub(p^{\prime})$ whenever $p < q \leq p^{\prime}$.
  The fact that $\Fc{q}$ lies between $\Flb$ and $\Fub$ is immediate from its definition.
  For the dispersed distribution, $\Fd{r}$, the definitions of $\underline{Q}(r, \Fub)$ and $\overline{Q}(r, \Flb)$, together with right-continuity of $\Fub$ and $\Flb$, imply that $\Fub(p) < r$ for $p < \underline{Q}(r, \Fub)$, that $\Flb(p) \leq r \leq \Fub(p)$ for $\underline{Q}(r, \Fub) \leq p < \overline{Q}(r, \Flb)$, and that $\Flb(p) \geq r$ for $p \geq \overline{Q}(r, \Flb)$; so $\Fd{r}$ lies between $\Flb$ and $\Fub$ and is weakly increasing.

  For the mean, let $k_{q}$ denote the index of the left-inclusive price ``bin'' in which $q$ lies,
  \[
    k_{q} \equiv \IndicSmall{q = p_{J+1}}J + \sum_{j=1}^{J}\IndicSmall{p_{j} \leq q < p_{j+1}}j.
  \]
  Since $\Fc{q}$ places the mass $s_{j+1} - s_{j}$ of bin $j$ at $p_{j+1}$ for $j < k_{q}$, at $q$ for $j = k_{q}$, and at $p_{j}$ for $j > k_{q}$,
  \[
    m(\Fc{q}) = \sum_{j=0}^{k_{q}-1}(s_{j+1} - s_{j})p_{j+1} + (s_{k_{q}+1} - s_{k_{q}})q + \sum_{j=k_{q}+1}^{J}(s_{j+1} - s_{j})p_{j}.
  \]
  This is linear in $q$ within each bin with slope $s_{k_{q}+1} - s_{k_{q}} \geq 0$, continuous across bins, and equal to $m(\Fub)$ and $m(\Flb)$ at $q = p_{0}$ and $q = p_{J+1}$; if a choke price is infinite, continuity at that endpoint uses the convention $0 \times \pm\infty \equiv 0$.
  When both choke prices are finite, these properties also follow from \citet[][proof of Theorem~2(i)]{stoye2010qe}.
\end{proof}

\begin{proof}[Proposition \ref{prop:mean}]
  Given the characterization of $\Fid$ from Proposition \ref{prop:bounds-on-df}, $m(\Fub)$ and $m(\Flb)$ are the smallest and largest elements of $\Mid$ by \citet[][Proposition 1.4]{manski2003}.
  Lemma \ref{lem:compressed-dispersed} implies that $\Mid$ also contains every value between the two bounds because each compressed distribution $\Fc{q}$ lies in $\Fid$ and its mean moves continuously from $m(\Fub)$ to $m(\Flb)$ as $q$ ranges over $[p_{0}, p_{J+1}]$.

  The proposed expression for $m(\Fub)$ follows because a random variable on $\reext$ distributed according to $\Fub$ is discrete and takes value $p_{j}$ with probability $s_{j+1} - s_{j}$ for $j \in \{0, \dots, J\}$.
  Therefore,
  \[
    m(\Fub) = \sum_{j=0}^{J} (s_{j+1} - s_{j})p_{j}.
  \]
  If $p_{0} = -\infty$ and $s_{1} = 0$, the first summand equals $0 \times -\infty \equiv 0$, by convention.
  For $m(\Flb)$, a random variable on $\reext$ distributed according to $\Flb$ is discrete and takes value $p_{j}$ with probability $s_{j} - s_{j-1}$ for $j \in \{1, \dots, J+1\}$, so has
  \[
    m(\Flb) = \sum_{j=1}^{J+1} (s_{j} - s_{j-1})p_{j} = \sum_{j=0}^{J} (s_{j+1} - s_{j})p_{j+1}.
  \]
  If $p_{J+1} = +\infty$ and $s_{J} = 1$, then the last summand equals $0 \times +\infty \equiv 0$.
\end{proof}

\begin{proof}[Proposition \ref{prop:variance-solutions}]
  The structure is different for the upper and lower bounds.

  \textbf{(Lower bound)}
  Lemma \ref{lem:compressed-dispersed} shows that $\Fc{q} \in \Fid$ for every $q \in [p_{0}, p_{J+1}]$, and that $m(\Fc{q})$ is a continuous, weakly increasing, and piecewise linear function of $q$, with $m(\Fc{p_{0}}) = m(\Fub)$ and $m(\Fc{p_{J+1}}) = m(\Flb)$.
  With $k_{q}$ and the expression for $m(\Fc{q})$ as in the proof of that lemma, the variance of the compressed distribution around $q$ is
  \[
    v(\Fc{q}) = \sum_{j=0}^{k_{q}-1}(s_{j+1} - s_{j})p_{j+1}^2 + (s_{k_{q}+1} - s_{k_{q}})q^2 + \sum_{j=k_{q}+1}^{J}(s_{j+1} - s_{j})p_{j}^2 - m(\Fc{q})^2.
  \]

  Furthermore, every $G \in \Fid$ with finite variance satisfies $v(G) \geq v(\Fc{c})$ for $c = m(G)$, so the variance lower bound is the smallest variance among compressed distributions.
  To see this, let $U \sim \text{Unif}(0,1)$ and $V \equiv \underline{Q}(U, G)$, so that $V \sim G$.
  Proposition \ref{prop:bounds-on-df} implies that $\lim_{p \uparrow p_{j}} G(p) \leq s_{j} \leq G(p_{j})$ for each $j$, so $V \in [p_{j}, p_{j+1}]$ whenever $U \in (s_{j}, s_{j+1}]$.
  Similarly, $V_{c} \equiv \underline{Q}(U, \Fc{c})$ is distributed according to $\Fc{c}$ and equals the projection of $c$ onto $[p_{j}, p_{j+1}]$ whenever $U \in (s_{j}, s_{j+1}]$, so $\lvert V - c \rvert \geq \lvert V_{c} - c \rvert$.
  Since $c = m(G)$ is finite and the variance is the smallest mean squared deviation about any point,\footnote{
    When both choke prices are finite, this also follows from \citet[][Theorem~2(i)]{stoye2010qe}; the direct argument is needed because Stoye assumes that the bounding distributions have finite means, which fails when a choke price is infinite.
  }
  \[
    v(G) = \Exp[(V - c)^{2}] \geq \Exp[(V_{c} - c)^{2}] \geq v(\Fc{c}).
  \]

  Define the function $\varphi : [m(\Fub), m(\Flb)] \to \reext_{+}$ that maps the means of compressed distributions to their variances,
  \[
    \varphi(m(\Fc{q})) = v(\Fc{q}) \text{ for all $q \in [p_{0}, p_{J+1}]$ such that $v(\Fc{q})$ exists},
  \]
  with $\varphi(\pm\infty) \equiv +\infty$ whenever $\pm\infty \in \{m(\Fub), m(\Flb)\}$. Then $\varphi$ is not only well-defined and continuous, but also convex on its domain.
  By contrast, $v(\Fc{q})$ is continuous and piecewise quadratic, but not necessarily convex as a function of $q \in [p_{0}, p_{J+1}]$.

  To verify convexity of $\varphi$, it suffices to show that its right derivative $\partial_{+}\varphi$ exists and is weakly increasing on $[m(\Fub), m(\Flb)) \cap \re$; convexity then extends to the closed domain because $\varphi$ is continuous with $\varphi(\pm\infty) = +\infty$.
  To this end, for $\mu \in [m(\Fub), m(\Flb))$ let $l_{\mu}$ denote the index of the left-inclusive mean ``bin'' in which $\mu$ lies,
  \[
    l_{\mu} \equiv \sum_{j=1}^{J}\IndicSmall{m(\Fc{p_{j}}) \leq \mu < m(\Fc{p_{j+1}})}j.
  \]
  Then there is a unique $q \in [p_{l_{\mu}}, p_{l_{\mu}+1})$ satisfying $m(\Fc{q}) = \mu$, namely
  \[
    q_{\mu} \equiv \frac{\mu - \sum_{j=0}^{l_{\mu}-1}(s_{j+1} - s_{j})p_{j+1} - \sum_{j=l_{\mu}+1}^{J}(s_{j+1} - s_{j})p_{j}}{s_{l_{\mu}+1} - s_{l_{\mu}}}.
  \]
  Substituting $q_{\mu}$ into our expression for $v(\Fc{q})$ and taking the right derivative with respect to $\mu$, we get that
  \[
    \partial_{+}\varphi(\mu) = 2(q_{\mu} - \mu).
  \]
  Consider $j \in \{0, \dots, J\}$ with $m(\Fc{p_{j}}) < m(\Fc{p_{j+1}})$, or equivalently with $s_{j+1} - s_{j} > 0$.
  Then $\partial_{+}\varphi$ is weakly increasing on $[m(\Fc{p_{j}}), m(\Fc{p_{j+1}}))$, since the coefficient on $\mu$ in the above expression is non-negative,
  \[
    s_{j+1} - s_{j} \in (0, 1] \implies 2\left(\frac{1}{s_{j+1} - s_{j}} - 1\right) \geq 0.
  \]
  In addition, suppose $m(\Fc{p_{j}}) > m(\Fub)$.
  Then
  \begin{align*}
    \lim_{\mu \uparrow m(\Fc{p_{j}})}\partial_{+}\varphi(\mu) &= 2(p_{\underline{j}+1} - m(\Fc{p_{j}})) \\
    \text{where} \quad \underline{j} &\equiv \max\{k \in \{0, \dots, j-1\} : s_{k+1} - s_{k} > 0\}.
  \end{align*}
  It follows that $\partial_{+}\varphi$ may jump up (but not down) at $m(\Fc{p_{j}})$, that is,
  \[
    \lim_{\mu \uparrow m(\Fc{p_{j}})} \partial_{+}\varphi(\mu) \leq \partial_{+}\varphi(m(\Fc{p_{j}})) = 2(p_{j} - m(\Fc{p_{j}})).
  \]
  As a result, $\partial_{+}\varphi$ must be weakly increasing on $[m(\Fub), m(\Flb))$, so $\varphi$ is convex on $[m(\Fub), m(\Flb)]$, as desired.

  It remains to show that $\varphi$ is minimized at $m(\Fc{q^{\star}})$ whenever $q^{\star} \in [p_{1}, p_{J}]$ satisfies $m(\Fc{q^{\star}}) = q^{\star}$.
  Such a $q^{\star}$ must exist because $q - m(\Fc{q})$ is continuous and weakly increasing on $[p_{1}, p_{J}]$ with $p_{1} - m(\Fc{p_{1}}) \leq 0$ and $p_{J} - m(\Fc{p_{J}}) \geq 0$.
  First, suppose that $m(\Fc{q^{\star}}) \notin \{m(\Fc{p_{j}})\}_{j=0}^{J+1}$.
  Then $\varphi$ is differentiable at $m(\Fc{q^{\star}})$, with
  \[
    \varphi^{\prime}(m(\Fc{q^{\star}})) = 2(q^{\star} - m(\Fc{q^{\star}})) = 0,
  \]
  so we conclude that $q^{\star}$ is optimal in this case.
  Now, suppose that $m(\Fc{q^{\star}}) = m(\Fc{p_{j}})$ for some $j \in \{0, \dots, J+1\}$; if there are multiple such indices $j$, pick the largest one.
  Then if $m(\Fc{q^{\star}}) < m(\Flb)$, we have that
  \[
    \partial_{+}\varphi(m(\Fc{q^{\star}})) = 2(p_{j} - m(\Fc{q^{\star}})) \geq 2(q^{\star} - m(\Fc{q^{\star}})) = 0,
  \]
  while if $m(\Fc{q^{\star}}) > m(\Fub)$, we have that
  \[
    \partial_{-}\varphi(m(\Fc{q^{\star}})) = \lim_{\mu \uparrow m(\Fc{q^{\star}})} \partial_{+}\varphi(\mu) = 2(p_{\underline{j}+1} - m(\Fc{q^{\star}})) \leq 2(q^{\star} - m(\Fc{q^{\star}})) = 0,
  \]
  where $\underline{j}$ is defined as before.
  Both of the above inequalities follow from the fact that $m(\Fc{q^{\star}}) = q^{\star} \implies q^{\star} \in [p_{\underline{j}+1}, p_{j}]$.
  But then $q^{\star}$ must be optimal, because if $m(\Fc{q^{\star}}) \in \{m(\Fub), m(\Flb)\}$ the relevant Karush--Kuhn--Tucker conditions are satisfied, while if $m(\Fc{q^{\star}}) \in (m(\Fub), m(\Flb))$ the subdifferential of $\varphi$ at $m(\Fc{q^{\star}})$ contains zero, as required.

  The final claim is that $q^{\star}$ is unique unless $s_{k} = 0$ and $s_{k+1} = 1$ for some $k \in \{1, \dots, J-1\}$.
  For $q \in [p_{k}, p_{k+1})$, the slope of $q - m(\Fc{q})$ in $q$ is $1 - (s_{k+1} - s_{k})$, which is strictly positive unless $s_{k} = 0$ and $s_{k+1} = 1$.
  If no $k \in \{1, \dots, J-1\}$ has $s_{k} = 0$ and $s_{k+1} = 1$, then $q - m(\Fc{q})$ is strictly increasing on $[p_{1}, p_{J}]$ and has exactly one root there.
  If there is a $k$ such that $s_{k} = 0$ and $s_{k+1} = 1$, then all of the mass lies in $[p_{k}, p_{k+1}]$, every $q$ in that interval solves $m(\Fc{q}) = q$, and the variance lower bound is zero.

  \textbf{(Upper bound)}
  First, we will establish that the upper variance bound is infinite when either choke price is infinite. Suppose $p_{J+1} = +\infty$ and $s_{J} < 1$ (otherwise we may set $p_{J+1}$ to be finite without loss of generality).
  Define the following distribution:
  \[
    \overline{F}(p) \equiv
    \begin{cases}
      \Flb(p), & p < p_{J}, \\
      1 - (1 - s_{J}) / (1 + p - p_{J})^2, & p_{J} \leq p.
    \end{cases}
  \]
  Then $\overline{F} \in \Fid$ with $v(\overline{F}) = +\infty$.
  To see this, suppose $\overline{V}$ is distributed according to $\overline{F}$.
  Then conditional on $\overline{V} > p_{J}$, the random variable $1 + \overline{V} - p_{J}$ follows a Pareto distribution with scale parameter $1$ and shape parameter $2$, which has finite mean but infinite variance.
  Since $\overline{V}$ is bounded conditional on $\overline{V} \leq p_{J}$ and $\Prob[\overline{V} > p_{J}] = 1 - s_{J} > 0$, it follows that $v(\overline{F}) = +\infty$, as desired.
  Note that it does not suffice to simply consider $\Flb$ instead of $\overline{F}$, since $v(\Flb)$ is undefined.
  Every value in $[v(\Fc{q^{\star}}), +\infty)$ can be attained by a distribution that coincides with $\Fc{q^{\star}}$ except that half of the mass $1 - s_{J}$ that it places on $p_{J}$ is moved to $p_{J} + t$ for an appropriate $t \geq 0$.
  A symmetric construction establishes that the upper variance bound is also infinite when $p_{0} = -\infty$ and $s_{1} > 0$.

  Now, consider the case in which both choke prices $p_{0}, p_{J+1}$ are finite.
  By \citet[][Theorem~2(i)]{stoye2010qe}, which applies in the case that both choke prices are finite, the variance upper bound is $\sup_{r \in [0, 1]} v(\Fd{r})$.
  By Lemma \ref{lem:compressed-dispersed}, $\Fd{r} \in \Fid$ for every $r \in [0, 1]$.
  We will express $m(\Fd{r})$ and $v(\Fd{r})$ as functions of $r \in [0, 1]$ that depend on prices and choice shares.
  To this end, let $k_{r}$ denote the index of the right-inclusive choice share ``bin'' in which $r$ lies,
  \[
    k_{r} \equiv \sum_{j=1}^{J}\IndicSmall{s_{j} < r \leq s_{j+1}}j.
  \]
  From the definition of the dispersed distribution around $r$, we see that
  \begin{align*}
    m(\Fd{r})
    &= \sum_{j=0}^{k_{r}-1}(s_{j+1} - s_{j})p_{j} + (r - s_{k_{r}})p_{k_{r}} + (s_{k_{r}+1} - r)p_{k_{r}+1} \\
    &\quad + \sum_{j=k_{r} + 1}^{J}(s_{j+1} - s_{j})p_{j+1}, \\
    v(\Fd{r}) &= \sum_{j=0}^{k_{r}-1}(s_{j+1} - s_{j})p_{j}^2 + (r - s_{k_{r}})p_{k_{r}}^2 + (s_{k_{r}+1} - r)p_{k_{r}+1}^2 \\
    &\quad + \sum_{j=k_{r} + 1}^{J}(s_{j+1} - s_{j})p_{j+1}^2 - m(\Fd{r})^2.
  \end{align*}
  Observe that $m(\Fd{r})$ is continuous, strictly decreasing (since $p_{k_{r}} - p_{k_{r}+1} < 0$ whenever $s_{k_{r}+1} - s_{k_{r}} > 0$), and piecewise linear in $r$, with $m(\Fd{0}) = m(\Flb)$ and $m(\Fd{1}) = m(\Fub)$.
  Define the function $\psi : [m(\Fub), m(\Flb)] \to \re_{+}$ that maps means in the identified set to the corresponding variance upper bound,
  \[
    \psi(m(\Fd{r})) = v(\Fd{r}) \text{ for all $r \in [0, 1]$}.
  \]
  We will establish that $\psi$ is strictly concave on its domain by showing that its right derivative $\partial_{+}\psi$ exists and is strictly decreasing on $[m(\Fub), m(\Flb))$.
  To this end, for $\mu \in [m(\Fub), m(\Flb))$ let $l_{\mu}$ denote the index of the left-inclusive mean ``bin'' in which $\mu$ lies,
  \[
    l_{\mu} \equiv \sum_{j=1}^{J}\IndicSmall{m(\Fd{s_{j+1}}) \leq \mu < m(\Fd{s_{j}})}j.
  \]
  Then there is a unique $r \in (s_{l_{\mu}}, s_{l_{\mu}+1}]$ satisfying $m(\Fd{r}) = \mu$, namely
  \[
    r_{\mu} \equiv \frac{s_{l_{\mu}}p_{l_{\mu}} - s_{l_{\mu}+1}p_{l_{\mu}+1} + \mu - \sum_{j=0}^{l_{\mu}-1}(s_{j+1} - s_{j})p_{j} - \sum_{j=l_{\mu} + 1}^{J}(s_{j+1} - s_{j})p_{j+1}}{p_{l_{\mu}} - p_{l_{\mu}+1}}.
  \]
  Substituting $r_{\mu}$ into our expression for $v(\Fd{r})$ and taking the right derivative with respect to $\mu$, we get that
  \[
    \partial_{+}\psi(\mu) = \frac{p_{l_{\mu}}^2 - p_{l_{\mu}+1}^2}{p_{l_{\mu}} - p_{l_{\mu}+1}} - 2\mu = p_{l_{\mu}} + p_{l_{\mu}+1} - 2\mu.
  \]
  Consider $j \in \{0, \dots, J\}$ with $m(\Fd{s_{j+1}}) < m(\Fd{s_{j}})$.
  Then $\partial_{+}\psi$ is strictly decreasing on $[m(\Fd{s_{j+1}}), m(\Fd{s_{j}}))$ since the coefficient on $\mu$ in the above expression is $-2 < 0$.
  In addition, suppose $m(\Fd{s_{j+1}}) > m(\Fub)$.
  Then
  \begin{align*}
    \lim_{\mu \uparrow m(\Fd{s_{j+1}})}\partial_{+}\psi(\mu) &= p_{\overline{j}} + p_{\overline{j}+1} - 2m(\Fd{s_{j+1}}) \\
    \text{where} \quad \overline{j} &\equiv \min\{k \in \{j+1, \dots, J\} : s_{k+1} - s_{k} > 0\}.
  \end{align*}
  It follows that $\partial_{+}\psi$ jumps down at $m(\Fd{s_{j+1}})$, that is,
  \[
    \lim_{\mu \uparrow m(\Fd{s_{j+1}})}\partial_{+}\psi(\mu) > \partial_{+}\psi(m(\Fd{s_{j+1}})) = p_{j} + p_{j+1} - 2m(\Fd{s_{j+1}}).
  \]
  As a result, $\partial_{+}\psi$ must be strictly decreasing on $[m(\Fub), m(\Flb))$, so $\psi$ is strictly concave on $[m(\Fub), m(\Flb)]$, as desired.

  It remains to show that $\psi$ is maximized at $m(\Fd{r^{\star}})$ whenever $r^{\star} \in (0, 1)$ satisfies either $m(\Fd{r^{\star}}) = \overline{Q}(r^{\star}, \Fm)$ or $\Fm(m(\Fd{r^{\star}})) = r^{\star}$.
  Such an $r^{\star}$ must exist since $m(\Fd{r})$ is continuous and strictly decreasing on $[0, 1]$, with $m(\Fd{0}) > \overline{Q}(0, \Fm)$ and $m(\Fd{1}) < \underline{Q}(1, \Fm)$.
  First, suppose that $m(\Fd{r^{\star}}) = \overline{Q}(r^{\star}, \Fm)$.
  Since $\Fm$ is a step function, the definition of $\overline{Q}$ in \eqref{eq:quantile-endpoints} implies that
  \[
    \overline{Q}(r, \Fm) = \IndicSmall{r = 1}(+\infty) + \sum_{j=0}^J\IndicSmall{s_{j} \leq r < s_{j+1}}\frac{p_{j} + p_{j+1}}{2}.
  \]
  So, $r^{\star} \in (0, 1)$ satisfies $p_{j} + p_{j+1} - 2m(\Fd{r^{\star}}) = 0$, where $j \in \{0, \dots, J\}$ is the index of the left-inclusive choice share ``bin'' in which $r^{\star}$ lies.
  This implies that the left derivative of $\psi$ at $m(\Fd{r^{\star}})$ is equal to zero,
  \[
    \partial_{-}\psi(m(\Fd{r^{\star}})) = \lim_{\mu \uparrow m(\Fd{r^{\star}})}\partial_{+}\psi(\mu) = 0,
  \]
  so we may conclude that $r^{\star}$ is optimal in this case.
  Now, suppose instead that $\Fm(m(\Fd{r^{\star}})) = r^{\star}$.
  Then $r^{\star} = s_{j+1} \in (0, 1)$ for some $j \in \{0, \dots, J-1\}$; if there are multiple such indices $j$, pick the smallest one.
  Then
  \begin{align*}
    \partial_{+}\psi(m(\Fd{r^{\star}}))
    &=
    p_{j} + p_{j+1} - 2m(\Fd{r^{\star}}) \leq 0 \\
    \text{and}
    \quad
    \partial_{-}\psi(m(\Fd{r^{\star}}))
    &=
    p_{\overline{j}} + p_{\overline{j}+1} - 2m(\Fd{r^{\star}}) > 0,
  \end{align*}
  where $\overline{j}$ is defined as before, and the inequalities follow from the definition of $\Fm$.
  So $r^{\star}$ is optimal, since the subdifferential of $-\psi$ at $m(\Fd{r^{\star}})$ contains zero, as required.

  The claim that $r^{\star}$ is unique follows because $\psi$ is strictly concave, so it has a unique maximizer $\mu^{\star}$.
  Because $m(\Fd{r})$ is strictly decreasing in $r$, exactly one $r \in [0, 1]$ satisfies $m(\Fd{r}) = \mu^{\star}$.
  We have shown that every $r^{\star}$ satisfying either condition in the statement maximizes $\psi$ at $m(\Fd{r^{\star}})$, so there is only one such $r^{\star}$.
\end{proof}

\begin{proof}[Proposition \ref{prop:quantile}]
  Let $G \in \Fid$ and $r \in [0, 1]$. First, consider the lower bound. By Proposition \ref{prop:bounds-on-df},
  \begin{align*}
    \{p \in \reext : G(p) \geq r\}
    &\subseteq
    \{p \in \reext : \Fub(p) \geq r\}, \\
    \text{so} \quad \underline{Q}(r, \Fub)
    = \inf\{p \in \reext : \Fub(p) \geq r\}
    &\leq \inf\{p \in \reext : G(p) \geq r\}
    = \underline{Q}(r, G).
  \end{align*}
  Second, consider the upper bound. By Proposition \ref{prop:bounds-on-df},
  \begin{align*}
    \{p \in \reext : G(p) \leq r \text{ or } p = -\infty\} &\subseteq \{p \in \reext : \Flb(p) \leq r \text{ or } p = -\infty\}, \\
    \text{so} \quad \overline{Q}(r, G) &= \sup\{p \in \reext : G(p) \leq r \text{ or } p = -\infty\} \\
    &\leq \sup\{p \in \reext : \Flb(p) \leq r \text{ or } p = -\infty\}
    = \overline{Q}(r, \Flb).
  \end{align*}
  It follows that the proposed bounds are valid, that is,
  \[
    Q(r, G) = [\underline{Q}(r, G), \overline{Q}(r, G)] \subseteq [\underline{Q}(r, \Fub), \overline{Q}(r, \Flb)]
  \]
  for any $G \in \Fid$.

  To verify that the proposed bounds are sharp, consider the dispersed distribution $\Fd{r}$ defined in Lemma \ref{lem:compressed-dispersed}.
  That result shows that $\Fd{r} \in \Fid$.
  By construction, we also know that $Q(r, \Fd{r}) = [\underline{Q}(r, \Fub), \overline{Q}(r, \Flb)]$.
  It follows that the proposed bounds are sharp, that is,
  \[
    \Qid(r) = \Big[\underline{Q}(r, \Fub), \overline{Q}(r, \Flb)\Big],
  \]
  as claimed.
  Note that a single distribution $\Fd{r}$ attains both bounds on the $r$th quantile simultaneously.
  The proposed expressions for each bound follow from
  \begin{align*}
    \underline{Q}(r, \Fub) &= \inf\{p \in \reext : \Fub(p) \geq r\} \\
    &= \IndicSmall{r = 0}(-\infty) + \IndicSmall{r > 0}\min\{p_{j} \in \{p_{0}, \dots, p_{J}\}: s_{j+1} \geq r\} \\
    &= \IndicSmall{r = 0}(-\infty) + \sum_{j=0}^J\IndicSmall{s_{j} < r \leq s_{j+1}}p_{j}, \\
    \text{and} \quad \overline{Q}(r, \Flb) &= \sup\{p \in \reext : \Flb(p) \leq r \text{ or } p = -\infty\} \\
    &= \IndicSmall{r = 1}(+\infty) + \IndicSmall{r < 1}\max\{p_{j} \in \{p_{1}, \dots, p_{J+1}\}: s_{j-1} \leq r\} \\
    &= \IndicSmall{r = 1}(+\infty) + \sum_{j=1}^{J+1}\IndicSmall{s_{j-1} \leq r < s_{j}}p_{j} \\
    &= \IndicSmall{r = 1}(+\infty) + \sum_{j=0}^J\IndicSmall{s_{j} \leq r < s_{j+1}}p_{j+1},
  \end{align*}
  using the convention that $0 \times \pm\infty \equiv 0$.
\end{proof}

\begin{proof}[Corollary \ref{cor:quantile-null}]
  The claim is that
  \[
    [p_{j}, p_{j+1}] \subseteq \Qid(r) \iff s_{j} - r \leq 0 \quad \text{and} \quad r - s_{j+1} \leq 0.
  \]
  By Proposition \ref{prop:quantile}, we have that
  \[
    [p_{j}, p_{j+1}] \subseteq \Qid(r) \iff \underline{Q}(r, \Fub) \leq p_{j} \quad \text{and} \quad p_{j+1} \leq \overline{Q}(r, \Flb).
  \]

  We first establish that $\underline{Q}(r, \Fub) \leq p_{j} \iff s_{j+1} \geq r$.
  Recall from the proof of Proposition \ref{prop:quantile} that
  \[
    \underline{Q}(r, \Fub) = \IndicSmall{r = 0}(-\infty) + \IndicSmall{r > 0}\min\{p_{k} \in \{p_{0}, \dots, p_{J}\}: s_{k+1} \geq r\},
  \]
  which shows that the $\impliedby$ direction follows immediately.
  Conversely, suppose that $\underline{Q}(r, \Fub) \leq p_{j}$.
  Then either $r = 0$, in which case $s_{j+1} \geq r$ holds trivially, or $r > 0$ so there exists $k \in \{0, \dots, J\}$ with $p_{k} \leq p_{j}$ and $s_{k+1} \geq r$.
  It follows that $s_{j+1} \geq r$, because choice shares must be monotonically increasing.

  The same argument, applied to the expression for $\overline{Q}(r, \Flb)$ in the proof of Proposition \ref{prop:quantile}, shows that $p_{j+1} \leq \overline{Q}(r, \Flb) \iff s_{j} \leq r$.
\end{proof}

\begin{proof}[Proposition \ref{prop:np-variance-asymptotics}]
  We first record the asymptotic distribution of the isotonic regression estimator that is used later in the proof.
  Let $T_{\S}(\cs)$ denote the tangent cone of $\S$ at $\cs$.
  Because $\S$ is a polytope and $\Pi_{\S}(\hat{\cs}_{n})$ is a least squares estimator constrained to $\S$, it follows from \citet[][Theorem 3]{andrews1999e} that
  \begin{align}
    \label{eq:isotonic-regression-limiting-distribution}
    \sqrt{n}(\Pi_{\S}(\hat{\cs}_{n}) - \cs) \dlim \Pi_{T_{\S}(\cs)}(\mathcal{N}(0, \Gamma_{0})),
  \end{align}
  where $\Pi_{T_{\S}(\cs)}$ projects onto $T_{\S}(\cs)$ with weights $\Prob[P_{i} = p_{j}]$.
  See also \citet[][Theorem 2]{anevskipastukhov2018ejos}, who derive this result in the specific case of isotonic regression, but with fixed regressors.
  We use in particular from \eqref{eq:isotonic-regression-limiting-distribution} the implications that $\sqrt{n}(\Pi_{\S}(\hat{\cs}_{n}) - \cs) = O_{p}(1)$ and $\Pi_{\S}(\hat{\cs}_{n}) \plim \cs$.
  Since $\cs \notin \vertices(\S)$, it follows that $\Pi_{\S}(\hat{\cs}_{n}) \notin \vertices(\S)$ with probability approaching one, so that $\hat{\nu}_{n}(\hat{\cs}_{n})$ is well-defined with probability approaching one.

  Now we proceed to analyze the estimator \eqref{eq:adjusted-var-estimator} by first centering it around $\nu(\cs)$, adding and subtracting $\cs$, then scaling by $\sqrt{n}$ to obtain
  \begin{align*}
    \sqrt{n}(\hat{\nu}_{n}(\hat{\cs}_{n}) - \nu(\cs))
    &=
    \nabla\nu(\Pi_{\S}(\hat{\cs}_{n}))\sqrt{n}(\hat{\cs}_{n} - \cs) + r_{n} \\
    \text{where}
    \quad
    r_{n}
    &\equiv
    \sqrt{n}(\nu(\Pi_{\S}(\hat{\cs}_{n})) - \nu(\cs) - \nabla\nu(\Pi_{\S}(\hat{\cs}_{n}))(\Pi_{\S}(\hat{\cs}_{n}) - \cs)).
  \end{align*}
  Since $\Pi_{\S}(\hat{\cs}_{n}) \plim \cs$ and $\nabla\nu$ is continuous at $\cs \in \S \setminus \vertices(\S)$, we have that $\nabla\nu(\Pi_{\S}(\hat{\cs}_{n}))$ is consistent for $\nabla\nu(\cs)$ by the continuous mapping theorem.
  By Slutsky's theorem, we conclude that the first term converges to the desired limiting distribution,
  \[
    \nabla\nu(\Pi_{\S}(\hat{\cs}_{n}))\sqrt{n}(\hat{\cs}_{n} - \cs) \dlim \mathcal{N}(0, \nabla\nu(\cs)\Gamma_{0}\nabla\nu(\cs)^{\prime}).
  \]

  It remains to show that $r_{n} \plim 0$, which delivers the conclusion from Slutsky's theorem.
  From Lemma \ref{lem:variance-differentiable}, we know that because $\cs \in \S \setminus \vertices(\S)$, $\nu$ is Hadamard directionally differentiable at $\cs$ tangentially to $T_{\S}(\cs)$.
  That result also shows that its directional derivative is given by the linear map $\nabla\nu(\cs)$.
  Applying \citet[][Theorem 2.1]{fangsantos2019res} to $\nu$, we have that
  \[
    \sqrt{n}(\nu(\Pi_{\S}(\hat{\cs}_{n})) - \nu(\cs)) - \nabla\nu(\cs)\sqrt{n}(\Pi_{\S}(\hat{\cs}_{n}) - \cs) \plim 0,
  \]
  since $\sqrt{n}(\Pi_{\S}(\hat{\cs}_{n}) - \cs)$ converges in distribution to a limit supported on $T_{\S}(\cs)$, by \eqref{eq:isotonic-regression-limiting-distribution}.
  Adding and subtracting to $r_{n}$ then applying this observation gives
  \begin{align*}
    r_{n}
    =
    (\nabla\nu(\cs) - \nabla\nu(\Pi_{\S}(\hat{\cs}_{n})))\sqrt{n}(\Pi_{\S}(\hat{\cs}_{n}) - \cs) + o_{p}(1)
    =
    o_{p}(1)O_{p}(1) + o_{p}(1)
    =
    o_{p}(1),
  \end{align*}
  because $\nabla\nu(\cs) - \nabla\nu(\Pi_{\S}(\hat{\cs}_{n}))$ is $o_{p}(1)$, as previously discussed, and $\sqrt{n}(\Pi_{\S}(\hat{\cs}_{n}) - \cs)$ is $O_{p}(1)$.

  That $\nabla\nu(\Pi_{\S}(\hat{\cs}_{n}))\hat{\Gamma}_{n}\nabla\nu(\Pi_{\S}(\hat{\cs}_{n}))^{\prime}$ is a consistent estimator of the asymptotic covariance matrix follows from the continuous mapping theorem and the consistency of $\hat{\Gamma}_{n}$ (Section \ref{sec:estimation}).
\end{proof}

\begin{lemma}
  \label{lem:unimodal}
  For any $z \in \re^{J}$, let $T(j) \equiv \max\{z_{1}, \dots, z_{j}, -z_{j+1}, \dots, -z_{J}\}$ and $k \in \argmin_{0 \leq j \leq J} T(j)$.
  Then $T$ is weakly decreasing on $\{0, \dots, k\}$ and weakly increasing on $\{k, \dots, J\}$. In particular, this holds for $T(j) = T_{nj}$, the test statistic in Section \ref{sec:estinf:nonparamquant}.
\end{lemma}

\begin{proof}[Lemma \ref{lem:unimodal}]
  For $j \in \{0, \dots, J\}$, let
  \[
    T(j) \equiv \max\{z_{1}, \dots, z_{j}, -z_{j+1}, \dots, -z_{J}\},
  \]
  where $z \in \re^{J}$ is an arbitrary vector, and let $k \in \argmin_{0 \leq j \leq J} T(j)$.
  We will show that $T$ is weakly increasing on $\{k, \dots, J\}$.

  Let $l \in \{k, \dots, J\}$ be the first index such that $T(l) \neq T(k)$; if no such $l$ exists, we are done.
  Then it must be the case that $T(l) > T(k)$, since $T(k)$ is minimal by assumption.
  It follows that $T(l) = z_{l}$, since all other components also appear in the expression for $T(l-1) = T(k)$.
  Now, let $m \in \{l, \dots, J\}$ be the first index such that $T(m) \neq T(l)$; if no such $m$ exists, we are done.
  Then it must be the case that $T(m) > T(l)$, since the expression for $T(m)$ includes the component $z_{l} = T(l)$.
  It follows that $T(m) = z_{m}$, by the same reasoning as before.
  The desired conclusion follows by induction.

  A symmetric argument establishes that $T$ is weakly decreasing on $\{0, \dots, k\}$.
  Setting $z = \diag\{\hat{\varsigma}_{n}\}^{-1}\sqrt{n}(\hat{\cs}_{n} - r)$ gives $T(j) = T_{nj}$, so the above argument applies to the test statistic proposed in Section \ref{sec:estinf:nonparamquant}.
\end{proof}

\begin{proof}[Proposition \ref{prop:np-quantile-lf}]
  The first-step upper confidence rectangle for $\diag\{d_{j}\}(\cs - r)$ is given by
  \[
    M_{nj} \equiv \{\mu \in \re^{J} : \mu \leq \diag\{d_{j}\}(\hat{\cs}_{n} - r) + e\hat{\varsigma}_{n} / \sqrt{n}\}.
  \]
  Let the ``feasible set'' denote the set of $\mu \in M_{nj}$ consistent with both the null hypothesis $H_{0j}(r)$ and the restriction that $\cs \in \S$.
  Since $\diag\{d_{j}\}$ is its own inverse, a vector $\mu$ is feasible if and only if $\mu = \diag\{d_{j}\}(\tilde{\cs} - r)$ for some $\tilde{\cs} \in \S$ such that
  \begin{align}
    \tilde{s}_{k}
    &\leq
    \min\{r, \hat{s}_{k,n} + e\hat{\varsigma}_{k,n} / \sqrt{n}\}
    \text{ for all } k \in \{1, \dots, j\},
    \quad
    \text{and}
    \label{eq:lf-quant-ub} \\
    \tilde{s}_{k}
    &\geq \max\{r, \hat{s}_{k,n} - e\hat{\varsigma}_{k,n} / \sqrt{n}\}
    \text{ for all } k \in \{j+1, \dots, J\}.
    \label{eq:lf-quant-lb}
  \end{align}
  \cite{romanoshaikhwolf2014e} exploit the fact that the critical value $\hat{c}_{nj}$ is weakly increasing in each component of $\mu$ to arrive at a simple closed-form expression for the least favorable value $\mu^{\star}_{nj}$.
  This requires a feasible $\mu^{\star}_{nj}$ such that $\mu \leq \mu^{\star}_{nj}$ for all $\mu$ in the feasible set.
  We claim that such a $\mu^{\star}_{nj}$ exists in the current setting as well, and is given by
  \begin{align*}
    [\mu^{\star}_{nj}]_{k}
    &=
    \min_{l \in \{k, \dots, j\}}\{\min\{r, \hat{s}_{l,n} + e\hat{\varsigma}_{l,n} / \sqrt{n}\}\} - r
    \text{ for all } k \in \{1, \dots, j\},
    \quad
    \text{and}
    \\
    [\mu^{\star}_{nj}]_{k}
    &=
    r - \max_{l \in \{j+1,\dots,k\}}\{\max\{r, \hat{s}_{l,n} - e\hat{\varsigma}_{l,n} / \sqrt{n}\}\}
    \text{ for all } k \in \{j+1, \dots, J\}.
  \end{align*}
  Consider the corresponding $\cs^{\star}_{nj} \equiv \diag\{d_{j}\}\mu^{\star}_{nj} + r$.
  Then $\cs^{\star}_{nj}$ satisfies \eqref{eq:lf-quant-ub} and \eqref{eq:lf-quant-lb} by construction.
  We also have that $\cs^{\star}_{nj} \in \S$, because the cumulative minimum over fewer and fewer elements must weakly increase, the cumulative maximum over more and more elements must also weakly increase, and $[\cs^{\star}_{nj}]_{j} \leq r \leq [\cs^{\star}_{nj}]_{j+1}$, with all components in $[0, 1]$ since $r$ and each $\hat{s}_{l,n}$ lie in $[0, 1]$.
  So, the proposed $\mu^{\star}_{nj}$ is indeed feasible.

  Now, suppose for the sake of contradiction that there exists a feasible $\mu \in \re^{J}$ with $\mu_{k} > [\mu^{\star}_{nj}]_{k}$ for some $k \in \{1, \dots, J\}$, and let $\tilde{\cs} \equiv \diag\{d_{j}\}\mu + r$.
  Suppose $k \in \{1, \dots, j\}$.
  Then we must have $\tilde{s}_{k} > \min\{r, \hat{s}_{l,n} + e\hat{\varsigma}_{l,n} / \sqrt{n}\}$ for some $l \in \{k, \dots, j\}$.
  The right-hand side of this inequality must be an upper bound for $\tilde{s}_{l}$ by \eqref{eq:lf-quant-ub}, but $\tilde{s}_{l} \geq \tilde{s}_{k}$ since $\tilde{\cs} \in \S$, so we have reached a contradiction.
  Suppose instead that $k \in \{j+1, \dots, J\}$.
  Then we must have $\tilde{s}_{k} < \max\{r, \hat{s}_{l,n} - e\hat{\varsigma}_{l,n} / \sqrt{n}\}$ for some $l \in \{j+1,\dots,k\}$.
  The right-hand side of this inequality must be a lower bound for $\tilde{s}_{l}$ by \eqref{eq:lf-quant-lb}, but $\tilde{s}_{l} \leq \tilde{s}_{k}$ since $\tilde{\cs} \in \S$, so we have reached a contradiction.
  We conclude that $\mu \leq \mu^{\star}_{nj}$ for all $\mu$ in the feasible set.
  Arguing as in \cite{romanoshaikhwolf2014e}, then, $\mu^{\star}_{nj}$ is least favorable in the sense that it yields the largest possible critical value $\hat{c}_{nj}$ among all values $\mu$ in the feasible set.
\end{proof}

\clearpage

\inputbibliography{vawa}

\begin{supplementalappendix}
  \supplementalappendixtoc

  \clearpage

  \section{Proof of Lemma \ref{lem:variance-differentiable}}
  \label{sec:proof-variance-differentiable}

  \begin{proof}[Lemma \ref{lem:variance-differentiable}]
    Suppose that both choke prices are finite, so that the population bounds are non-trivial.
    Denote the function that maps choice shares to bounds on the variance of WTP by $\nu : \S \to \re^{2}_{+}$, so that
    \[
      \nu(\cs) =
      \begin{bmatrix}v(\Fc{q^{\star}}) \\ v(\Fd{r^{\star}})
      \end{bmatrix},
    \]
    where $v(\Fc{q^{\star}})$ and $v(\Fd{r^{\star}})$ are defined as in Proposition \ref{prop:variance-solutions}.
    The proof of Lemma \ref{lem:variance-differentiable} is somewhat different for the lower and upper bounds.

    \textbf{(Lower bound)}
    To prove that the lower variance bound is continuously differentiable in $\cs$, we will provide an alternative characterization of the bound as the optimal value of a weakly convex quadratic program.
    Define the $(J + 1) \times J$-dimensional matrix
    \[
      D \equiv
      \begin{bmatrix}
        1 & -1 & 0 & \cdots & 0 & 0 \\
        0 & 1 & -1 & \cdots & 0 & 0 \\
        \vdots & \vdots & \vdots & \ddots & \vdots & \vdots \\
        0 & 0 & 0 & \cdots & 1 & -1
      \end{bmatrix}^{\prime},
    \]
    along with the following vectors in $\re^{J+1}$,
    \begin{gather*}
      \underline{p} \equiv
      \begin{bmatrix}
        p_{0} & \cdots & p_{J}
      \end{bmatrix}^{\prime},
      \quad
      \overline{p}
      \equiv
      \begin{bmatrix}
        p_{1} & \cdots & p_{J+1}
      \end{bmatrix}^{\prime},
      \quad
      e \equiv
      \begin{bmatrix}
        0 & \cdots & 0 & 1
      \end{bmatrix}^{\prime},
      \quad
      f \equiv D\cs + e.
    \end{gather*}
    Observe that $f \geq 0$ with $\boldsymbol{1}^{\prime}f = 1$, so $f$ lies in the $J$-simplex
    \[
      \Delta^{J} \equiv \{f \in \re^{J+1} : f \geq 0, \boldsymbol{1}^{\prime}f = 1\}.
    \]
    It will be convenient to parameterize the program in terms of $f$, rather than $\cs$.
    In particular, the variance lower bound can be expressed as
    \begin{align}
      \label{eq:variance-lower-bound-QP}
      v(\Fc{q^{\star}})
      &=
      \min_{\eta \in [0, 1]^{J+1}}
      p^{\prime}(\diag\{f\} - f f^{\prime})p \notag \\
      &\text{s.t.}
      \quad
      p = \underline{p} + \diag\{\overline{p} - \underline{p}\}\eta.
    \end{align}
    To see this, notice that the objective of the above program corresponds to the variance of a discrete random variable supported on $p$ with probability mass function $f$, where $\underline{p} \leq p \leq \overline{p}$.
    By construction, the set of all such distributions is a subset of $\Fid$, but a superset of the set of all compressed distributions $\{\Fc{q} : q \in [p_{0}, p_{J+1}]\}$.
    So by \cite{stoye2010qe}, the optimized objective must equal $v(\Fc{q^{\star}})$; that is, the optimal compressed distribution $\Fc{q^{\star}}$ corresponds to a discrete random variable supported on $p^{\star}$ with probability mass function $f$, where $p^{\star}$ is optimal for the above program.

    Suppose that $f > 0$.
    In this case, we will show that the solution $p^{\star}$ is unique.
    First, notice that the matrix $\diag\{f\} - f f^{\prime}$ is positive semidefinite, and that its null space is spanned by the constant vector $\boldsymbol{1} \in \re^{J+1}$.
    It follows that $p^{\star}$ must be unique up to a constant.
    Now, suppose for the sake of contradiction that $p^{\star} + c$ is feasible for some $c > 0$.
    Then we must have $p^{\star} < \overline{p}$.
    Consider the gradient of the objective with respect to $p^{\star}$,
    \[
      2 p^{\star\prime} (\diag\{f\} - f f^{\prime}) = 2(p^{\star} - f^{\prime}p^{\star})^{\prime}\diag\{f\}.
    \]
    Since $p^{\star}$ is optimal by assumption, it must be the case that the above gradient is non-negative; otherwise, we could decrease the objective by increasing some component of $p^{\star}$, which is feasible since $p^{\star} < \overline{p}$.
    But this implies that $p^{\star} \geq f^{\prime}p^{\star}$, and therefore that $p^{\star}$ is a constant vector, because $f > 0$.
    Note that this is infeasible if $J \geq 2$, since $p_{1} < p_{2}$ by assumption.
    If $J = 1$, then we must have $p^{\star} = [p_{1}, p_{1}]'$, which contradicts the fact that $p^{\star} < \overline{p}$.
    A symmetric argument applies for $c < 0$, so we have reached a contradiction, as desired.
    We conclude that $p^{\star}$ is unique whenever $f > 0$, and $f$ has at least two components.

    Following \cite{oyamatakenawa2018jome}, we can now apply Danskin's theorem to conclude that the value function of the program given by \eqref{eq:variance-lower-bound-QP}, call it $\nu_{l}(f)$, is in fact differentiable whenever $f > 0$, with derivative given by the usual envelope formula.
    To verify the conditions of the theorem, observe that the set $[0, 1]^{J+1}$ is compact, the objective is differentiable in $\eta$ and $f$, and the partial derivative of the objective with respect to $f$ is continuous in $\eta$ and $f$.
    Since $p^{\star}$ is unique, we have that
    \[
      \nabla \nu_{l}(f) = p^{\star\prime}\diag\{p^{\star} - 2f^{\prime}p^{\star}\}.
    \]
    So, we have shown that $\nu_{l}$ is differentiable on $\interior(\Delta^{J})$.
    We must now make precise the sense in which $\nu_{l}$ is also differentiable on $\boundary(\Delta^{J}) \setminus \vertices(\Delta^{J})$, where $\vertices(\Delta^{J})$ denotes the vertices of the simplex.

    Suppose some subvector of $f$, call it $f_{\J}$, is equal to zero, while the remaining components $f_{-\J}$ are strictly positive.
    Then so long as $f_{-\J}$ contains at least two components, we may apply our previous argument to conclude that $p^{\star}_{-\J}$ is unique.
    On the other hand, the subvector $p^{\star}_{\J}$ must satisfy $\underline{p}_{\J} \leq p^{\star}_{\J} \leq \overline{p}_{\J}$, but is otherwise unrestricted.
    By Danskin's theorem, the Hadamard directional derivative of $\nu_{l}$ with respect to $f$ in the direction $h$ is given by
    \begin{align*}
      \nabla_{h} \nu_{l}(f)
      &=
      \min_{p} p^{\prime}\diag\{p - 2f^{\prime}p\}h
      \\
      &\text{s.t.}
      \quad
      \underline{p}_{\J} \leq p_{\J} \leq \overline{p}_{\J} \quad \text{and} \quad p_{-\J} = p^{\star}_{-\J}.
    \end{align*}
    Note that it is important that we restrict attention to directions $h$ that lie in the tangent cone of $\Delta^{J}$ at $f$.
    This is because the theoretical object that $\nu_{l}$ represents is not well-defined outside of $\Delta^{J}$.
    As a result, the behavior of $\nu_{l}$ outside of $\Delta^{J}$ depends on the particular representation of the variance lower bound that we have chosen in \eqref{eq:variance-lower-bound-QP}, which is analytically convenient but otherwise arbitrary.
    It suffices to consider directions $h$ with $h_{\J} \geq 0$, in which case the above optimization problem can be solved coordinatewise for each $j \in \J$ to get
    \begin{equation}
      \label{eq:variance-lower-bound-edge-case}
      p_{\J}^{\star}
      \equiv
      \max\{\underline{p}_{\J}, \min\{\overline{p}_{\J}, f^{\prime}p^{\star}\}\},
    \end{equation}
    keeping in mind that the quantity $f^{\prime}p^{\star} = f^{\prime}_{-\J}p^{\star}_{-\J}$ does not depend on $p_{\J}^{\star}$.
    Notice that the above solution does not depend on the choice of direction $h$.
    So, $\nu_{l}(f)$ is differentiable on the boundary of the simplex $\Delta^{J}$ in the sense that the Hadamard directional derivative of $\nu_{l}$ at $f$ is given by a linear map when restricted to directions $h$ that lie in the tangent cone of $\Delta^{J}$ at $f$.

    All that remains is to consider the case in which $f_{-\J}$ only contains a single component, that is, $f$ is a vertex of $\Delta^{J}$.
    Then $p^{\star}_{-\J}$ is not unique, and $\nu_{l}$ need not be differentiable at $f$ in the sense given in the previous paragraph.\footnote{
      For example, let $J = 2$ and $f = [0, 1, 0]'$, so that $\nu_{l}(f) = 0$.
      Every direction in the tangent cone of $\Delta^{J}$ at $f$ has the form $h = [h_{1}, -(h_{1} + h_{3}), h_{3}]'$ with $h_{1}, h_{3} \geq 0$.
      Suppose they are not both zero.
      For small $t > 0$, $\nu_{l}(f + th)$ is the smallest variance of a random variable that places mass $t h_{1}$, $1 - t(h_{1} + h_{3})$, and $t h_{3}$ on points $x_{1} \in [p_{0}, p_{1}]$, $x_{2} \in [p_{1}, p_{2}]$, and $x_{3} \in [p_{2}, p_{3}]$, respectively.
      Taking $x_{1} = p_{1}$, $x_{3} = p_{2}$, and $x_{2} = m \equiv (h_{1}p_{1} + h_{3}p_{2})/(h_{1} + h_{3})$, and bounding the variance by the second moment about $m$, shows that $\nu_{l}(f + th) \leq t\,h_{1}(p_{1} - m)^{2} + t\,h_{3}(p_{2} - m)^{2}$.
      Conversely, for any feasible $x$ with mean $\mu$, the variance is at least
      \[
        t\left[h_{1}(x_{1} - \mu)^{2} + h_{3}(x_{3} - \mu)^{2}\right]
        \geq
        t\,\frac{h_{1}h_{3}}{h_{1} + h_{3}}(x_{3} - x_{1})^{2}
        \geq
        t\,\frac{h_{1}h_{3}}{h_{1} + h_{3}}(p_{2} - p_{1})^{2},
      \]
      where the first inequality minimizes over $\mu$ and the second uses $x_{1} \leq p_{1} < p_{2} \leq x_{3}$.
      The upper bound equals the same quantity, so
      \[
        \nu_{l}(f + th) = t\,\frac{h_{1}h_{3}}{h_{1} + h_{3}}(p_{2} - p_{1})^{2}.
      \]
      The directional derivative $h \mapsto \frac{h_{1}h_{3}}{h_{1} + h_{3}}(p_{2} - p_{1})^{2}$ is therefore not linear: it is zero in the directions $[1, -1, 0]'$ and $[0, -1, 1]'$, but is equal to $(p_{2} - p_{1})^{2}/2$ in the direction $[1, -2, 1]'$ given by their sum.
    }
    Since $\cs \mapsto D\cs + e$ is an affine bijection from $\S$ onto $\Delta^{J}$ that maps $\vertices(\S)$ onto $\vertices(\Delta^{J})$, these are exactly the points excluded in the statement of Lemma \ref{lem:variance-differentiable}.

    We conclude by restating our results in terms of choice shares.
    Recall that $\S \equiv \{s \in \re^{J} : 0 \leq s_{1} \leq \dots \leq s_{J} \leq 1\}$.
    Then the variance lower bound is differentiable when viewed as a function of choice shares $\nu_{l} : \S \to \re_{+}$, except perhaps at the vertices of $\S$.
    The derivative is given by
    \[
      \nabla\nu_{l}(\cs) = p^{\star\prime}\diag\{p^{\star} - 2(D\cs + e)^{\prime}p^{\star}\}D,
    \]
    where $p^{\star}$ solves the quadratic program given by \eqref{eq:variance-lower-bound-QP}. Let
    \[
      \J \equiv \{j \in \{1, \dots, J+1\} : (D\cs + e)_{j} = 0\}.
    \]
    Then the corresponding subvector $p^{\star}_{\J}$ of $p^{\star}$ is given by \eqref{eq:variance-lower-bound-edge-case}.

    Finally, we verify that the above derivative is continuous on $\S \setminus \vertices(\S)$.
    Let $\cs \in \S \setminus \vertices(\S)$, and denote the corresponding value of $p^{\star}$ by $p^{\star}(\cs)$ in order to emphasize its dependence on $\cs$.
    Then from our previous results, we can conclude that $p^{\star}(\cs)$ is the unique vector in $\re^{J+1}$ satisfying the optimality condition
    \[
      p^{\star}(\cs) = \max\{\underline{p}, \min\{\overline{p}, (D\cs + e)^{\prime}p^{\star}(\cs)\}\}.
    \]
    This follows from the definition of $p^{\star}_{\J}(\cs)$ and the fact that $p^{\star}_{-\J}(\cs)$ is optimal and unique.
    Since $p^{\star}(\cs)$ must lie in the compact set $[p_{0}, p_{J+1}]^{J+1}$, Berge's theorem of the maximum ensures that the set of fixed points of the above equation is upper hemicontinuous at $\cs$.\footnote{
      Notice that it is not enough to simply apply the maximum theorem to the program given by \eqref{eq:variance-lower-bound-QP}, since this does not pin down $p^{\star}_{\J}(\cs)$; we must verify continuity of $p^{\star}(\cs)$ at $\cs \in \boundary(\S) \setminus \vertices(\S)$ as well.
    }
    By uniqueness of $p^{\star}(\cs)$, it follows that $p^{\star}(\cs)$ is continuous at $\cs$, and therefore so is $\nabla\nu_{l}(\cs)$, as required.

    \textbf{(Upper bound)} The proof for the upper variance bound proceeds in much the same way as the proof for the lower bound.
    Let both choke prices $p_{0}$ and $p_{J+1}$ be finite so that the variance upper bound is finite.
    Let $\tilde{D}$ and $\tilde{e}$ be defined analogously to $D$ and $e$, but as a $(J+2)\times(J+1)$-dimensional matrix and $(J+2)$-dimensional vector, respectively.
    In addition, define the $(J+2)$-dimensional vector
    \[
      \tilde{p}
      \equiv
      \begin{bmatrix}
        p_{0} & \cdots & p_{J+1}
      \end{bmatrix}^{\prime},
    \]
    and recall that $f \equiv D\cs + e$.
    Note that by definition, all dispersed distributions $\Fd{r}$ are discrete distributions supported on $\tilde{p}$.
    In addition, the probability mass function of any discrete distribution in the identified set $\Fid$ supported on $\tilde{p}$ may be written as
    \[
      \tilde{f}
      \equiv
      \tilde{D}\left(
        \diag\{1 - \eta\}
        \begin{bsmallmatrix}
          0 \\ \cs
        \end{bsmallmatrix}
        +
        \diag\{\eta\}
        \begin{bsmallmatrix}
          \cs \\ 1
        \end{bsmallmatrix}
      \right)
      + \tilde{e}
    \]
    for some $\eta \in [0, 1]^{J+1}$.
    It will be convenient to express $\tilde{f}$ in terms of $f$ rather than $\cs$,
    \[
      \tilde{f} =
      \begin{bmatrix}
        0 \\ f
      \end{bmatrix}
      + \tilde{D}\diag\{f\}\eta.
    \]
    Then the variance upper bound may be expressed as
    \begin{align}
      \label{eq:variance-upper-bound-QP}
      v(\Fd{r^{\star}})
      &=
      \max_{\eta \in [0, 1]^{J+1}}
      \tilde{p}^{\prime}(\diag\{\tilde{f}\}
      - \tilde{f}\tilde{f}^{\prime})\tilde{p} \notag \\
      &\text{s.t.}
      \quad
      \tilde{f}
      =
      \begin{bmatrix}
        0 \\ f
      \end{bmatrix}
      + \tilde{D}\diag\{f\}\eta.
    \end{align}
    The reasoning here is analogous to that given in the case of the lower bound: the feasible set of distributions is a subset of $\Fid$, but a superset of the set of all dispersed distributions $\{\Fd{r} : r \in [0, 1]\}$.
    By \cite{stoye2010qe}, the optimized objective must equal $v(\Fd{r^{\star}})$; that is, the optimal dispersed distribution $\Fd{r^{\star}}$ corresponds to a discrete random variable supported on $\tilde{p}$ with probability mass function $\tilde{f}^{\star}$, where $\tilde{f}^{\star}$ is optimal for the above program.

    We will now establish that the solution $\eta^{\star}$ is unique whenever $f > 0$.
    To show this, it will be helpful to simplify the objective of the above program:
    \begin{align*}
      \tilde{p}^{\prime}(\diag\{\tilde{f}\}
      - \tilde{f}\tilde{f}^{\prime})\tilde{p}
      &= \tilde{p}^{\prime}\diag\{\tilde{p}\}
      \begin{bsmallmatrix}
        0 \\ f
      \end{bsmallmatrix} -
      \begin{bsmallmatrix}
        0 & f^{\prime}
      \end{bsmallmatrix}
      \tilde{p}\tilde{p}^{\prime}
      \begin{bsmallmatrix}
        0 \\ f
      \end{bsmallmatrix}
      \\
      &\quad +
      \left(
        \tilde{p}^{\prime}\diag\{\tilde{p}\}
        - 2
        \begin{bsmallmatrix}
          0 & f^{\prime}
        \end{bsmallmatrix}
        \tilde{p}\tilde{p}^{\prime}
      \right)
      \tilde{D}\diag\{f\}\eta \\
      &\quad -
      \eta^{\prime}\diag\{f\}\tilde{D}^{\prime}\tilde{p}\tilde{p}^{\prime}\tilde{D}\diag\{f\}\eta.
    \end{align*}
    Notice that $\tilde{D}^{\prime}\tilde{p} = -(\overline{p} - \underline{p})$ and $\tilde{D}^{\prime}\diag\{\tilde{p}\}\tilde{p} = -(\overline{p} - \underline{p})(\overline{p} + \underline{p})$.
    For ease of notation, let $g \equiv \diag\{f\}(\overline{p} - \underline{p})$; since $f > 0$ by assumption, we have $g > 0$ as well.
    Then we may express the objective as
    \[
      -\eta^{\prime}gg^{\prime}\eta - g^{\prime}\diag\{\overline{p} + \underline{p} - 2f^{\prime}\overline{p}\}\eta + \overline{p}^{\prime}(\diag\{f\} - f f^{\prime})\overline{p}.
    \]
    The gradient of the objective at $\eta^{\star}$ is therefore given by
    \[
      2g^{\prime}\diag\{f^{\prime}\overline{p} - g^{\prime}\eta^{\star} - (\overline{p} + \underline{p}) / 2\}.
    \]

    Now, suppose for the sake of contradiction that there exists another solution $\tilde{\eta}^{\star} \neq \eta^{\star}$.
    Then the difference between $\tilde{\eta}^{\star}$ and $\eta^{\star}$ must lie in the null space of $g g^{\prime}$, meaning we must have $g^{\prime}\tilde{\eta}^{\star} = g^{\prime}\eta^{\star}$.
    As a result, the gradient of the objective at $\tilde{\eta}^{\star}$ is identical to the above expression.
    In particular, because both $\eta^{\star}$ and $\tilde{\eta}^{\star}$ are assumed to be optimal, this implies that all components of $\eta^{\star}$ and $\tilde{\eta}^{\star}$ at which the above gradient is non-zero must coincide: if the $j$th component of the gradient is positive, then $\eta^{\star}_{j} = \tilde{\eta}^{\star}_{j} = 1$, while if it is negative, then $\eta^{\star}_{j} = \tilde{\eta}^{\star}_{j} = 0$.

    Since $g > 0$, there can be at most one component of the gradient that is exactly equal to zero, because the vector $(\overline{p} + \underline{p}) / 2$ is strictly increasing.
    If no such component exists, then we have reached a contradiction, because $\tilde{\eta}^{\star} = \eta^{\star}$.
    If such a component does exist, denote it by $j$, and the rest by $-j$.
    Then $\tilde{\eta}^{\star}_{j}$ must satisfy
    \begin{align*}
      0 &=
      2g_{j}(f^{\prime}\overline{p}
        - g_{j}\tilde{\eta}^{\star}_{j}
        - g^{\prime}_{-j}\tilde{\eta}^{\star}_{-j}
      - (\overline{p}_{j} + \underline{p}_{j}) / 2)
      \\
      \iff
      \tilde{\eta}^{\star}_{j}
      &=
      \frac{f^{\prime}\overline{p}
        - g^{\prime}_{-j}\tilde{\eta}^{\star}_{-j}
      - (\overline{p}_{j} + \underline{p}_{j}) / 2}{g_{j}}.
    \end{align*}
    But then we must have $\tilde{\eta}^{\star}_{j} = \eta^{\star}_{j}$, since we know that $g^{\prime}_{-j}\tilde{\eta}^{\star}_{-j} = g^{\prime}_{-j}\eta^{\star}_{-j}$, so we have reached a contradiction, because $\tilde{\eta}^{\star} = \eta^{\star}$.
    We conclude that $\eta^{\star}$ is unique whenever $f > 0$.\footnote{
      Notice that unlike in the proof for the lower bound, we have not used the fact that $f$ must have at least two components (since $J \geq 1$).
      Indeed, when $f$ is a scalar (and therefore must equal $1$), the unique solution is given by $\eta^{\star} = \frac{1}{2}$.
    }

    We can now apply Danskin's theorem to conclude that the value function of the program given by \eqref{eq:variance-upper-bound-QP}, call it $\nu_{u}(f)$, is differentiable whenever $f > 0$.
    To verify the conditions of the theorem, observe that the set $[0, 1]^{J+1}$ is compact, the objective is differentiable in $\eta$ and $f$, and the partial derivative of the objective with respect to $f$ is continuous in $\eta$ and $f$.
    Since $\eta^{\star}$ is unique, we have that
    \[
      \nabla \nu_{u}(f)
      =
      \tilde{p}^{\prime}\diag\{\tilde{p} - 2\tilde{f}^{\star\prime}\tilde{p}\}
      \left(
        \begin{bsmallmatrix}
          \boldsymbol{0}^{\prime} \\ \boldsymbol{I}
        \end{bsmallmatrix}
        + \tilde{D}\diag\{\eta^{\star}\}
      \right),
    \]
    where $\boldsymbol{0} \in \re^{J+1}$ and $\boldsymbol{I}$ denotes the $(J+1)\times(J+1)$-dimensional identity matrix.

    Suppose some subvector of $f$, call it $f_{\J}$, is equal to zero, while the remaining components $f_{-\J}$ are strictly positive.
    Then we can apply our previous argument to conclude that $\eta^{\star}_{-\J}$ is unique.
    On the other hand, the subvector $\eta^{\star}_{\J}$ must satisfy $0 \leq \eta^{\star}_{\J} \leq 1$, but is otherwise unrestricted.
    By Danskin's theorem, the Hadamard directional derivative of $\nu_{u}$ with respect to $f$ in the direction $h$ is given by
    \begin{align*}
      \nabla_{h} \nu_{u}(f)
      &=
      \max_{\eta}
      \tilde{p}^{\prime}\diag\{\tilde{p} - 2\tilde{f}^{\prime}\tilde{p}\}
      \left(
        \begin{bsmallmatrix}
          \boldsymbol{0}^{\prime}
          \\ \boldsymbol{I}
        \end{bsmallmatrix}
        + \tilde{D}\diag\{\eta\}
      \right)h \\
      &\text{s.t.} \quad 0 \leq \eta_{\J} \leq 1, \quad \eta_{-\J} = \eta^{\star}_{-\J}, \quad \text{and} \quad \tilde{f} =
      \begin{bsmallmatrix}
        0 \\ f
      \end{bsmallmatrix}
      + \tilde{D}\diag\{f\}\eta.
    \end{align*}
    Let $h$ be such that $h_{\J} \geq 0$, in which case the above optimization problem can be solved coordinatewise for each $j \in \J$ to get
    \begin{equation}
      \label{eq:variance-upper-bound-edge-case}
      \eta_{\J}^{\star} \equiv \IndicSmall{(\overline{p}_{\J} + \underline{p}_{\J}) / 2 \leq \tilde{f}^{\star\prime}\tilde{p}},
    \end{equation}
    keeping in mind that $\tilde{f}^{\star}$ only depends on $\eta_{-\J}^{\star}$ and not $\eta_{\J}^{\star}$.
    Notice that just as in the case of the lower bound, the solution does not depend on the choice of direction $h_{\J}$, so $\nu_{u}$ is differentiable at $f$ in the sense previously discussed.

    We conclude by restating our results in terms of choice shares.
    The variance upper bound is differentiable when viewed as a function of choice shares $\nu_{u} : \S \to \re_{+}$.
    The derivative is given by
    \[
      \nabla \nu_{u}(\cs)
      =
      \tilde{p}^{\prime}\diag\{\tilde{p} - 2\tilde{f}^{\star\prime}\tilde{p}\}
      \left(
        \begin{bsmallmatrix}
          \boldsymbol{0}^{\prime} \\ \boldsymbol{I}
        \end{bsmallmatrix}
        + \tilde{D}\diag\{\eta^{\star}\}
      \right)D,
    \]
    where $\eta^{\star}$ and $\tilde{f}^{\star}$ solve the quadratic program given by \eqref{eq:variance-upper-bound-QP}.
    Let
    \[
      \J \equiv \{j \in \{1, \dots, J+1\} : (D\cs + e)_{j} = 0\}.
    \]
    Then the corresponding subvector $\eta^{\star}_{\J}$ of $\eta^{\star}$ is given by \eqref{eq:variance-upper-bound-edge-case}.

    Finally, we verify that the above derivative is continuous on $\S$.
    Let $\cs \in \S$, and denote the corresponding values of $\eta^{\star}$ and $\tilde{f}^{\star}$ by $\eta^{\star}(\cs)$ and $\tilde{f}^{\star}(\cs)$, respectively, in order to emphasize their dependence on $\cs$.
    We cannot apply the same proof technique used in the case of the lower bound, because $\eta^{\star}(\cs)$ cannot be expressed as the unique fixed point of a continuous map on a compact set.
    However, we can still apply Berge's theorem of the maximum to conclude that the set of maximizers of \eqref{eq:variance-upper-bound-QP} is upper hemicontinuous at $\cs$.
    Since \eqref{eq:variance-upper-bound-QP} has a unique maximizer for $\cs \in \interior(\S)$, it follows that $\eta^{\star}(\cs)$, and consequently $\nabla\nu_{u}(\cs)$, is continuous on $\interior(\S)$.

    Now, let $\bar{\cs} \in \boundary(\S)$, let $\bar{\J}$ denote the set of indices at which $\bar{f} = D\bar{\cs} + e$ is equal to zero, and let $-\bar{\J}$ denote the remaining indices.
    Note that neither $\bar{\J}$ nor $-\bar{\J}$ is empty.
    We would like to show that for any sequence $\{\cs_{n}\}_{n=1}^{\infty}$ on $\S$ with $\cs_{n} \to \bar{\cs}$, we have $\nabla\nu_{u}(\cs_{n}) \to \nabla\nu_{u}(\bar{\cs})$, where for $\cs_{n} \in \boundary(\S)$ the components of $\eta^{\star}(\cs_{n})$ at which $D\cs_{n} + e$ is zero are given by \eqref{eq:variance-upper-bound-edge-case}, so the argument below applies to them unchanged.

    First, we will establish that $\eta^{\star}_{-\bar{\J}}(\cs_{n}) \to \eta^{\star}_{-\bar{\J}}(\bar{\cs})$.
    Suppose not.
    Then there exists an $\epsilon > 0$ and a subsequence $n_{k}$ such that $\normSmall{\eta^{\star}_{-\bar{\J}}(\cs_{n_{k}}) - \eta^{\star}_{-\bar{\J}}(\bar{\cs})} \geq \epsilon$ for all $k$.
    But then $\cs_{n_{k}} \to \bar{\cs}$ as $k \to \infty$, so by upper hemicontinuity there must exist a further subsequence $n_{k_{l}}$ such that $\eta^{\star}(\cs_{n_{k_{l}}})$ converges to a maximizer of \eqref{eq:variance-upper-bound-QP} at $\bar{\cs}$ as $l \to \infty$.
    But the $-\bar{\J}$ subvector of any maximizer of \eqref{eq:variance-upper-bound-QP} at $\bar{\cs}$ must coincide with $\eta^{\star}_{-\bar{\J}}(\bar{\cs})$, providing a contradiction.
    It follows that $\tilde{f}^{\star\prime}(\cs_{n})\tilde{p} \to \tilde{f}^{\star\prime}(\bar{\cs})\tilde{p}$, since
    \[
      \tilde{f}^{\star\prime}(\cs_{n})\tilde{p}
      =
      f_{n}^{\prime}\overline{p} - (\overline{p} - \underline{p})^{\prime}\diag\{f_{n}\}\eta^{\star}(\cs_{n}),
    \]
    where $f_{n} = D\cs_{n} + e$, $f_{\bar{\J},n} \to \bar{f}_{\bar{\J}} = 0$, and $\eta^{\star}_{\bar{\J}}(\cs_{n})$ is bounded.

    Now, consider $j \in \bar{\J}$, and suppose that $(\overline{p}_{j} + \underline{p}_{j}) / 2 \neq \tilde{f}^{\star\prime}(\bar{\cs})\tilde{p}$.
    Then for $n$ large enough, we will have $\lvert\tilde{f}^{\star\prime}(\cs_{n})\tilde{p} - \tilde{f}^{\star\prime}(\bar{\cs})\tilde{p}\rvert < \lvert(\overline{p}_{j} + \underline{p}_{j}) / 2 - \tilde{f}^{\star\prime}(\bar{\cs})\tilde{p}\rvert$, meaning
    \begin{align*}
      (\overline{p}_{j} + \underline{p}_{j}) / 2
      <
      \tilde{f}^{\star\prime}(\bar{\cs})\tilde{p}
      &\implies
      (\overline{p}_{j} + \underline{p}_{j}) / 2
      <
      \tilde{f}^{\star\prime}(\cs_{n})\tilde{p}
      \implies
      \eta^{\star}_{j}(\cs_{n}) = 1,
      \quad \text{and}
      \\
      (\overline{p}_{j} + \underline{p}_{j}) / 2
      >
      \tilde{f}^{\star\prime}(\bar{\cs})\tilde{p}
      &\implies
      (\overline{p}_{j} + \underline{p}_{j}) / 2
      >
      \tilde{f}^{\star\prime}(\cs_{n})\tilde{p}
      \implies
      \eta^{\star}_{j}(\cs_{n}) = 0.
    \end{align*}
    It follows that $\eta^{\star}_{j}(\cs_{n}) \to \eta^{\star}_{j}(\bar{\cs})$.
    Suppose instead that $(\overline{p}_{j} + \underline{p}_{j}) / 2 = \tilde{f}^{\star\prime}(\bar{\cs})\tilde{p}$.
    Then it need not be the case that $\eta^{\star}_{j}(\cs_{n}) \to \eta^{\star}_{j}(\bar{\cs})$, but this is irrelevant because $\nabla\nu_{u}(\bar{\cs})$ does not depend on $\eta^{\star}_{j}(\bar{\cs})$.
    To see this, observe that the coefficient on $\eta^{\star}_{j}(\bar{\cs})$ in the expression for $\nabla\nu_{u}(\bar{f})$ is given by
    \[
      (\overline{p}_{j} - \underline{p}_{j})(2\tilde{f}^{\star\prime}(\bar{\cs})\tilde{p} - (\overline{p}_{j} + \underline{p}_{j})) = 0.
    \]
    Since $\tilde{f}^{\star\prime}(\cs_{n})\tilde{p} \to \tilde{f}^{\star\prime}(\bar{\cs})\tilde{p}$ and $\eta^{\star}_{j}(\cs_{n})$ is bounded, we conclude that $\nabla\nu_{u}(\cs_{n}) \to \nabla\nu_{u}(\bar{\cs})$.
    So, $\nabla\nu_{u}(\cs)$ is continuous on $\S$, as claimed.
  \end{proof}

  \section{Monte Carlo Simulations}
  \label{sec:montecarlo}

  Table \ref{tab:coverage} reports the coverage of our confidence intervals for two simulations calibrated to the \cite{maspallais2017aer} data.
  In Panel A, the distribution of valuations in the data-generating process is given by the maximum likelihood estimate in the actual data, which we then sample from together with the empirical distribution of prices.
  In Panel B, we set the distribution of valuations to be the nonparametric isotonic regression estimate.
  In both cases, we correct for inattention by assuming that $29\%$ of individuals are inattentive across all treatment arms, which corresponds to the average inattention rate ($2 \times 0.145$) reported by \cite{maspallais2017aer} and imposed in their hours treatments (see Appendix \ref{sec:inattention} for details).
  Choke prices are given by $p_{0} = -\$5.01$ and $p_{J+1} = \$10$ for all treatment arms.

  \tab{Tables/Coverage}{tab:coverage}
  {Coverage in simulations, $1 - \alpha = 0.95$}
  {
    Coverage in percent.
    The columns $Q_{1}$, $Q_{2}$, and $Q_{3}$ are the 0.25, 0.5, and 0.75 quantiles of WTP.
    Panel A reports the coverage of confidence intervals constructed from logit shares (Section \ref{sec:estinf:param}), and Panel B the coverage of confidence intervals constructed from binned shares (Section \ref{sec:estinf:nonparam}).
  }

  The table shows that all of our methods produce coverage close to the nominal level of 95\% for both the mean and standard deviation across every treatment arm.
  For the quantiles, the coverage is often well above the nominal level.
  This is not surprising given the discrete nature of the inference problem.
  For example, if $s_{j} < r < s_{j+1}$ for some $j \in \{0, \dots, J\}$, then $\Prob[C_{n}(r) = [p_{j}, p_{j+1}]]$ will approach one as the sample size increases, and therefore so will the coverage probability.
  We would only expect coverage to be close to the nominal level in particularly difficult situations, such as when $r = s_{j}$ for some $j \in \{1, \dots, J\}$, or even for all $j \in \{1, \dots, J\}$.

  \section{Additional Empirical Results}
  \label{sec:additional}

  This appendix collects additional results for Section \ref{sec:application}.

  \tab{Tables/Results-Choke-6-Flex}{tab:results-6-flex}
  {Estimates and 95\% CIs, flexibility arms, $p_{J+1} = \$6$}
  {
    For each arm and estimator, the first row reports the logit point estimate or bound estimates, and the second row 95\% CIs.
    Logit shares: bounds under Assumption \ref{as:ff} with a logistic link and a linear index.
    For the 50-hour arm, these equal the nonparametric bounds and are not shown.
    The logit estimates do not depend on the upper choke price.
    The columns $Q_{1}$, $Q_{2}$, and $Q_{3}$ are the 0.25, 0.5, and 0.75 quantiles of WTP.
    Bound estimates from the binned shares can cross (lower above upper) because of sampling error.
    Confidence intervals for the standard deviation are not truncated at zero.
  }

  \tab{Tables/Results-Choke-6-Other}{tab:results-6-other}
  {Estimates and 95\% CIs, employer discretion and hours, $p_{J+1} = \$6$}
  {See Table \ref{tab:results-6-flex}.}

  \tab{Tables/Results-Choke-10-Flex}{tab:results-10-flex}
  {Estimates and 95\% CIs, flexibility arms, $p_{J+1} = \$10$}
  {See Table \ref{tab:results-6-flex}.}

  \tab{Tables/Results-Choke-10-Other}{tab:results-10-other}
  {Estimates and 95\% CIs, employer discretion and hours, $p_{J+1} = \$10$}
  {See Table \ref{tab:results-6-flex}.}

  \tab{Tables/Results-Choke-12-Flex}{tab:results-12-flex}
  {Estimates and 95\% CIs, flexibility arms, $p_{J+1} = \$12$}
  {See Table \ref{tab:results-6-flex}.}

  \tab{Tables/Results-Choke-12-Other}{tab:results-12-other}
  {Estimates and 95\% CIs, employer discretion and hours, $p_{J+1} = \$12$}
  {See Table \ref{tab:results-6-flex}.}

  \fig[\textwidth]{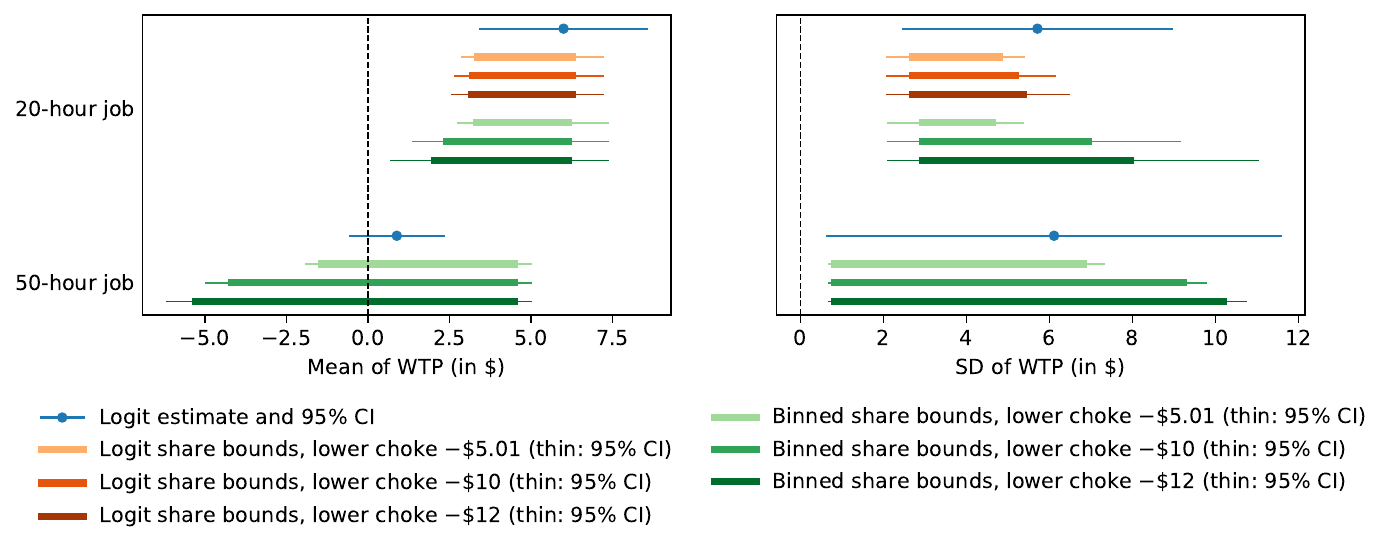}{fig:mean-sd-by-lower-choke}
  {The mean and standard deviation of WTP by lower choke price}
  {
    \notelogit{}
    \notebounds{}
    The upper choke price is set to $p_{J+1} = \$10$.
    \noteovertime
  }

  \tab{Tables/Gender-All}{tab:gender-all}
  {Gender differences in mean WTP, all arms other than hours}
  {
    See Table \ref{tab:gender}.
    Bound estimates from the binned shares can cross (lower above upper) because of sampling error.
  }

  \clearpage

\end{supplementalappendix}

\end{document}